\documentclass[a4paper,USenglish,cleveref,autoref,thm-restate,nolineno]{socg-lipics-v2021}

\hideLIPIcs  

\usepackage{algorithm, algpseudocode}

\title{The Flood Complex: Sharper Guarantees and Faster Computation} 

\author{Florian Graf}{University of Salzburg, Austria}{florian.graf@plus.ac.at}{}{}

\author{Paolo Pellizzoni}{Harvard University, United States}{paolo_pellizzoni@seas.harvard.edu}{}{}

\authorrunning{F. Graf and P. Pellizzoni} 



\category{} 

\relatedversion{} 

\EventEditors{John Q. Open and Joan R. Access}
\EventNoEds{2}
\EventLongTitle{42nd Conference on Very Important Topics (CVIT 2016)}
\EventShortTitle{CVIT 2016}
\EventAcronym{CVIT}
\EventYear{2016}
\EventDate{December 24--27, 2016}
\EventLocation{Little Whinging, United Kingdom}
\EventLogo{}
\SeriesVolume{42}
\ArticleNo{23}

\newcommand{\Del}{\mathrm{Del}}
\newcommand{\VC}{\mathrm{VC}}
\newcommand{\flc}{\mathrm{Flood}}
\newcommand{\alc}{\mathrm{Alpha}}
\newcommand{\clc}{\mathrm{Cech}}

\newcommand{\hull}[1]{\operatorname{conv}\!\left(#1\right)}

\DeclareMathOperator{\dgm}{dgm}
\DeclareMathOperator{\interior}{int}
\DeclareMathOperator{\relint}{relint}

\DeclareMathOperator{\supp}{supp}
\DeclareMathOperator{\coker}{coker}
\DeclareMathOperator{\image}{im}
\DeclareMathOperator{\diam}{diam}

\DeclareMathOperator{\reach}{Reach}

\usepackage{xspace}

\newcommand{\ie}{i.e.\xspace}

\usepackage{xcolor}
\definecolor{tabblue}{RGB}{31,119,180}
\definecolor{taborange}{RGB}{255,127,14}
\definecolor{tabgreen}{RGB}{44,160,44}
\definecolor{tabred}{RGB}{214,39,40}
\definecolor{tabpurple}{RGB}{148,103,189}
\definecolor{tabbrown}{RGB}{140,86,75}
\definecolor{tabpink}{RGB}{227,119,194}
\definecolor{tabgray}{RGB}{127,127,127}
\definecolor{tabolive}{RGB}{188,189,34}
\definecolor{tabcyan}{RGB}{23,190,207}
\definecolor{introred}{rgb}{1,0,0.023}
\definecolor{introgray}{rgb}{0.901, 0.901, 0.956}
\definecolor{fig3blue}{rgb}{0.21, 0.464, 0.684}

\definecolor{linkblue}{HTML}{1A1AFF}   
\definecolor{citegreen}{HTML}{117733}  
\definecolor{urlred}{HTML}{AA0000}     
\definecolor{verylightyellow}{rgb}{1.0, 1.0, 0.88}

\definecolor{modernred}{HTML}{bc272d}
\definecolor{modernteal}{HTML}{0000a2}
\definecolor{modernpink}{HTML}{E91E63}

\usepackage[draft, commandnameprefix=ifneeded, commentmarkup=margin]{changes}
  \definechangesauthor[name={Florian}, color=tabolive]{fg}
  \definechangesauthor[name={Paolo}, color=tabgreen]{pp}

\usepackage{tikz-cd}
\usetikzlibrary{arrows.meta,calc,patterns}
\usepackage{booktabs}
\usepackage{pgfplots}
\pgfplotsset{compat=1.18}
\usepgfplotslibrary{groupplots}

\begin{document}

\maketitle

\begin{abstract}
Persistent homology is a versatile tool that describes the topology of data across scales, but its computational cost remains a major obstacle for large point clouds. 
The recently introduced Flood complex addresses this challenge, as it features a small number of simplices 
based on a landmark set, and its filtration values, which depend on the full point cloud, can be computed efficiently on GPUs. 
Despite its practical appeal, its theoretical guarantees
remain largely unexplored. 
In this paper, we substantially improve the theoretical understanding of Flood complexes. 
In particular, we characterize their persistence diagrams, prove an optimal bound in 3D on how long an $H_1$ class can persist in the Flood complex after it dies in the union of balls centered at the full point cloud, provide bottleneck distance bounds in every dimension and degree that halve the previously known bounds in 2D, and disprove a conjectured homotopy equivalence when every input point is a landmark.
Moreover, we develop spatial pruning rules for landmark selection via farthest-point sampling, and for the evaluation of filtration values. These rules accelerate both computations on GPUs while provably leaving their results unchanged.
We empirically demonstrate speedups of more than one order of magnitude over the original implementation, enabling Flood persistence computations on 3D point clouds with $10^7$ points in less than one second.
\end{abstract}

\section{Introduction}

Topological data analysis (TDA) \cite{Edelsbrunner10a,carlsson2009topology} is a growing field that provides computational and mathematical tools for studying the geometry and topology of data, with applications in shape analysis\cite{chazal2009gromov,carlsson2004persistence} and biology~\cite{xia2014persistent,bendich2016persistent}, and an increasingly important role in developing topology-informed methods for machine learning~\cite{hofer2017deep} on geometric data \cite{Papamarkou24a}.
Persistent homology (PH)~\cite{Edelsbrunner00a,Zomorodian05a} is a central tool that, given a filtered simplicial complex on the data at hand, describes
its topological features, such as connected components, loops,
and cavities, across multiple scales.

Despite many practical successes of PH, scalability remains a central challenge for PH. 
Indeed, common simplicial complex constructions for point cloud data, such as Vietoris--Rips and Čech \cite{Edelsbrunner10a}, produce complexes with size exponential in the number of points. 
Even when restricting the homological degree or the maximal filtration value, the number of simplices can remain prohibitively large, making both filtration construction and the subsequent persistence computation, which takes at least linear time in the complex size, expensive in time and memory.
This has motivated efforts to develop faster PH computations via algorithmic improvements \cite{bauer2021ripser, bauer2014clear} and practical GPU implementations \cite{zhang2020gpu, masood2020parallel}. Other approaches aim to reduce the size of the underlying simplicial complexes, e.g., via sparse filtrations \cite{Sheehy2012, sheehy2021sparse}, simplicial collapses \cite{boissonnat2019computing, Boissonnat23a}, graph-induced complexes~\cite{Dey15a},  landmark-based complexes such as witness complexes \cite{deSiliva04a}, or exploiting low-dimensionality as in Alpha complexes \cite{edelsbrunner1993}.

The recently introduced Flood complex~\cite{Graf2025a} combines the last two approaches.
Given a point cloud $X\subseteq\mathbb R^d$ and a small landmark set $L\subseteq \mathbb R^d$, typically with $L\subseteq X$, it consists of those simplices of the Delaunay triangulation $\Del(L)$ whose convex hull is covered by the union of balls $X_r=\bigcup_{x\in X}B_r(x)$ with radius $r\ge 0$:
  \begin{equation}
    \label{eq:flood-complex}
    \flc_r(X,L)=\bigl\{\sigma\in\Del(L) : \hull{\sigma}\subseteq X_r\bigr\}
    \enspace.
  \end{equation}
It defines a filtration on $\Del(L)$, \ie, a complex built only on $|L|$ vertices, with values $f(\sigma)\!=\!\max_{p\in\hull{\sigma}} \!d(p,X)$ that depend on all of $X$ and can be efficiently computed on GPUs.
This makes Flood complexes a promising approach to scalable PH computation of large point clouds in low ambient dimension. At matched runtime, its persistence diagrams approximate those of the offset filtration on $X$
markedly better than subsampling does, see \cite[Section 5]{Graf2025a}.

Despite its practical appeal and growing adoption \cite{murris2026persistence,geng2026learning, clemot2026sublevel, milicevic2026continuum}, the theoretical properties of Flood complexes remain only partially understood.
The original paper proves that, when every input point
is chosen as a landmark, the Flood complex is homotopy
equivalent to the union of balls for point clouds in
$\mathbb R^2$, and conjectures that this holds in every dimension.
Together with the also proven bottleneck stability in Euclidean spaces of arbitrary dimension, this provides approximation guarantees to the PH
of the offset filtration of the full point cloud via the triangle inequality.
However, these are currently restricted to the planar setting. Moreover, they are worse by a factor of two than what is available for the Alpha filtration on the landmarks~\cite{Cohen-Steiner2007a}, and thus do not explain the observed practical advantage of Flood complexes.
The original paper thus identifies some central research questions for future work. 
\emph{
  \begin{enumerate}
    \item Can the theoretical guarantees be extended to Euclidean spaces of arbitrary dimension?
    \item Can tighter approximation guarantees be derived using a more direct proof?
    \item Can the Flood filtration be computed even more efficiently?
  \end{enumerate}
}
We address all three questions. 
For the first, we disprove the conjectured homotopy equivalence in every dimension $d\ge3$ and replace it with a structural result: when $X=L$, the persistence diagrams of the Flood filtration contain an exact copy of those of the offset filtration.
For the second, we derive bottleneck bounds that avoid the factor of two in degrees $0$ and $d-1$.
In degree $d-2$, we bound the error by a term linear in the largest diameter of a Delaunay simplex, and show for $d=3$ that no bound proportional to $d_H(X,L)$ is possible. To this end, we bound how long a $(d-2)$-class can persist in the Flood complex after it dies in the union of balls. For $d=3$, this bound is optimal (\cref{sec:theory}).
For the third, we provide an implementation of Flood complexes that is more than an order of magnitude faster than the original one, enabling persistence computations on 3D point clouds with $10^7$ points in less than one second (\cref{sec:experiments}). In particular, we extend the original masking of \cite{Graf2025a}, which uses only the landmark geometry, with an additional phase that leverages distances to the point cloud. This reduces the number of distance computations by a large margin.
Moreover, we introduce a farthest-point sampling (FPS) procedure for landmark selection that runs entirely on the GPU. In the prevalent setting of huge point clouds with far fewer landmarks, it is around two orders of magnitude faster than the originally used QuickFPS \cite{han2023quickfps}.

\section{Notation}

\textbf{Geometry.}
We consider nonempty finite point sets in $\mathbb R^d$,
equipped with the Euclidean distance.
For a nonempty compact set $S\subseteq\mathbb R^d$, write
$d(p,S):=\min_{a\in S}\|p-a\|$,
$S_r:=\{p:d(p,S)\le r\}$ for its radius-$r$ offset, and $\reach(S)$ its reach \cite{federer1959curvature}.
In particular, for a point cloud $X$,
$X_r=\bigcup_{x\in X}B_r(x)$, where $B_r(x)$ is the
closed Euclidean ball.
For $\sigma\subseteq \mathbb R^d$, $\hull{\sigma}$
denotes its convex hull and $\diam(\sigma)$ its diameter.
The Hausdorff distance between nonempty compact sets
$A,B$ is denoted $d_H(A, B) := \max\big\{ \max_{a\in A}d(a,B),\, \max_{b\in B}d(b,A) \big\}$.

\noindent\textbf{Simplicial complexes.}
A simplicial complex $\Sigma$ is a collection of finite vertex sets closed under subset inclusions; 
for $\Sigma$ with vertices in $\mathbb R^d$, $|\Sigma|:=\bigcup_{\sigma\in \Sigma}\hull{\sigma}$ denotes its geometric realization.
A simplex $\sigma\in \Sigma$ has dimension $|\sigma|-1$, and $\dim \Sigma = \max_{\sigma \in \Sigma} |\sigma| - 1$. 
A finite point set $L\subseteq\mathbb R^d$ is in general position if no $d+2$ of its points lie on a common $(d-1)$-sphere; $\Del(L)$ denotes its Delaunay triangulation and $\alc_r(L)$ its Alpha complex at radius $r\ge 0$.

\noindent\textbf{Topology.}
$H_n(\cdot)$ denotes the $n$-th homology group with coefficients in a field; $C_n(\cdot)$, $Z_n(\cdot)$ and $B_n(\cdot)$ denote chains, cycles and boundaries. Inclusions are denoted as $A\hookrightarrow B$, induced maps in homology by $f_*$.
A filtration $\Sigma_\bullet=(\Sigma_r)_{r\ge0}$ of complexes or topological spaces satisfies $\Sigma_r\subseteq \Sigma_t$ whenever $r\le t$, $H_n(\Sigma_\bullet)$ denotes its persistence module~\cite{Zomorodian05a,Chazal09a}, and $\dgm_n(\Sigma_\bullet)$ its persistence diagram or barcode~\cite{Edelsbrunner00a,CrawleyBoevey15}, \ie, a finite multiset of points $(b,d)\in \mathbb R^2$ with $0\le b<d\le\infty$.
A partial matching $\mu$ between diagrams $D_1$ and $D_2$ is a bijection between sub-multisets $D_1'\subseteq D_1$ and $D_2'\subseteq D_2$; the remaining points are called unmatched. 
The cost of a matching is the maximum over $\|(b,d)-\mu(b,d)\|_\infty$ for matched bars and $(d-b)/2$ for unmatched bars. The bottleneck distance \cite{Cohen-Steiner2007a} $d_B(D_1,D_2)$ is the infimal matching cost over all partial matchings between $D_1$ and $D_2$. Manifolds are always without boundary.

\section{Theoretical results}
\label{sec:theory}

Our first two results disprove the conjectured homotopy equivalence in dimensions greater than two and characterize the resulting defect in homology.

\begin{restatable}[No homotopy equivalence in dimensions $d\ge 3$]{theorem}{ThmHomotopy}
    \label{thm:homotopy}
    For every $d\ge 3$, there is $r\ge 0$ and a finite set $X\subseteq \mathbb R^d$ in general position such that $H_1(\flc_r(X,X)) \not \cong H_1(X_r)$.
    In particular, $|\flc_r(X,X)|$ is not homotopy equivalent to $X_r$.
\end{restatable}

\begin{restatable}[Structure of $\dgm_n(\flc_\bullet(X,X))$]{theorem}{ThmExact}
    \label{thm:exact}
    Let $X\subseteq\mathbb R^d$ be finite and in general position with $\dim\Del(X)=d\ge2$, let $D:=\max_{\sigma\in\Del(X)}\diam\sigma$, and let $\beta_\bullet\colon H_n(\flc_\bullet(X,X))\to H_n(X_\bullet)$ be induced by inclusion.
    Then, for every $n\ge0$, 
    \begin{equation*}
        \dgm_n(\flc_\bullet(X,X))=\dgm_n(X_\bullet)\sqcup\dgm_n(\ker\beta_\bullet)\enspace.
    \end{equation*}
    Moreover, $\ker\beta_\bullet=0$ for $n\in\{0,d-1\}$, and for $n=d-2\ge 1$, $d-b\le D/\sqrt6$ for all $(b,d) \in \dgm_n(\ker\beta_\bullet)$.
    In particular, $d_B\bigl(\dgm_{d-2}(\flc_\bullet(X,X)),\dgm_{d-2}(X_\bullet)\bigr)\le D/(2\sqrt6)$.
\end{restatable}

For general landmark sets $L\subseteq X \subseteq \mathbb R^d$, we establish bottleneck approximation bounds in degrees $0$ and $d-1$ that avoid the malign factor of two mentioned in the introduction.
We further show that in degree $d-2$, no bound proportional to $d_H(X,L)$ is available. Instead, the bottleneck distance is bounded linearly in the diameter of the largest simplex. 

\begin{restatable}[Approximation guarantees]{theorem}{ThmApproximation}
    \label{thm:approximation}
    Let $L\subseteq X\subseteq\mathbb R^d$ be finite with $L$ in general position and $\dim\Del(L)=d\ge2$. Denote $R_{k}:=\max_{\substack{\sigma\in\Del(L)\\ \dim\sigma=k}}\,\min_{z\in\mathbb R^d}\,\max_{v\in\sigma} d(z,v)$,
    \begin{equation*}
        \begin{split}
            \delta:=d_H(X,L)
            \enspace, \quad 
            h:=\max_{x\in X} d(x,\hull L)
            \enspace, \quad  
            D:=\max_{\sigma \in \Del(L)} \diam\sigma 
            \enspace, \quad  \text{and}
        \end{split}
    \end{equation*}

    \vspace{-2ex}
    \begin{equation}
        \kappa_n:=
        \begin{cases}
            \delta & \text{if } n=0\enspace,\\
            R_{n+1} & \text{if } 1 \leq n < d-2\enspace, \\
            h+D/\sqrt6 & \text{if } n=d-2\ge1\enspace,\\
            0 & \text{if } n=d-1\enspace.
        \end{cases}
    \end{equation}
    Then, for $0\le n<d$, there is a partial matching $\mu\colon\!\dgm_n(\flc_\bullet(X,L)) \!\to \dgm_n(X_\bullet)$ s.t.
    \begin{enumerate}
        \item every matched pair $\mu(b',d')=(b,d)$ satisfies $b\le b'\le b+\delta$ and $d\le d'\le d+\kappa_n$,
        \item every unmatched $(b,d)\in\dgm_n(X_\bullet)$ satisfies $d-b\le\delta$, and
        \item every unmatched $(b',d')\in\dgm_n(\flc_\bullet(X,L))$ satisfies $d'-b'\le\kappa_n$.
    \end{enumerate}
    In particular, $d_B\bigl(\dgm_n(\flc_\bullet(X,L)),\dgm_n(X_\bullet)\bigr)\le\max\{\delta,\kappa_n\}$.
    Moreover, for $n=d-1$, every bar of $\dgm_{d-1}(\flc_\bullet(X,L))$ is matched to a bar with the same death time.
\end{restatable}

These guarantees make no assumption on the relationship between $X$ and $L$ beyond $L\subseteq X$, and therefore they are governed by configurations when $X\setminus L$ provides little further information about the topology of $X$ over $L$ alone, e.g., when $X$ is concentrated around the vertices of $L$ or if the number of landmarks is already large.
Flood complexes are more suited when $X$ is a dense sample from some underlying space and $L$ is a sparsification of $X$. We consider such a scenario next, where the points are sampled from a manifold~\cite{Niyogi08a}.

\begin{restatable}[Approximation guarantees on manifolds]{theorem}{ThmApproximationManifold}
    \label{thm:approximation_manifold}
    Let $M\subset\mathbb R^d$ be a compact embedded
    $C^{1,1}$ manifold without boundary, with
    $\reach(M)\ge\tau>0$.
    Let $L\subseteq X\subseteq M$ be nonempty finite sets, with
    $L$ in general position and $\dim \Del(L) =d \ge 2$, and put
    \[
        \varepsilon_X:=d_H(M,X) \,,
        \quad
        \varepsilon_L:=d_H(M,L)<\tau \,,
        \quad
        \delta:=d_H(X,L) \,, \quad 
        \delta_M:=\frac{\varepsilon_L^2}{\tau} + \varepsilon_X \leq \frac{\delta^2}{\tau} + 3\,\varepsilon_X \, .
    \]
    Then, \cref{thm:approximation} holds with $\delta$ replaced by $\min\{\delta,\delta_M\}$ in items~1 and~2 and in $\kappa_0$.
\end{restatable}
\textbf{Comparison with subsampling.}
The theorems follow from bounds on the persistence of homology classes in the kernel and cokernel~\cite{CohenSteiner09kernels} of the inclusion-induced morphism $\beta_\bullet: H_n(\flc_\bullet(X,L)) \to H_n(X_\bullet)$. 
No homology class in its kernel persists longer than $\kappa_n$, \ie, $\ker \beta_\bullet$ is $\kappa_n$-trivial, while $\coker \beta_\bullet$ is $\delta$-trivial in the general case and $\min\{\delta,\delta_M\}$-trivial in the manifold setting.
This facilitates a comparison with approximating $H_n(X_\bullet)$ by $H_n(L_\bullet)$, which can be computed efficiently from Alpha complexes on the landmarks. 
As  $L_r\subseteq X_r\subseteq L_{r+\delta}$,
the inclusion-induced $\alpha_\bullet: H_n(\alc_\bullet(L))\to H_n(X_\bullet)$ gives a $\delta$-interleaving~\cite{Chazal09a}, so neither its kernel nor cokernel classes persist longer than $\delta$. 
In general, $\alpha_\bullet$ and $\beta_\bullet$ induce a partial matching between the diagrams of the Alpha, resp., Flood complex and that of the offset filtration $X_\bullet$, for which
the persistence of cokernel classes controls birth delays and the lengths of unmatched offset bars, while the persistence of kernel classes controls death delays and the lengths of unmatched Alpha, resp. Flood bars.

In the setting of \cref{thm:approximation}, the cokernel bounds are $\delta$ for both complexes, so the birth delay bounds agree. Moreover, as $\alc_\bullet(L) \subseteq \flc_\bullet(X,L)$ (see \cref{lem:inclusions}), every bar of $\dgm_n(X_\bullet)$ that is matched to the diagram of the Alpha complex is also matched to the Flood complex. 
The kernel bounds additionally yield the following.
\begin{itemize}
    \item \emph{Degree $0$.}
    Both kernels are $\delta$-trivial, so the guarantees
    coincide.
    \item \emph{Degrees $1 \leq n < d\!-\!2$.} While $\ker\alpha_\bullet$ is $\delta$-trivial, no kernel guarantee other than a bound $R_{n+1}$ on the maximal filtration value is known for Flood complexes.
    \item \emph{Degree $d\!-\!2 \geq 1$.}
    The kernel bounds are incomparable, as $h+D/\sqrt6$ can be smaller or larger than $\delta$. Moreover, no Flood bottleneck bound proportional to $\delta$ is possible, as \cref{example:4points} has $L=X$, so $\delta=0$, but a bar of positive length.
    \item \emph{Degree $d\!-\!1$.}
    Flood has stronger guarantees, as every bar is matched to an offset bar with the same death time, while $\alc_\bullet(L)$ may have unmatched bars and death delays of $\delta$.
\end{itemize}
\vspace{0.5ex}
In the manifold setting, the cokernel bounds of Flood improve to $\min\{\delta,\delta_M\}$, which decays quadratically in $\delta$ if $\varepsilon_X=O(\delta^2/\tau)$. For Alpha complexes this fails in typical settings.
For example, landmarks produced by FPS are at least $\delta$ apart, so $H_n(\alc_r(L))=0$ for $r<\delta/2$ and $n\geq1$.
In contrast, for $\varepsilon_X\leq r<\tau$, $H_n(M)$ injects into $H_n(X_r)$, as $M\subseteq X_r\subseteq M_r\simeq M$.
Hence, if $H_n(M)\neq0$, then
there is a class in $\coker\alpha_\bullet$ that persists for $r\in[\varepsilon_X,\delta/2)$, \ie, 
 $\coker\alpha_\bullet$ is not $t$-trivial for any $t<\delta/2-\varepsilon_X$, which remains linear in $\delta$ when $\varepsilon_X=O(\delta^2/\tau)$.

The next sections develop the theory necessary to prove the aforementioned results. We provide proof sketches in the main text, and full proofs are deferred to \cref{sec:proofs}.

\section{Proofs of the approximation guarantees}

In this section, we prove the approximation guarantees of \cref{thm:approximation,thm:approximation_manifold}.
Before that, we briefly recall persistence modules, $\varepsilon$-triviality and the induced matching theorem of \cite{Bauer15a}.

Persistence modules formalize the algebraic structure underlying persistent homology. 
A \emph{persistence module} $V_\bullet$ is a family of vector spaces $(V_r)_{r\ge 0}$ together with linear maps $\phi^{V}_{s,t}: V_s \to V_t$, $s\le t$, called transition or structure maps such that $\phi^{V}_{t,t} = \operatorname{Id}_{V_t}$ and $\phi^{V}_{s,t} \circ \phi^{V}_{r,s} = \phi^{V}_{r,t}$ for every $r\le s\le t$. A persistence module is pointwise finite dimensional if all vector spaces $V_r$ are finite dimensional. 
A \emph{morphism} $f_\bullet\colon V_\bullet \to W_\bullet$ is a collection of linear maps $(f_r)_{r\ge 0}$ such that $\phi^{W}_{s,t} \circ f_s  = f_t \circ \phi^{V}_{s,t}$ for all $s\le t$. 
For example, the structure maps $\phi^{V}_{s,t}$ with $t-s = \varepsilon$ of a persistence module $V_\bullet$ assemble to a \emph{transition morphism} $\eta_\bullet^{\varepsilon}\colon V_\bullet \to V_{\bullet + \varepsilon}$.
A typical example of a persistence module is the homology $H_n(Y_\bullet)$ of a filtration $Y_\bullet$ of topological spaces, with the inclusion-induced maps as structure maps. 

A persistence module $V_\bullet$ is called $\varepsilon$-trivial if the transition morphism $V_\bullet \to V_{\bullet + \varepsilon}$ is the zero morphism. 
For ease of reference, we state the following elementary observation.

\begin{restatable}[$\varepsilon$-triviality via factorization]{lemma}{LemPrelimFactorization}
    \label{lem:prelim:factorization}
    Let $\varepsilon \ge 0$, and let $V_\bullet$ and $W_\bullet$ be persistence modules such that the transition morphism $\eta^\varepsilon_\bullet \colon V_\bullet \to V_{\bullet + \varepsilon}$ factors through $\beta_{\bullet+\varepsilon}$ for some morphism of persistence modules $\beta_\bullet: W_{\bullet} \to V_{\bullet}$.
    Then, 
    the persistence module $\coker \beta_\bullet$ is $\varepsilon$-trivial.
\end{restatable}

\begin{restatable}[{Induced matching theorem \cite[Thm~6.1]{Bauer15a}}]{lemma}{LemInducedMatching}
    \label{lem:induced-matching}
    Let $\beta_\bullet\colon W_\bullet \!\!\to\! V_\bullet$ be a morphism of pointwise finite dimensional persistence modules. Then there is a partial matching $\mu\colon$ $\dgm(W_\bullet)\!\to\dgm(V_\bullet)$ such that matched pairs $\mu(b',d')=(b,d)$ satisfy $b\le b'$ and $d\le d'$. Also\rlap{,}
    \begin{itemize}
        \item If $\coker\beta_\bullet$ is $\varepsilon$-trivial, then $b'\le b+\varepsilon$, and unmatched $(b,d)\in\dgm(V_\bullet)$ have $d-b\le\varepsilon$.
        \item If $\ker\beta_\bullet$ is $\kappa$-trivial, then $d'\le d+\kappa$, and unmatched $(b',d')\in\dgm(W_\bullet)$ have $d'-b'\le\kappa$.
    \end{itemize}
\end{restatable}

We will rely on the induced matching theorem to produce partial matchings between the persistence diagrams of $\flc_\bullet(X,L)$ and $X_\bullet$ based on the $\varepsilon$-triviality of the kernel and cokernel of the inclusion-induced morphism $\beta_\bullet: H_n(\flc_\bullet(X,L)) \to H_n(X_\bullet)$. 
The theorem applies because both persistence modules are pointwise finite dimensional. The former, because for each $r\ge 0$, $\flc_r(X,L)$ is a finite complex, and the latter, because $X_r$ is homotopy equivalent to the nerve of finitely many sets, which is also a finite complex.

\subsection{Guarantees for arbitrary points} \label{sec:arbitrary_points}
For brevity, in this section we will write $A_\bullet = |\alc_\bullet(L)|$ and $F_\bullet = |\flc_\bullet(X,L)|$.

\subsubsection{Bounds on the cokernel of \texorpdfstring{$\beta_\bullet$}{beta}}

The cokernel of $\beta_{\bullet} \colon H_n(F_{\bullet}) \to H_n(X_\bullet)$ measures offset homology that is not represented by the Flood complex.
We will first show through a geometric argument that if $L\subseteq X$, then $A_r \subseteq F_r \subseteq X_r$. 
Together with the deformation retraction of $L_r$ onto $A_r$, this yields, for $\delta:=d_H(X,L)$, a factorization of the transition morphism $H_n(X_\bullet)\to H_n(X_{\bullet+\delta})$ through $\beta_{\bullet+\delta}$.
This shows that each homology class of $H_n(X_{r+\delta})$ that was already present in $H_n(X_r)$ lies in the image of $H_n(F_{r+\delta})$, and consequently, $\coker \beta_\bullet$ is $\delta$-trivial. 

\begin{restatable}{lemma}{LemInclusions} \label{lem:inclusions}
    Let $L\subseteq X\subseteq\mathbb R^d$ be finite with $L$ in general position, and let $r\ge 0$. Then,
\begin{equation}
    \label{eq:inclusions}
    A_r \subseteq F_r \subseteq X_r
    \enspace.
\end{equation}
\end{restatable}
\begin{proof}[Proof sketch] 
    Every simplex $\sigma\in\alc_r(L)$ has an enclosing ball of radius at most $r$. We show that every convex combination of the vertices of $\sigma$ lies within distance $r$ of some vertex. As vertices belong to $L\subseteq X$, we have that $\hull \sigma \subseteq X_r$, and thus $\sigma \in \flc_r(X,L)$.
    The second inclusion holds by the definition of $\flc_r(X,L) \!=\! \{\sigma \in \Del(L)\colon \hull{\sigma} \subseteq X_r\}$.
\end{proof}

Using these inclusions, the following lemma shows that the transition maps $H_n(X_\bullet)\longrightarrow H_n(X_{\bullet+\delta})$ can be factorized through Flood homology, yielding the desired cokernel bound.

\begin{restatable}{lemma}{LemFactorization}
    \label{lem:factorization}
    Let $L\subseteq X\subseteq\mathbb R^d$ be finite with $L$ in general position, and let $r,\delta\ge 0$ such that $X_r\subseteq L_{r+\delta}$.
    Then, for every $n\ge0$, the inclusion-induced map
    $H_n(X_r) \to H_n(X_{r+\delta})$ factors through 
    $H_n(F_{r+\delta}) \to H_n(X_{r+\delta})$.
    Moreover, for $\delta = d_H(X,L)$, the transition morphism $H_n(X_\bullet) \xrightarrow{} H_n(X_{\bullet+\delta})$ admits a factorization by morphisms of persistence modules 
    \begin{equation*}
        H_n(X_\bullet) \xrightarrow{} H_n(\flc_{\bullet+\delta}(X,L))\xrightarrow{\beta_{\bullet +\delta}} H_n(X_{\bullet+\delta})\enspace,
    \end{equation*}
    where $\beta_r$ is induced by the inclusion $F_r\hookrightarrow X_r$.
    In particular, $\coker \beta_\bullet$ is $\delta$-trivial.
\end{restatable}

\begin{proof}[Proof sketch.]
    Eq.~\ref{eq:inclusions} shows that $A_{r+\delta} \!\subseteq\! F_{r+\delta} \!\subseteq\! X_{r+\delta}$ and $A_{r+\delta} \!\subseteq\! L_{r+\delta}$. Recall that $X_r \!\subseteq\! L_{r+\delta}$ and $L_{r+\delta}\subseteq X_{r+\delta}$.
The inclusion maps induce the following commutative diagram in homology.
\begin{equation}
        \label{cd:coker-eps-trivial}
    \begin{tikzcd}[
        column sep=large,
        row sep=large
    ]
    &
    H_n\left(\alc_{r+\delta}(L)\right)
        \arrow[r]
        \arrow[d, leftrightarrow, "\cong"]
    &
    H_n\left(\flc_{r+\delta}(X,L)\right)
        \arrow[d]
    \\
    H_n(X_r)
        \arrow[r,]
        \arrow[rr, bend right=15]
    &
    H_n(L_{r+\delta})
        \arrow[r]
    &
    H_n(X_{r+\delta})
    \end{tikzcd}
\end{equation}
By \cite{edelsbrunner1993}, $L_{r+\delta}$ deformation retracts onto $A_{r+\delta}$ so the first vertical map is an isomorphism. Consequently, $H_n(X_r) \to H_n(X_{r+\delta})$ factors through $H_n(F_{r+\delta}) \to H_n(X_{r+\delta})$.
All maps are induced by inclusions, so they commute with the persistence structure maps. With $\delta = d_H(X,L)$ the inclusion $X_r \subseteq L_{r+\delta}$ is valid for all $r\ge 0$, so the pointwise factorizations extend to persistence modules.
Finally, \cref{lem:prelim:factorization} shows that $\coker \beta_\bullet$ is $\delta$-trivial.
\end{proof}

\subsubsection{Bounds on the kernel of \texorpdfstring{$\beta_\bullet$}{beta}}
\label{section:kernel_beta}

The kernel measures homology classes that persist in the Flood complex after becoming trivial in the offset.
Bounding their lifetimes thus entails bounding the radius increase before a simplicial filling is covered and enters the Flood complex.
The kernel bound in degree $d-1$ relies on the principle that, in top dimension, a filling cannot avoid
the region enclosed by its boundary. 
Thus, if a $(d-1)$-cycle of $\flc_r(X,L)$ bounds a singular chain in $X_r$, then the $d$-simplices of a simplicial filling are also covered by $X_r$.
The next lemma makes this precise.

\begin{restatable}{lemma}{LemFloodingHomologyBridge}
    \label{lem:flooding_homology_bridge}
    Let $M\subseteq \mathbb R^d$, let $K$ be a geometric simplicial complex with $|K| \subseteq M$, and let $S\subseteq M$ be closed. Let $\xi \in C_k(K)$ and $\eta\in C_k(S)$ with
        $\xi - \eta \in B_k(M)$.
    Then, every $k$-simplex $\tau \in \supp \xi$ whose relative interior $\relint \hull \tau$ is open in $M$ satisfies $\hull \tau \subseteq S$.
\end{restatable}

\begin{proof}[Proof sketch]
    Write $\xi=\sum_\sigma a_\sigma\sigma$, fix $\tau\in\supp\xi$ with $\relint\hull\tau$ open in $M$, and let $p\in\relint\hull\tau$.
    Excision gives $H_k(M,M\setminus\{p\})\cong H_k(\hull\tau,\partial\hull\tau)$, generated by $[\tau]$. As all $\sigma \neq \tau$ miss $p$, $[\xi]=a_\tau[\tau]\neq0$ in $H_k(M,M\setminus\{p\})$.
    Since $\xi-\eta$ is a boundary, $\eta$ represents the same class, so $[\eta] = [\xi] \neq 0$. This requires $p\in S$, as otherwise $\eta \in C_k(M\setminus \{p\})$ which would imply $[\eta]=0$.
    Hence, $\relint\hull\tau\subseteq S$, and closedness of $S$ gives $\hull\tau\subseteq S$.
\end{proof}

\begin{remark}
    \label{rem:openness}
    The assumption that $\relint\hull\tau$ is open in $M$, used for the excision step, is essential.
    For $M=\mathbb R^d$, it holds exactly for $d$-simplices, which yields case $n=d-1$ of \cref{prop:kernel_beta} below.
    For $k<d$, a singular filling can simply pass around a $k$-simplex, as in the counterexample of \cref{example:4points} or the sharpness construction for the degree $d-2$ kernel bound of \cref{remark:sharpness_sqrt6}.
    Openness can nevertheless hold for $k<d$ if $M$ is lower-dimensional near $\tau$, as in \cref{lem:localization}, where no $d$-simplex of $M=F_r\cup|\Del(L)^{(d-1)}|$ has $\tau$ as a face.
\end{remark}

We study the kernel in degree $d-2$ through the relative homology groups $H_{d-1}(X_r\cap|\Del(L)|,F_r)$, \ie, through fillings in the offset that are not yet in the Flood complex.
The next lemma localizes the argument to the regions not covered by $X_r$ within each $d$-simplex.

\begin{restatable}{lemma}{LemLocalization}
    \label{lem:localization}
    Let $L \subseteq X\subseteq \mathbb R^d$ be finite and with $L$ in general position and $\dim \Del(L) = d$. For any $r\ge 0$ and any $d$-simplex $T\in \Del(L)$ let $U_r(T) := \{y\in \relint{ \hull T}: d(y,X)>r\}$.
    Then, there is an injection between persistence modules
    \begin{equation}
        H_{d-1}(X_\bullet \cap |\Del(L)|, F_\bullet) \hookrightarrow \bigoplus_T \tilde H^{0}(U_\bullet(T))
        \enspace.
        \label{eq:localization_ph}
    \end{equation}
\end{restatable}
\begin{proof}[Proof sketch]
    Denote $K:= |\Del(L)|$.
    Since the offset may cover only part of a $(d-1)$-face, neighboring $d$-simplices can meet in $X_r$ outside $F_r$.
    We therefore enlarge $F_r$ to $P_r:= F_r \cup(X_r \cap |\Del(L)^{(d-1)}|)$.
    As $P_r\subseteq X_r$, every $(d-1)$-simplex $\tau$ with $\hull\tau\subseteq P_r$ already lies in $\flc_r(X,L)$, so \cref{lem:flooding_homology_bridge} applied within $F_r\cup|\Del(L)^{(d-1)}|$ shows that $H_{d-1}(P_r, F_r)$ vanishes.
    The long exact sequence of the triple $F_r \subseteq P_r \subseteq X_r \cap K$ thus provides an injection $H_{d-1}(X_r \cap K, F_r) \hookrightarrow H_{d-1}(X_r\cap K, P_r)$.
    As distinct $d$-simplices can only intersect within the realization of the $(d-1)$-skeleton of $\Del(L)$, the quotient $(X_r\cap K)/P_r$ is a wedge sum $\bigvee_T (X_r\cap T)/(P_r\cap T)$. Thus, it only remains to show $\tilde H_{d-1}((X_r\cap T)/(P_r\cap T)) \cong \tilde H^0(U_r(T))$ for each $T$.
    If $T\in\flc_r(X,L)$, then both groups vanish. Otherwise, $P_r\cap T=X_r\cap\partial T$, and $(X_r\cap T)/(X_r\cap\partial T)$ embeds into $T/\partial T\cong S^d$ with complement $\relint T\setminus X_r=U_r(T)$. Alexander duality then gives an isomorphism.
    As all maps are natural in $r$, the injections $H_{d-1}(X_r \cap K, F_r) \hookrightarrow \bigoplus_T \!\tilde H^0(U_r(T))$ glue to an injection of persistence modules.
\end{proof}

\begin{figure}[t]
    \centering
    \input{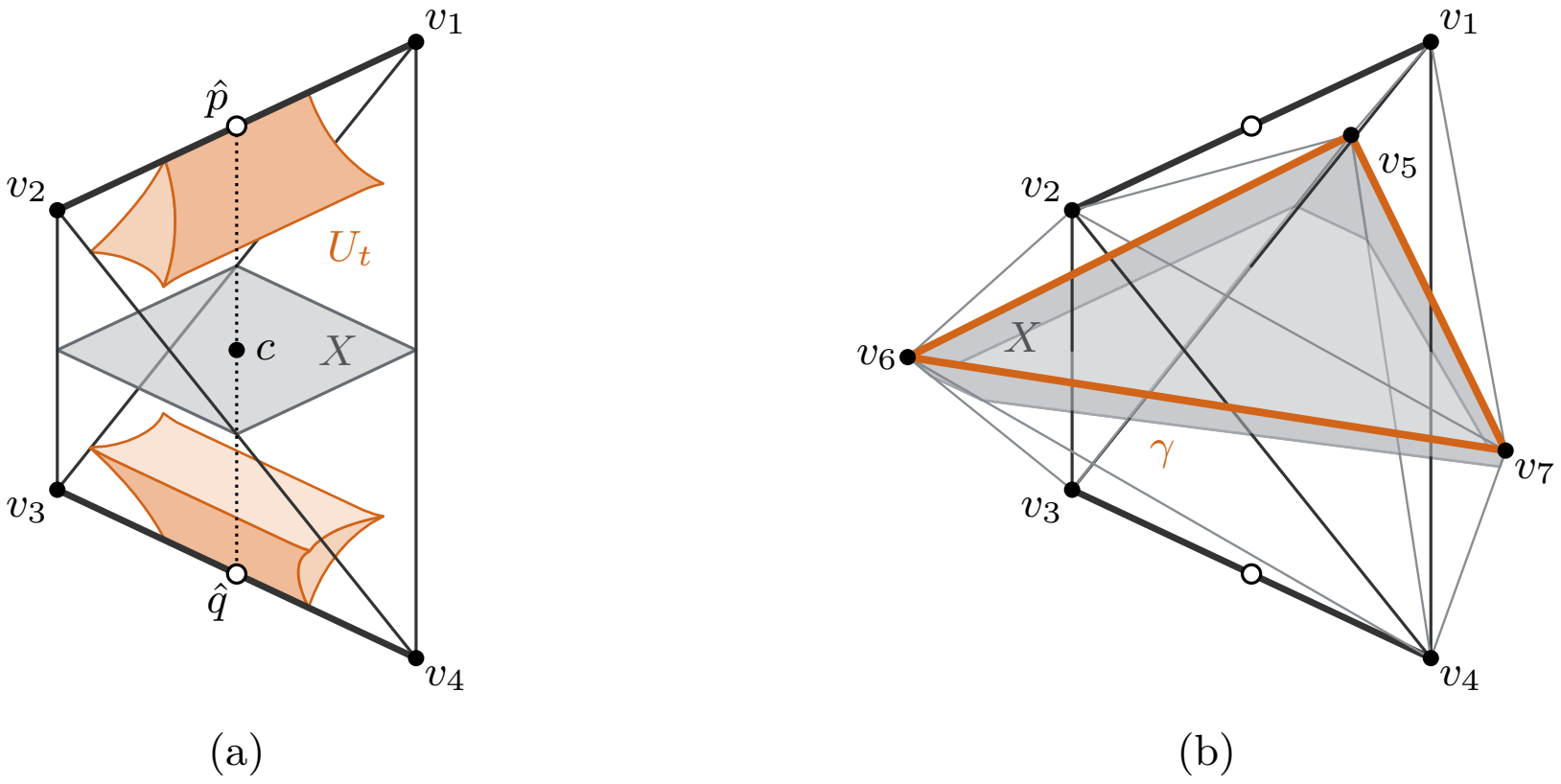}
    \caption{Sharpness of \textbf{(a)} \cref{lem:sqrt6} and \textbf{(b)} \cref{prop:kernel_beta} in 3D.
    The loop $\gamma$ is contractible in $X$, but in $F_r$ it is only contractible once the triangles with an edge $\{v_1,v_2\}$ or $\{v_3,v_4\}$ appear.}
    \label{fig:distance-r}
\end{figure}

\begin{restatable}{lemma}{LemSqrtSix}
    \label{lem:sqrt6}
    Let $\sigma \subset \mathbb R^d$ be a finite set in general position, let $X \subset \mathbb R^d$ with $\sigma \subseteq X$, and let $U_r := \{z \in \relint \hull{\sigma} \colon d(z,X)> r \}$ with $r\ge 0$.
    Then, for any $p,q \in U_{r+\diam(\sigma)/\sqrt{6}}$, the segment from $p$ to $q$ lies in $U_r$. In particular, $p$ and $q$ are in the same path component of $U_r$.
\end{restatable}

Thus, for $n\!=\!d\!-\!2$, \cref{lem:localization} detects filling obstructions, and \cref{lem:sqrt6} bounds their persistence in terms of simplex diameter.
We can now prove the kernel bound for \cref{thm:approximation}.

\begin{restatable}{proposition}{PropKernelBeta}
    \label{prop:kernel_beta}
    Let $L\subseteq X\subseteq\mathbb R^d$ be finite with $L$ in general position and $\dim \Del (L) = d\ge 2$, and denote 
    $R_{n}:= \max\{R(\sigma)\colon \sigma \in \Del(L) \text{ an $n$-simplex}\}$ where $R(\sigma)$ is the radius of the smallest enclosing ball of $\sigma$,
     $h:=\max_{x\in X}d(x,\hull L)$ and $D:=\max_{\sigma\in\Del(L)}\diam\sigma$. 
    Then, for every $0\le n\le d-1$, the kernel of $\beta_\bullet\colon H_n(F_\bullet)\to H_n(X_\bullet)$
    is $R_{n+1}$-trivial. Moreover,
    \begin{enumerate}
        \item for $n=0$, $\ker\beta_\bullet$ is $d_H(X,L)$-trivial;
        \item for $n=d-2$, $\ker\beta_\bullet$ is $(h+D/\sqrt6)$-trivial;
        \item for $n=d-1$, $\beta_\bullet$ is injective.
    \end{enumerate}
\end{restatable}

\begin{proof}[Proof sketch]
    We first establish the general bound, then sharpen it in the three cases.

    \textbf{General case.}$\ $
    At radius $R_{n+1}$, the Flood complex contains the entire $(n+1)$-skeleton of $\Del(L)$.
    Since $|\Del(L)|$ is contractible, no reduced homology class persists beyond $R_{n+1}$.

    \textbf{Case $n=0$.}$\ $
    Let $\delta = d_H(X,L)$. In degree $0$, $\ker\beta_r$ records components of $F_r$ that are already connected in $X_r$.
    Each component of $F_r$ contains a vertex of $L$, and $X_r\subseteq L_{r+\delta}$.
    Retracting $L_{r+\delta}$ onto $A_{r+\delta}$ fixes $L$, so it maps a path in $X_r$ between two vertices to a path in $A_{r+\delta}\subseteq F_{r+\delta}$ between the same vertices.
    Hence, their components are connected in $F_{r+\delta}$.

    \textbf{Case $n=d-1$.}$\ $
    We show that $\zeta\in Z_{d-1}(F_r)$ with $\beta_r([\zeta])= 0$ in $H_{d-1}(X_r)$ implies $[\zeta] = 0$ in $H_{d-1}(F_r)$.
    Since $\beta_r([\zeta])= 0$, $\zeta = \partial \eta$ holds with $\eta \in C_d(X_r)$, and since $H_{d-1}(\Del(L)) = 0$, $\zeta = \partial \xi$ holds with $\xi \in C_d(\Del(L))$.
    Hence, $\xi - \eta$ is a singular cycle in $\mathbb R^d$, and thus also a boundary.
    \Cref{lem:flooding_homology_bridge} then shows that $\hull \tau \subseteq X_r$ for all $\tau \in \supp \xi$, so $\xi \in C_d(F_r)$.

    \textbf{Case $n=d-2$.}$\ $
    Intuitively, if $X\subseteq\hull L$, a $(d-2)$-cycle that bounds in $X_r$ but not in $F_r$ forces the uncovered part $U_r(T)$ of some $d$-simplex $T$ to be disconnected, and by \cref{lem:sqrt6}, all but one of its components are covered within a further $D/\sqrt6$. If $X\not\subseteq\hull L$, then projecting onto $\hull L$ adds a delay of $h$.
    Formally, the nearest-point projection onto $K:=\hull L$ fixes $F_r$ and maps $X_r$ into $X_{r+h}\cap K$, so the image of a class of $\ker\beta_r$ in $H_{d-2}(F_{r+h})$ dies in $X_{r+h}\cap K$. By the long exact sequence of the pair $(X_{r+h}\cap K,F_{r+h})$, it is the boundary of a class in $H_{d-1}(X_{r+h}\cap K,F_{r+h})$. It thus suffices to show that $H_{d-1}(X_\bullet\cap K,F_\bullet)$ is $D/\sqrt6$-trivial.
    By \cref{lem:localization}, $H_{d-1}(X_\bullet\cap K,F_\bullet)$ embeds into $\bigoplus_T\tilde H^0(U_\bullet(T))$, and by \cref{lem:sqrt6} the latter is $D/\sqrt6$-trivial. Hence, so is the former.
\end{proof}

\begin{restatable}[Sharpness of the kernel bound]{remark}{RemSharpnessSqrtSix} \label{remark:sharpness_sqrt6}
For $d=3$, the constant $1/\sqrt6$ in the degree-$d-2$ bound
of \cref{prop:kernel_beta} is optimal, as there are finite examples with seven landmarks and $h=0$ for which $\ker\beta_\bullet$ contains an interval of lifetime
arbitrarily close to $D/\sqrt6$. 
\end{restatable}

\subsection{Guarantees when points are sampled from a manifold} \label{sec:manifold}

We now assume that $X$ and $L$ are sampled from a compact $C^{1,1}$-submanifold $M\subset\mathbb R^d$ without boundary, which has positive reach.
In the previous subsection, the cokernel bounds relied on the deformation retraction of $L_r$ onto $A_r$, together with $A_r\subseteq F_r\subseteq X_r\subseteq L_{r+\delta}$. The manifold provides a second deformation retraction given by the nearest-point projection $\pi$ which retracts $M_r$ with $r<\reach(M)$ onto $M$.
The following lemma shows that under positive reach the Alpha complex of $L$ at radius $\varepsilon_L=d_H(M,L)$ remains within an offset of $M$ that is quadratic in $\varepsilon_L$.
Consequently, retracting $M$ onto the Alpha complex is homotopic to the inclusion of $M$ within this offset (\cref{lem:homotopy_alpha_manifold}), which is the key step of \cref{lem:quadratic_factorization}.

\begin{restatable}{lemma}{LemReachEstimates}
\label{lem:reach_estimates}
    Let $M\!\subset\!\mathbb R^d$ be a nonempty compact
    $C^{1,1}$-submanifold 
    with $\reach(M)\ge\tau>0$.
    Let $L\subseteq M$ be nonempty and finite with $\varepsilon_L:=d_H(M,L)<\tau$.
    \begin{enumerate}
        \item If $\sigma\subseteq M$ lies within a ball of radius $R<\tau$, then
        $\hull\sigma \subseteq M_{R^2/\tau}$.
        Hence, $A_{\varepsilon_L} \subseteq M_{\varepsilon_L^2/\tau}$.
        \item For every $r\ge\tau$, $M_r\subseteq L_{r+\varepsilon_L^2/\tau}$.
    \end{enumerate}
\end{restatable}

\begin{restatable}{lemma}{LemHomotopyAlphaManifold}
    \label{lem:homotopy_alpha_manifold}
    Let $M \subset \mathbb R^d$ be a nonempty compact $C^{1,1}$-submanifold 
    with $\reach(M)\ge \tau >0$, and let $L \subset M$ be nonempty, finite and in general position.     
    Assume that $\varepsilon_L:=d_H(M,L)<\tau$.
    Denote by $g$ the retraction of some deformation retraction of $L_{\varepsilon_L}$ onto $A_{\varepsilon_L}$.
    Then, $g|_M$ and $M\hookrightarrow M_{\varepsilon_L^2/\tau}$ are homotopic as maps $M\to M_{\varepsilon_L^2/\tau}$.
\end{restatable}
\begin{proof}[Proof sketch]
Let $\pi$ be the nearest-point projection onto $M$.
Since $M\subseteq L_{\varepsilon_L}\subseteq M_{\varepsilon_L}$ and $\varepsilon_L<\tau$, we can compose the deformation retraction of $L_{\varepsilon_L}$ onto $A_{\varepsilon_L}$ with $\pi$.
Restricting the resulting homotopy to $M$ gives $\pi\circ g|_M\simeq \pi|_M=\operatorname{id}_M$ within $M$.
Moreover, $g(M)\subseteq A_{\varepsilon_L}\subseteq M_{\varepsilon_L^2/\tau}$ by \cref{lem:reach_estimates}.
Moving each $g(x)$ along the segment to its nearest point $\pi(g(x))$ stays inside $M_{\varepsilon_L^2/\tau}$.
Thus $g|_M\simeq\pi\circ g|_M\simeq
(M\hookrightarrow M_{\varepsilon_L^2/\tau})$ within $M_{\varepsilon_L^2/\tau}$.
\end{proof}

\begin{restatable}{lemma}{LemQuadraticFactorization}
    \label{lem:quadratic_factorization}
    Let $M\subset\mathbb R^d$ be a nonempty compact
    $C^{1,1}$ manifold 
    with $\reach(M)\ge\tau>0$.
    Let $L\subseteq X\subseteq M$ be nonempty finite sets, with
    $L$ in general position, and 
    \[
        \varepsilon_X:=d_H(M,X),
        \qquad
        \varepsilon_L:=d_H(M,L)<\tau,
        \qquad
        \delta_M:=\frac{\varepsilon_L^2}{\tau}+\varepsilon_X \leq \frac{d_H(X, L)^2}{\tau} + 3\,\varepsilon_X.
    \]
    Then, for every $n\ge0$, the transition morphism
    $
        H_n(X_\bullet)\longrightarrow H_n(X_{\bullet+\delta_M})
    $
    admits a factorization by morphisms of persistence modules
    \[
        H_n(X_\bullet)
        \xrightarrow{\gamma_\bullet}
        H_n(F_{\bullet+\delta_M})
        \xrightarrow{\beta_{\bullet+\delta_M}}
        H_n(X_{\bullet+\delta_M}),
    \]
    where $\beta_r$ is induced by the inclusion
    $F_r\hookrightarrow X_r$.
    In particular, $\coker \beta_\bullet$ is $\delta_M$-trivial.
\end{restatable}
\begin{proof}[Proof sketch]
    Let $\pi$ be the nearest-point projection onto $M$, and let $g_u:L_u\to A_u$ be a deformation retraction.
We define maps $\gamma_r$ with $\beta_{r+\delta_M} \circ \gamma_r = (X_r\hookrightarrow X_{r+\delta_M})_*$, and show that they form a morphism of persistence modules, \ie, that the following diagram commutes.
\begin{equation}
    \label{cd:alpha_natural}
        \begin{tikzcd}
            H_n(X_r) \arrow[d, "\gamma_r"] \arrow[r] & H_n(X_{t}) \arrow[d, "\gamma_t"] \\
            H_n(F_{r+\delta_M}) \arrow[r] & H_n(F_{t+\delta_M})
        \end{tikzcd}
        \qquad
        \gamma_r = \begin{cases}
            (X_{r} \xrightarrow{\pi|_{X_r}} M \xrightarrow{g_{\varepsilon_L}|_M} A_{\varepsilon_L} \hookrightarrow F_{r+\delta_M})_* & r<\tau \\
            (X_r \hookrightarrow L_{r+\delta_M} \xrightarrow{g_{r+\delta_M}} A_{r+\delta_M} \hookrightarrow F_{r+\delta_M})_*  &r\ge\tau        
        \end{cases} 
\end{equation}

\noindent\emph{Case $r\ge\tau$.}
As $X_r\subseteq M_r\subseteq L_{r+\varepsilon_L^2/\tau}\subseteq L_{r+\delta_M}$ by item 2 of \cref{lem:reach_estimates}, \cref{lem:factorization} applies.

\noindent\emph{Case $r<\tau$.}
We show that $X_r \hookrightarrow X_{r+\delta_M}$ is homotopic to $X_{r} \xrightarrow{\pi|_{X_r}} M \xrightarrow{g_{\varepsilon_L}|_M} A_{\varepsilon_L} \hookrightarrow X_{r+\delta_M}$, which induces $\beta_{r+\delta_M} \circ \gamma_r$. Indeed, both maps are homotopic to $X_r \xrightarrow{\pi|_{X_r}} M \hookrightarrow M_{\varepsilon_L^2/\tau} \hookrightarrow X_{r+\delta_M}$. The former by a homotopy between $\operatorname{id}_{X_r}$ and $\pi|_{X_r}$, the latter by \cref{lem:homotopy_alpha_manifold}.

\noindent\emph{Naturality.}
For $\tau\le r\le t$, the diagram commutes since $g_{r+\delta_M}$ and $g_{t+\delta_M}$ are homotopy inverses of inclusions, and for $r\le t<\tau$, because the map inducing $\gamma_t$ restricts on $X_r$ to the map inducing $\gamma_r$, followed by $F_{r+\delta_M}\hookrightarrow F_{t+\delta_M}$.
For $r<\tau\le t$, it follows from this diagram 
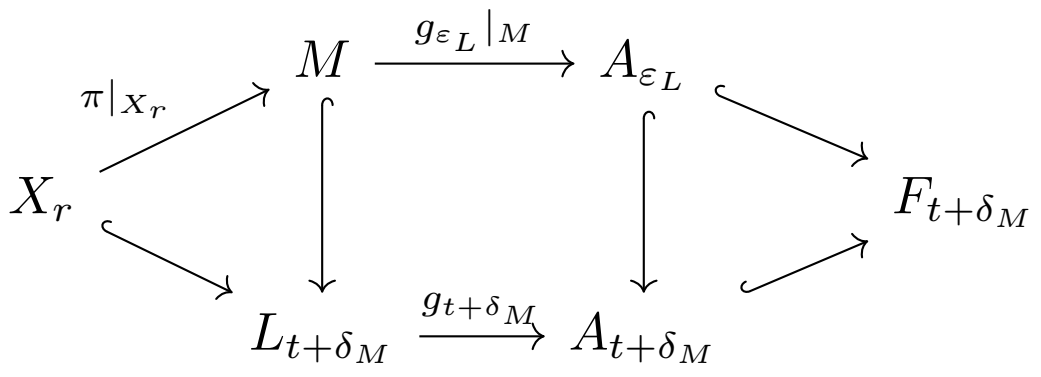
\[
        \begin{tikzcd}[row sep = small]
              & M \arrow[r, "g_{\varepsilon_L}|_M"] \arrow[dd, hook]& A_{\varepsilon_L} \arrow[dd, hook] \arrow[rd,hook] \\
            X_r \arrow[ru,"\pi|_{X_r}"] \arrow[rd,hook] & & &F_{t+\delta_M}\\
            & L_{t+\delta_M} \arrow[r,"g_{t+\delta_M}"]  & A_{t+\delta_M} \arrow[ru,hook] 
        \end{tikzcd}
    \]
which commutes up to homotopy: the left triangle as the segments from $p\in X_r$ to $\pi(p)$ stay in $L_{t+\delta_M}$, the middle square as $g_{\varepsilon_L}\simeq\operatorname{id}_{L_{\varepsilon_L}}$ within $L_{\varepsilon_L}$ and $g_{t+\delta_M}$ fixes $A_{\varepsilon_L}\subseteq A_{t+\delta_M}$.
\end{proof}

\begin{proof}[Proof of \cref{thm:approximation_manifold}]
    By \cref{lem:factorization,lem:quadratic_factorization}, $\coker\beta_\bullet$ is both $\delta$- and $\delta_M$-trivial, hence $\min\{\delta,\delta_M\}$-trivial.
    Moreover, the $n=0$ case of \cref{prop:kernel_beta} applies verbatim with $\min\{\delta,\delta_M\}$ in place of $\delta$, as the maps inducing $\gamma_r$ (see \cref{cd:alpha_natural}) fix $L$ pointwise.
\end{proof}

\section{Proofs of structural properties with all points as landmarks} \label{sec:all_point}

The original paper \cite{Graf2025a} showed that in 2D, $|\flc_r(X,X)|$ is homotopy equivalent to $X_r$ for every $r\ge 0$, and it conjectures that the homotopy equivalence still holds in higher dimensions.
We disprove the conjecture, and show that the failure is one-sided: the persistence diagram of $\flc_\bullet(X,X)$ contains that of $X_\bullet$ unchanged, plus additional bars only in degrees $1,\dots,d-2$.
\subsection{Failure of the homotopy equivalence in higher dimensions}

We construct a four-point example that disproves the conjectured homotopy equivalence of \cite{Graf2025a} in 3D. 
Adding distant perpendicular points extends it to higher dimensions (\cref{sec:proofs}).

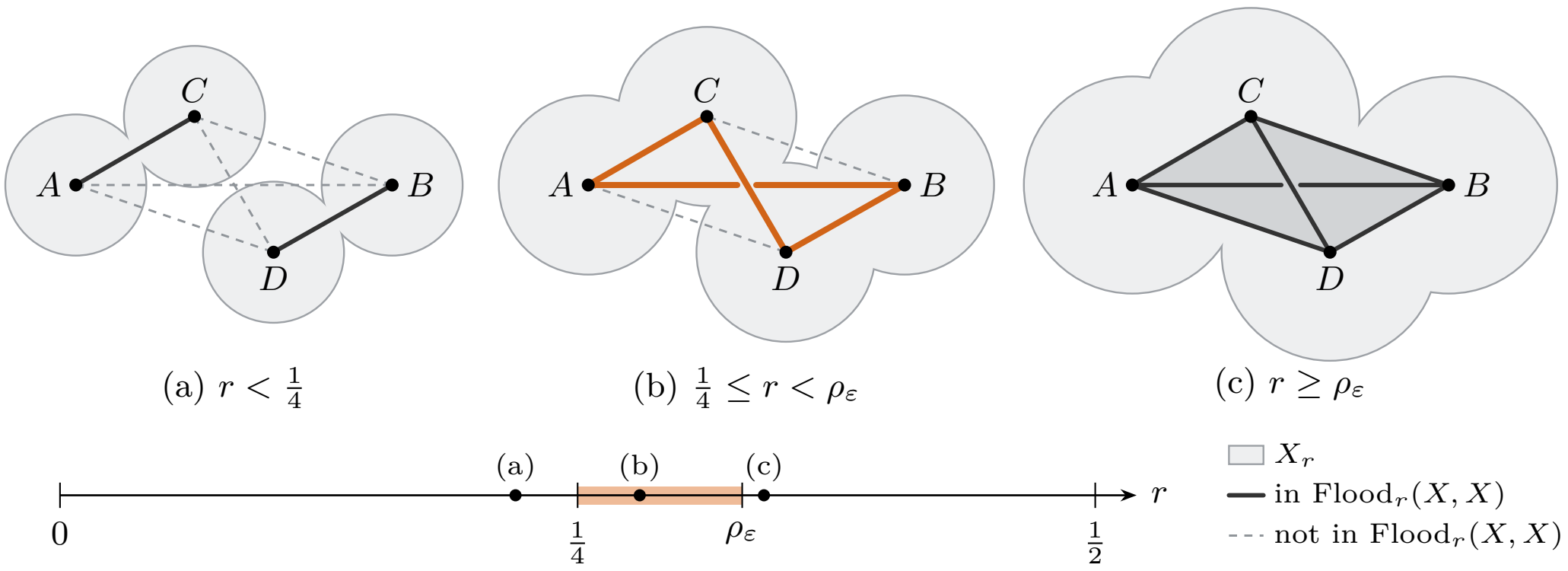
\begin{figure}
    \definecolor{cycleorange}{RGB}{220,105,25}
\definecolor{ghostgray}{RGB}{115,121,128}

\tikzset{
  cycle edge/.style={draw=cycleorange!95!black, line width=1.5pt, line cap=round, line join=round},
  flood edge/.style={draw=black!80, line width=1.1pt, line cap=round, line join=round},
  ghost edge/.style={draw=ghostgray!80, dashed, dash pattern=on 2pt off 1.8pt, line width=.55pt},
  point/.style={circle, fill=black, inner sep=0pt, minimum size=3.2pt},
  lbl/.style={font=\footnotesize},
  plbl/.style={font=\footnotesize, anchor=north},
}

\newcommand{\base}[1]{%
  \coordinate (A) at (-0.5,0);
  \coordinate (B) at (0.5,0);
  \coordinate (C) at (-0.125,0.216506);
  \coordinate (D) at (0.125,-0.212191);
  \coordinate (X) at (0.001258,0);
  \foreach \P in {A,B,C,D} \draw[ghostgray!70, line width=.9pt] (\P) circle (#1);
  \foreach \P in {A,B,C,D} \fill[ghostgray!12] (\P) circle (#1);
}
\newcommand{\pts}{%
  \node[point] at (A) {}; \node[lbl, left=0pt]  at (A) {$A$};
  \node[point] at (B) {}; \node[lbl, right=0pt] at (B) {$B$};
  \node[point] at (C) {}; \node[lbl, above=0pt] at (C) {$C$};
  \node[point] at (D) {}; \node[lbl, below=0pt] at (D) {$D$};
}
\newcommand{\gapAB}{(A)--(-0.029,0) (0.031,0)--(B)}

\begin{tikzpicture}[x=2.75cm, y=2.75cm]

\begin{scope}
  \base{0.22}
  \draw[ghost edge] (A)--(B) (C)--(D) (B)--(C) (A)--(D);
  \draw[flood edge] (A)--(C) (D)--(B);
  \pts
  \node[plbl] at (0,-0.53) {(a) $r<\tfrac14$};
\end{scope}

\begin{scope}[xshift=1.62*2.75cm]
  \base{0.28}
  \draw[ghost edge] (B)--(C) (A)--(D);
  \draw[cycle edge] (A)--(C)--(D)--(B) \gapAB;
  \pts
  \node[plbl] at (0,-0.53) {(b) $\tfrac14\le r<\rho_\varepsilon$};
\end{scope}

\begin{scope}[xshift=3.34*2.75cm]
  \base{0.34}
  \fill[ghostgray!45, opacity=.6] (A)--(C)--(B)--(D)--cycle;
  \draw[flood edge] (A)--(C)--(B)--(D)--cycle (C)--(D) \gapAB;
  \pts
  \node[plbl] at (0,-0.53) {(c) $r\ge\rho_\varepsilon$};
\end{scope}

\begin{scope}[yshift=-0.98*2.75cm, xshift=-0.55*2.75cm, x=18cm]
  \def\rhoval{0.329478}
  \fill[cycleorange, opacity=.45] (0.25,-0.028) rectangle (\rhoval,0.028);
  \draw[-{Stealth[length=4pt]}, line width=.5pt] (0,0)--(0.52,0) node[right, lbl] {$r$};
  \foreach \t/\l in {0/0, 0.25/\tfrac14, \rhoval/\rho_\varepsilon, 0.5/\tfrac12}
    \draw (\t,0.04)--(\t,-0.04) node[below, lbl] {$\l$};
  \foreach \t/\l in {0.22/a, 0.28/b, 0.34/c}
    \node[circle, fill=black, inner sep=0pt, minimum size=3pt, label={[font=\scriptsize, inner sep=1.5pt]above:(\l)}] at (\t,0) {};
\end{scope}

\begin{scope}[yshift=-0.98*2.75cm, xshift=8.65cm, x=1cm, y=1cm,
              every node/.style={font=\scriptsize, anchor=west, inner sep=1pt}]
  \fill[ghostgray!12] (0,0.27) rectangle (0.3,0.43); \draw[ghostgray!70, line width=.45pt] (0,0.27) rectangle (0.3,0.43);
  \node at (0.35,0.35) {$X_r$};
  \draw[flood edge] (0,0)--(0.3,0); \node at (0.35,0) {in $\flc_r(X,X)$};
  \draw[ghost edge] (0,-0.35)--(0.3,-0.35); \node at (0.35,-0.35) {not in $\flc_r(X,X)$};\end{scope}

\end{tikzpicture}
    \caption{\Cref{example:4points} viewed from above. The segment $CD$ passes slightly above $AB$.
    For $\tfrac14\le r <\rho_\varepsilon$, $\flc_r(X,X)$ possesses a cycle $A\to C\to D\to B\to A$, which can be contracted in $X_r$.}
    \label{fig:example-fourpoints}
\end{figure}

\begin{restatable}{example}{ExFourPoints}
    \label{example:4points}
    Let $0<\varepsilon<\arccos(\tfrac 1 3)$ and $X=\{A,B,C,D\}$ with
    \begin{equation*}
        A=(-\tfrac 1 2,0,0), \quad 
        B=(\tfrac 1 2,0,0), \quad 
        C=(-\tfrac 1 8,\tfrac{\sqrt{3}}{8},0), \quad
        D = (\tfrac 1 8, -\tfrac{\sqrt{3}}{8} \cos(\varepsilon), \tfrac{\sqrt{3}}{8} \sin(\varepsilon))
    \end{equation*}
    Then, $\dgm_1(X_\bullet) = \emptyset$, 
    while
    $\dgm_1(\flc_\bullet(X,X)) = \{(\tfrac 1 4, \rho_\varepsilon)\}$,
    where $\rho_\varepsilon := \frac{\sqrt 7 (5 + 3 \cos(\varepsilon))}{4(13+3\cos(\varepsilon))}>\tfrac 1 4$
    with $\lim_{\varepsilon\to 0} \rho_\varepsilon = \frac{\sqrt 7}{8}$.
    In particular, $|\flc_r(X,X)| \not \simeq X_r$ for every $r \in [\tfrac 1 4, \rho_\varepsilon)$.
\end{restatable}
\begin{proof}[Proof sketch]
    The four points form a nearly flat tetrahedron whose long edge $AB$ passes close to $C$ and $D$.
    The union of balls $X_r$ has trivial first homology for every $r\ge0$, so $\dgm_1(X_\bullet)=\emptyset$.
    However, for $r\in [\tfrac14,\rho_\varepsilon)$ the Flood filtration admits an $H_1$ class given by the cycle $A\to C\to D\to B\to A$, see \cref{fig:example-fourpoints}. 
    The points $C$ and $D$ help cover $AB$ as the balls around $A$, $C$, $D$ and $B$ cover consecutive quarters of $AB$ already at $r=\tfrac14$.
    As $AC$, $CD$ and $D B$ are already present, $AB$ closes the cycle.
    In $X_r$, the cycle can be contracted within the four balls, without using any triangle of the tetrahedron.
    The Flood complex, however, can only fill it with triangles, and each of them contains $BC$ or $AD$, which enter only at $\rho_\varepsilon$, together with all remaining simplices.
    Hence, the cycle persists on $[\tfrac14,\rho_\varepsilon)$.
\end{proof}

\subsection{Structure of the persistence diagrams}

We show that the persistence diagram of the Flood filtration splits into those of the offset filtration and the kernel of the inclusion-induced morphism $\beta_\bullet$.
Together with \cref{prop:kernel_beta}, this directly implies \cref{thm:exact}.
As before, we let $F_r=|\flc_r(X,X)|$ and $A_r=|\alc_r(X)|$.

\begin{restatable}{proposition}{PropSplitting}
    \label{lem:splitting}
    Let $X\subseteq\mathbb R^d$ be finite and in general position. 
    Then, 
    \begin{equation}
        \dgm_n(F_\bullet) 
        =  \dgm_n(X_\bullet) \sqcup \dgm_n\big( \ker \beta_\bullet \big) \qquad\text{where~} \beta_\bullet = (F_\bullet \hookrightarrow X_\bullet)_*
        \enspace.
    \end{equation}
\end{restatable}
\begin{proof}[Proof sketch]
    By \cref{lem:inclusions}, $A_r\subseteq F_r\subseteq X_r$, and by~\cite{edelsbrunner1993}, $A_r\hookrightarrow X_r$ is a homotopy equivalence.
    Thus, $H_n(F_r)\cong H_n(X_r)\oplus \ker \beta_r$.
    As all maps are induced by inclusions, they commute with the structure maps, so the splitting extends to persistence modules and diagrams.
\end{proof}

\section{Accelerating the complex construction} \label{sec:implementation}

\subsection{Landmark selection}
\sloppy{
As in \cite{Graf2025a}, we select landmarks using Gonzalez's farthest-point sampling (FPS), a $2$-approximation for $k$-center, to control $d_H(X,L)$.}
The algorithm first selects one point $\ell_1\in X$ arbitrarily, and iteratively selects $\ell_{i+1} = \arg\max_{x\in X}d(x, \{ l_1, \dots, l_i \})$. As a new landmark can only lower the distance of points close to it, many distance evaluations can be safely skipped,  
QuickFPS~\cite{han2023quickfps}, used in the original Flood implementation, organizes points into the buckets of a kd-tree and skips every bucket whose bounding box lies too far from the new landmark.
However, building the tree parallelizes poorly and adds significant overhead.
In our GPU implementation, we instead sort $X$ in Morton order and partition it into blocks, storing each block's bounding box, maximum squared nearest-landmark distance $D_B$, and an attaining point.
After inserting $\ell$, we skip blocks satisfying $\operatorname{dist}(\ell,\operatorname{box}(B))^2\ge D_B$. 
Remaining blocks update distances and maxima in parallel, and a reduction over block maxima selects the next landmark.
This preserves the Gonzalez sequence, and thus its approximation guarantee, while being more than an order of magnitude faster than QuickFPS when the subsampling ratio is large.
Details in \cref{sec:app_impl}.

\subsection{Point masking in filtration computations}

For $\sigma\in\Del(L)$, the exact Flood filtration value
is $f(\sigma)=\max_{p\in\hull{\sigma}}d(p,X)$. 
Following~\cite{Graf2025a}, we approximate it using finite probe sets $P_\sigma\subseteq\hull{\sigma}$ and admit $\sigma$ at radius $r$ if $P_\tau\subseteq X_r, \, \forall\tau\subseteq\sigma$.
This underestimates filtration values by at most $d_H(P_\sigma, \hull \sigma)$ and requires evaluating $d(p,X)$ only at the probes $p \in P_\sigma$.
We show how to accelerate these computations.

\textbf{Original method.}
The original algorithm uses two levels of point filtering.
For each simplex $\sigma$, it constructs an enclosing ball $B(c_\sigma,r_\sigma)$ and shows that restricting the computation to $X_\sigma^{\mathrm{orig}} :=X\cap B(c_\sigma,\sqrt{2}r_\sigma)$ preserves all probe distances.
The points of $X$ are sorted once along a coordinate axis, and simplices are processed in batches.
At \emph{Level 1}, the admission balls of a batch $\mathcal{B}$ determine a contiguous candidate range $X_{\mathcal{B}}^{\mathrm{orig}}$ in the sorted array.
At \emph{Level 2}, these points are tested against each
simplex's admission ball, producing
$X_\sigma^{\mathrm{orig}} \subseteq  X_{\mathcal{B}}^{\mathrm{orig}}$.

Moreover, the GPU kernel evaluates the remaining $|P_\sigma|\,|X_\sigma^{\mathrm{orig}}| $ point-probe
distances by processing small tiles of probes. 
This keeps the intermediate computation within the limited on-chip memory available to each GPU thread block. 
However, all tiles of a simplex share the same candidate set, even though they occupy different regions of the simplex. 
\emph{This offers an opportunity for finer masking, as each tile could use its own admission region. 
}

\begin{figure}[t]
    \centering
    \definecolor{ghostgray}{RGB}{115,121,128}
\definecolor{cycleorange}{RGB}{220,105,25}   
\colorlet{vbcolor}{cycleorange!95!black}
\definecolor{tileblue}{RGB}{54,118,174}      
\tikzset{
  simplex/.style={draw=black!70, fill=ghostgray!7, line width=.5pt, line join=round},
  fine probe/.style={circle, fill=ghostgray!55, inner sep=0pt, minimum size=1.3pt},
  coarse probe/.style={circle, fill=black!85, inner sep=0pt, minimum size=2.4pt},
  vertex/.style={circle, fill=black, inner sep=0pt, minimum size=3.2pt},
  tile probe/.style={circle, fill=tileblue, inner sep=0pt, minimum size=2.4pt},
  tile/.style={fill=tileblue!12, draw=tileblue!55, line width=.45pt, line join=round},
  mask/.style={line width=.8pt},
  chain/.style={line width=.9pt, line cap=round, line join=round},
  centre/.style={rectangle, fill=black, inner sep=0pt, minimum size=3.6pt},
  input point/.style={rectangle, rotate=45, fill=black, inner sep=0pt, minimum size=2.8pt},
  ring/.style={circle, draw, line width=.6pt, inner sep=0pt, minimum size=4.2pt},
  helper ball/.style={line width=.7pt, line cap=round, dash pattern=on 0pt off 1.6pt},
  thin chain/.style={line width=.5pt, line cap=round, line join=round},
  orig mask/.style={draw=ghostgray!80, line width=.8pt},
  orig ray/.style={draw=ghostgray!80, line width=.5pt},
  zoom/.style={draw=black!45, line width=.35pt},
  lbl/.style={font=\footnotesize, inner sep=1.5pt},
  plbl/.style={font=\footnotesize, anchor=north west, inner sep=0pt},
}

\newcommand{\floodSimplex}{%
  \coordinate (B) at (0,0); \coordinate (C) at (216.18,0); \coordinate (A) at (9.53,73.32);
  \filldraw[simplex] (A)--(B)--(C)--cycle;
  \foreach \j in {0,...,12} {
    \pgfmathtruncatemacro\m{12-\j}
    \foreach \i in {0,...,\m} {
      \pgfmathtruncatemacro\k{12-\i-\j}
      \node[fine probe] at (barycentric cs:B=\k,C=\i,A=\j) {};
    }}%
}
\newcommand{\coarseProbes}{%
  \foreach \j in {0,...,4} {
    \pgfmathtruncatemacro\m{4-\j}
    \foreach \i in {0,...,\m} {
      \pgfmathtruncatemacro\k{4-\i-\j}
      \node[coarse probe] at (barycentric cs:B=\k,C=\i,A=\j) {};
    }}%
  \foreach \v in {A,B,C} \node[vertex] at (\v) {};
}

\newcommand{\tileBase}{%
  \floodSimplex
  \coordinate (cT) at (110.06,30.55); \coordinate (x1) at (115.06,42.88);
  \coordinate (pV) at (barycentric cs:B=3,C=6,A=3); \coordinate (pM) at (barycentric cs:B=1,C=7,A=4); \coordinate (q) at (barycentric cs:B=0,C=6,A=6);
  \filldraw[tile] (barycentric cs:B=0,C=7,A=5)--(barycentric cs:B=0,C=5,A=7)--(barycentric cs:B=2,C=5,A=5)--(barycentric cs:B=3,C=6,A=3)--(barycentric cs:B=1,C=7,A=4)--cycle;
  \foreach \i/\j/\k in {5/5/2,5/6/1,5/7/0,6/4/2,6/5/1,7/4/1,7/5/0} \node[tile probe] at (barycentric cs:B=\k,C=\i,A=\j) {};
  \coarseProbes
  \draw[chain, vbcolor] (cT)--(pV)--(C);
}
\newcommand{\pMball}{%
  \draw[helper ball, tileblue] let \p1=($(q)-(pM)$), \p2=($(x1)-(q)$) in
    (pM) circle ({veclen(\x1,\y1)+veclen(\x2,\y2)});
}

\begin{tikzpicture}[x=0.0015314\linewidth, y=0.0015314\linewidth]
  \useasboundingbox (0,0) rectangle (653,232);
  \clip (0,0) rectangle (653,232);

  \begin{scope}[shift={(53.6,46.71)}]
    \floodSimplex \coarseProbes
    \coordinate (cs) at (108.09,23.23);   
    \coordinate (pV) at (barycentric cs:B=6,C=0,A=6);
    \draw[orig ray] (cs)--($(cs)!1.41421!(A)$);
    \draw[orig mask] let \p1=($(A)-(cs)$) in (cs) circle ({1.41421*veclen(\x1,\y1)});
    \draw[mask, vbcolor] let \p1=($(pV)-(cs)$), \p2=($(A)-(pV)$) in (cs) circle ({veclen(\x1,\y1)+veclen(\x2,\y2)});
    \draw[helper ball, vbcolor] let \p1=($(A)-(pV)$) in (pV) circle ({veclen(\x1,\y1)});
    \draw[chain, vbcolor] (cs)--(pV);
    \coarseProbes
    \node[centre] at (cs) {};
    \node[lbl, anchor=north east] at (pV) {$p_V$};
    \node[lbl, right=2.5pt] at (cs) {$c_\sigma$};
    \node[lbl, text=vbcolor] at (110,143) {Vertex bound};
    \node[lbl, text=ghostgray] at (245,170) {Original mask};
  \end{scope}
  \node[plbl] at (1.5,229) {(a)};

  \begin{scope}[shift={(380.8,46.72)}]
    \tileBase
    \pMball
    \draw[chain, tileblue] (cT)--(pM);
    \node[centre] at (cT) {};
    \draw[mask, vbcolor] let \p1=($(pV)-(cT)$), \p2=($(C)-(pV)$) in
      (cT) circle ({veclen(\x1,\y1)+veclen(\x2,\y2)});
    \draw[mask, tileblue] let \p1=($(pM)-(cT)$), \p2=($(q)-(pM)$), \p3=($(x1)-(q)$) in
      (cT) circle ({veclen(\x1,\y1)+veclen(\x2,\y2)+veclen(\x3,\y3)});
    \node[lbl, text=vbcolor] at (40,160) {Vertex bound};
    \node[lbl, text=tileblue] at (70,92) {Tile bound};
    \draw[zoom] (88.73,7.92) rectangle (136.11,55.41);
    \draw[zoom] (88.73,55.41)--(152.99,179.6) (136.11,7.92)--(262.02,70.31);

    \begin{scope}
      \fill[white] (152.99,70.31) rectangle (262.02,179.6);
      \clip (152.99,70.31) rectangle (262.02,179.6);
      \begin{scope}[shift={(202.08,122.39)}, scale=2.3012, shift={(-110.06,-30.55)}]
        \tileBase
        \pMball
        \draw[helper ball, tileblue] let \p1=($(x1)-(q)$) in (q) circle ({veclen(\x1,\y1)});
        \draw[thin chain, tileblue] (pM)--(q)--(x1);
        \draw[chain, tileblue] (cT)--(pM);
        \node[input point] at (x1) {};
        \node[centre] at (cT) {};
        \node[ring, vbcolor] at (pV) {};
        \node[ring, tileblue] at (pM) {};
        \node[ring, tileblue] at (q) {};
        \node[lbl, anchor=north east] at (pV) {$p_V$};
        \node[lbl, anchor=north] at (pM) {$p_M$};
        \node[lbl, anchor=north east, xshift=-.8pt, yshift=-.5pt] at (cT) {$c_T$};
        \node[lbl, anchor=east, xshift=1.5pt, yshift=1.3] at (q) {$q^*$};
        \node[lbl, anchor=west] at (x1) {$x$};
      \end{scope}
    \end{scope}
    \draw[black!80, line width=.4pt] (152.99,70.31) rectangle (262.02,179.6);
  \end{scope}
  \node[plbl] at (362.3,229) {(b)};
\end{tikzpicture}
    \caption{
    \textbf{(a)} The original mask of radius $\sqrt{2}r_\sigma$ (gray) and the vertex bound mask (orange), whose radius is attained at $p_V$.
    \textbf{(b)} For a tile $T$ (light blue), the vertex-bound mask (orange) and the 
    tile bound
    one (blue), with radii attained at $p_V$ and $p_M$, respectively. The segment chains realize the admission radii, and the blue one uses probe $q^*$ and point $x_1$.
    }
    \label{fig:masking}
\end{figure}
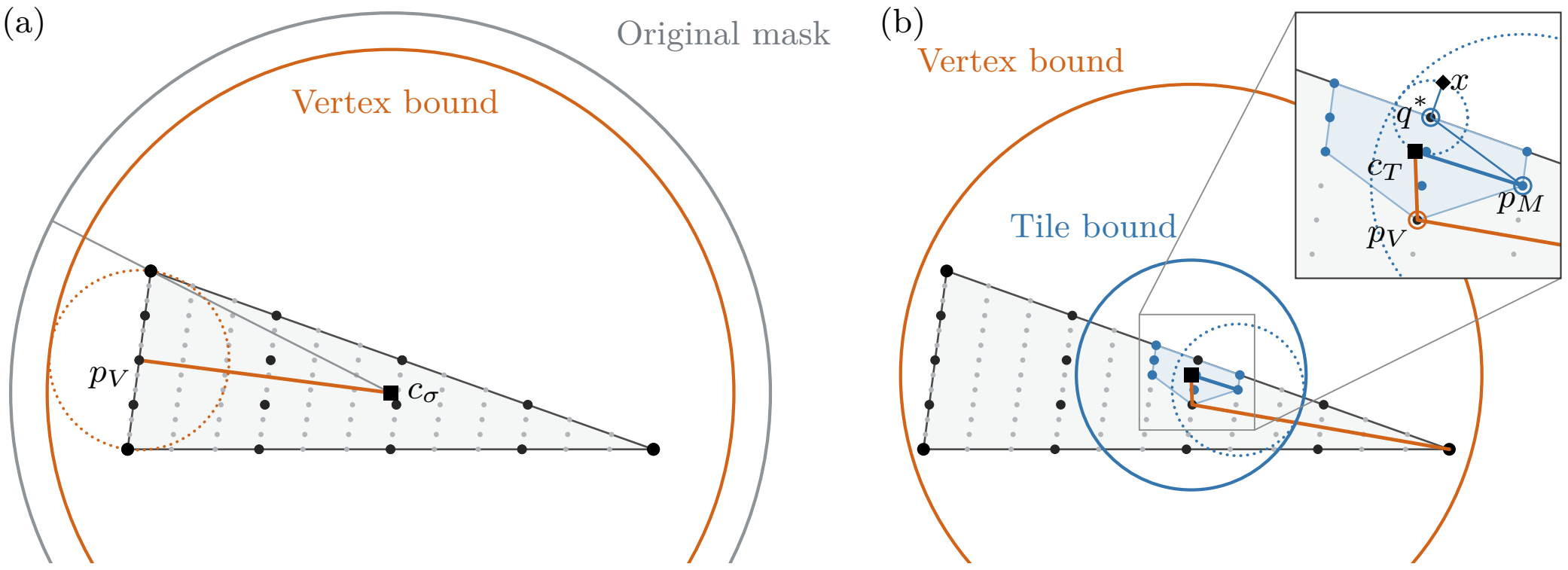

\textbf{Outline.}
We retain batch-level range selection, construct probe-dependent simplex masks for Level 2, and introduce an additional tile-specific filtering step.
In particular, after sorting $X$, we complete the following steps within each batch.

\begin{enumerate}
    \item \emph{Prepare probes and simplex admission balls.}
    For each simplex $\sigma$, choose a small coarse probe
    set $Q_\sigma\subseteq\operatorname{conv}(\sigma)$
    containing its vertices.
    Since these vertices belong to $X$, distances to them
    provide simple upper bounds on nearest-point
    distances.
    Use these bounds to construct a shared admission ball
    $A_\sigma$ preserving nearest points for every
    probe in $P_\sigma\cup Q_\sigma$.

    \item \emph{Apply batch-level filtering (Level 1).}
    Project the admission balls onto the sorting axis
    and locate a contiguous point range $X_{\mathcal{B}}$ spanning their
    projections.
    
    \item \emph{Apply simplex-level filtering (Level 2).}
    Test points in $X_{\mathcal{B}}$ against each simplex ball
    $A_\sigma$, retaining its candidate list
    $X_\sigma$.
    This list serves both the coarse and fine probes.

    \item \emph{Apply tile-level filtering (Level 3). }
    Partition $P_\sigma$ into spatially coherent tiles.
    For each tile $T$, construct an admission region $A_T$ using the distances from the coarse probes $Q_\sigma$ to $X_\sigma$. 
    Filter the simplex list to obtain the set $X_T:=X_\sigma\cap A_T$.

    \item \emph{Evaluate fine probes.}
    For each tile $T$, compute $d(p, X_T)$ for every $p\in T$.
    These distances equal $d(p,X)$.
    Then obtain the filtration values by taking maxima over probes.
\end{enumerate}
Compared with the original method, the simplex masks use the actual probe locations, and the additional tile masks
incorporate distances to the full cloud.

\textbf{Simplex-level masking.}
To construct the initial simplex mask, we need a bound that can be computed before evaluating any distances to the point cloud.
We first establish a general recipe for obtaining distance-preserving filters for a set of probes $P$. 

\begin{restatable}{lemma}{LemCertifiedPointMasking}
\label{lem:certified-point-masking}
Let $P, X\subset\mathbb{R}^d$ be nonempty finite sets,
and let $u: P\to[0,\infty)$ be an upper bound $d(p,X)\le u(p)$ for every $p\in P$.
For any $c\in\mathbb{R}^d$, define
$\rho_u(c):=\max_{p\in P}(u(p)+\|p-c\|)$.
Then, $d(p,X) = d\bigl(p,X\cap B(c,\rho_u(c))\bigr)$ for every $p\in P$ and $c\in \mathbb R^d$.
\end{restatable}

The lemma allows us to replace the evaluation of $|P||X|$ point-probe distances by the construction of a candidate set $X\cap B(c,\rho_u(c))$ and the evaluation of distances only to these points. The effectiveness of this approach depends on obtaining tight upper bounds $u(p)$ at low computational cost and choosing a center $c$ such that the resulting radius $\rho_u(c)$ is small.

Let $V_\sigma$ denote the vertices of $\sigma$.
Since $V_\sigma\subseteq X$, the vertex bound $u_V(p):=\min_{v\in V_\sigma}\|p-v\|$ satisfies $u_V(p)\ge d(p,X)$ and requires only distances to the simplex vertices.
The original method exploits this bound through the inequality
$u_V(p)+\|p-c_\sigma\|\leq\sqrt{2}r_\sigma$.
Rather than using this uniform bound, we evaluate the expression directly at the probe locations, \ie, we apply \cref{lem:certified-point-masking} with $P=P_\sigma\cup Q_\sigma$, $u=u_V$ and the original enclosing ball $B(c_\sigma, r_\sigma)$ of $\sigma$.
This provides an admission ball $A_\sigma:=B(c_\sigma,\rho_\sigma)$,
where $\rho_\sigma :=\max_{p\in P_\sigma\cup Q_\sigma}  \bigl(u_V(p)+\|p-c_\sigma\|\bigr)$.
Since $\rho_\sigma \leq \sqrt{2}\, r_\sigma$, the filter
ball is no larger than the original one, see \cref{fig:masking}\textbf{(a)}.

We filter the points using the same
two-stage procedure as the original method, extracting first a range of points $X_{\mathcal{B}}$, and then obtaining $X_\sigma=X_{\mathcal{B}}\cap A_\sigma =X\cap A_\sigma$.
For the same batch, sorting axis, and enclosing balls,
the smaller radii guarantee
$X_{\mathcal B}\subseteq X_{\mathcal B}^{\mathrm{orig}}$ and $X_\sigma\subseteq X_\sigma^{\mathrm{orig}}$.

\textbf{Tile-level masking.}
While the simplex-level admission balls exploit the actual probe locations, they still rely on distances to the simplex vertices as upper bounds. At the tile level, we can improve the masking by (i) incorporating information about the point cloud to obtain tighter bounds and by (ii) exploiting the spatial locality of probes within each tile.

First, to obtain tighter upper bounds without evaluating the distances from all fine probes to $X$, we evaluate the distances from the coarse probes $Q_\sigma$ to $X_\sigma$. 
Since $X_\sigma\subseteq X$, the triangle inequality gives the tile bound
$
    d(p,X) 
    \le \min_{q\in Q_\sigma}
    \bigl(d(q,X_\sigma)+\|p-q\|\bigr)
    =:u_Q(p)
$ for all $p\in T$, and as the simplex mask preserves the coarse distances, $d(q,X_\sigma)=d(q,X)$, this bound is as tight as one computed from the full cloud.
Second, we observe that spatially coherent tiles facilitate small admission radii $\rho_T(c):=
    \max_{p\in T}
    \bigl(u_Q(p)+\|p-c\|\bigr)
    $,
and therefore precompute tiles as equal-sized clusters of barycentric coordinates using balanced $k$-means.

\begin{figure}[t]
    \centering
    \begin{tikzpicture}
\definecolor{scaleours}{HTML}{2A78D6}
\definecolor{scaleorig}{HTML}{EB6834}
\definecolor{scalealpha}{HTML}{1BAF7A}
\pgfplotsset{
  ours/.style={color=scaleours, mark=*, mark size=1.25pt, line width=1pt},
  orig/.style={color=scaleorig, mark=square*, mark size=1.15pt, line width=1pt},
  alpha/.style={color=scalealpha, mark=triangle*, mark size=1.6pt, line width=1pt},
  alpha ref/.style={color=scalealpha, dashed, line width=1pt, forget plot},
}
\begin{groupplot}[
  group style={group size=4 by 1, horizontal sep=0.03\linewidth, y descriptions at=edge left},
  scale only axis, width=0.205\linewidth, height=0.16\linewidth,
  xmode=log, ymode=log, ymin=0.02, ymax=5000, ytick={0.1,1,10,100,1000},
  grid=major, major grid style={black!12, line width=0.4pt},
  tick align=outside, tick pos=left, tick label style={font=\fontsize{6}{7}\selectfont},
  label style={font=\fontsize{6}{7}\selectfont}, xlabel style={yshift=0.6ex}, ylabel shift=-4pt,
  yticklabel style={inner xsep=1pt},
  title style={font=\footnotesize, yshift=-0.8ex},
  ylabel={Time (s)},
  every axis plot/.append style={line join=round},
]
\nextgroupplot[title={$|L| = 1{,}000$}, xmin=2e3, xmax=1.6e8, xtick={1e4,1e5,1e6,1e7,1e8}, xlabel={Number of points $|X|$},
  legend to name=scalinglegend, legend columns=3, reverse legend,
  legend style={draw=black!70, line width=0.4pt, font=\small, /tikz/every even column/.append style={column sep=1.2em}}]
\addplot[alpha] coordinates {(3000,0.1083) (10000,0.4349) (30000,1.764) (100000,7.799) (300000,27.38) (1e+06,107.1) (3e+06,385.1) (1e+07,1926)};
\addlegendentry{Alpha}
\addplot[orig] coordinates {(3000,0.1263) (10000,0.1313) (30000,0.1454) (100000,0.2076) (300000,0.3811) (1e+06,0.9643) (3e+06,2.638) (1e+07,9.103) (3e+07,28.96) (1e+08,109.6)};
\addlegendentry{Flood (original)}
\addplot[ours] coordinates {(3000,0.07132) (10000,0.072) (30000,0.07188) (100000,0.07832) (300000,0.0962) (1e+06,0.1166) (3e+06,0.1675) (1e+07,0.3687) (3e+07,1.017) (1e+08,4.477)};
\addlegendentry{Flood (this work)}
\nextgroupplot[title={$|L| = 3{,}000$}, xmin=2e3, xmax=1.6e8, xtick={1e4,1e5,1e6,1e7,1e8}, xlabel={Number of points $|X|$}]
\addplot[alpha] coordinates {(3000,0.1083) (10000,0.4349) (30000,1.764) (100000,7.799) (300000,27.38) (1e+06,107.1) (3e+06,385.1) (1e+07,1926)};
\addplot[orig] coordinates {(3000,0.4035) (10000,0.4033) (30000,0.4206) (100000,0.4849) (300000,0.6987) (1e+06,1.418) (3e+06,3.448) (1e+07,11.2) (3e+07,35.45) (1e+08,131.6)};
\addplot[ours] coordinates {(3000,0.2094) (10000,0.2084) (30000,0.2131) (100000,0.225) (300000,0.2548) (1e+06,0.3285) (3e+06,0.3827) (1e+07,0.6417) (3e+07,1.458) (1e+08,5.372)};
\nextgroupplot[title={$|X| = 10^{6}$}, xmin=2.2e2, xmax=4e4, xlabel={Number of landmarks $|L|$}]
\addplot[alpha ref] coordinates {(2.2e2,107.1) (4e4,107.1)};
\addplot[orig] coordinates {(300,0.6904) (1000,0.9643) (3000,1.418) (10000,2.664) (30000,6.402)};
\addplot[ours] coordinates {(300,0.04998) (1000,0.1166) (3000,0.3285) (10000,1.069) (30000,3.37)};
\nextgroupplot[title={$|X| = 10^{7}$}, xmin=2.2e2, xmax=4e4, xlabel={Number of landmarks $|L|$}]
\addplot[alpha ref] coordinates {(2.2e2,1926) (4e4,1926)};
\addplot[orig] coordinates {(300,7.245) (1000,9.103) (3000,11.2) (10000,14.94) (30000,21.99)};
\addplot[ours] coordinates {(300,0.2528) (1000,0.3687) (3000,0.6417) (10000,1.578) (30000,4.626)};
\end{groupplot}
\coordinate (groupmid) at ($(group c1r1.outer south west)!0.5!(group c4r1.outer south east)$);
\node[anchor=north, yshift=-0.4em] at (groupmid) {\pgfplotslegendfromname{scalinglegend}};
\end{tikzpicture}%
    \caption{Runtime on Swisscheese point clouds, scaling the number of points and landmarks. We compare our Flood implementation (blue), the original (orange), and the Alpha complex (green).}
    \label{fig:scaling}
\end{figure}
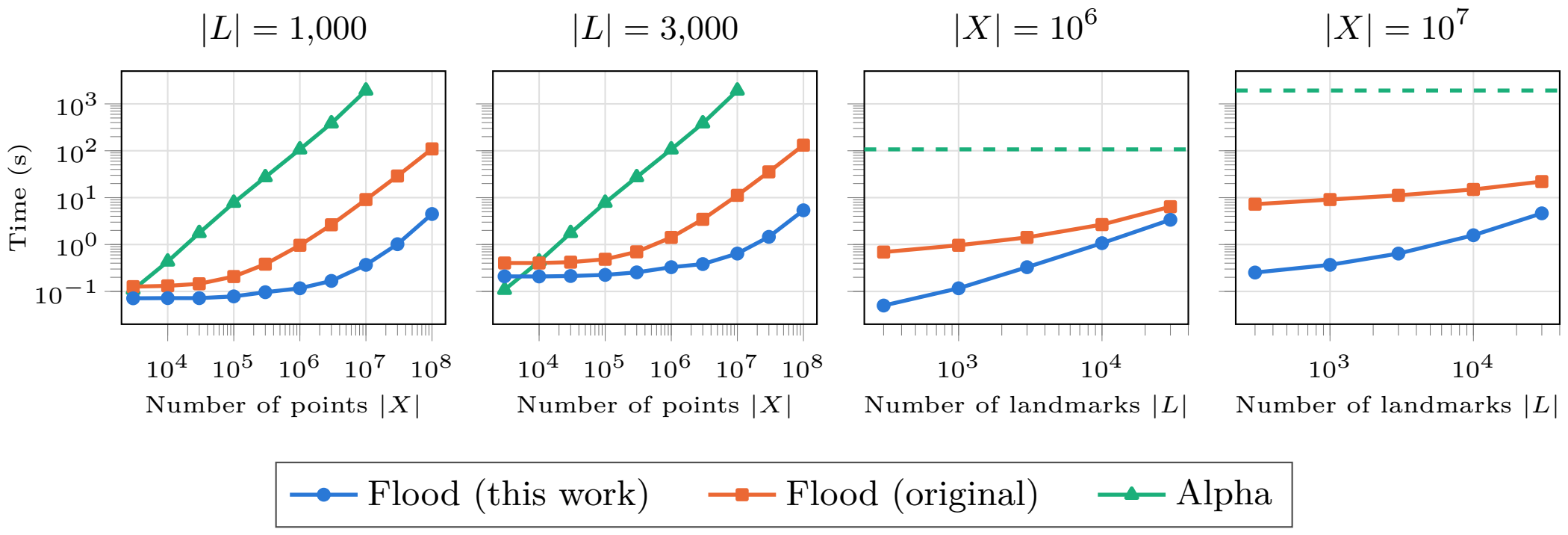

\section{Experimental evaluation}
\label{sec:experiments}

In this section, we provide an experimental evaluation of
the practical speedups achieved by our
algorithmic improvements, examining their effect on the Flood persistence pipeline.
We benchmark the full pipeline, including landmark selection, Flood complex construction, and PH computation, on the Swisscheese point clouds (3k to 100M points), RV-A89 (12M points) and Coral (10M) from \cite{Graf2025a}, and on Lucy (14M) from the Stanford 3D scanning repository.

We first examine scalability on the synthetic Swisscheese point clouds by varying the input size and landmark budget separately.
Since pruning becomes more effective as the number of candidate points grows, the speedup over the original implementation increases with the cloud size, as shown in \cref{fig:scaling}. It also grows to three orders of magnitude faster than Alpha.
At fixed input size, increasing the landmarks reduces our relative advantage. This is mainly caused by shared CPU overhead, including the PH computation.

We next break down the runtime of individual components of the pipeline to identify sources of the improvements and the remaining bottlenecks. We use 2k landmarks, results with 10k landmarks are deferred to \cref{sec:app_exp}.
We compare the original implementation (\emph{before}) with our optimized one (\emph{after}) in \cref{tab:breakdown}.
\begin{table}[t]
    \centering
    \caption{Runtime breakdown of the Flood pipeline ($|L|=2$k) before and after our optimizations.}
    \small\setlength{\tabcolsep}{4pt}
    \begin{tabular}{lrrrrrrrr}
    \toprule
    & \multicolumn{2}{c}{Swiss cheese (1M)} & \multicolumn{2}{c}{RV-A89 (12M)} & \multicolumn{2}{c}{Coral (10M)} & \multicolumn{2}{c}{Lucy (14M)} \\
    \cmidrule(lr){2-3}\cmidrule(lr){4-5}\cmidrule(lr){6-7}\cmidrule(lr){8-9}
    Step (s) & before & after & before & after & before & after & before & after \\
    \midrule
    Landmark selection      & 0.180 & 0.011 & 1.52  & 0.025 & 1.13  & 0.022 & 1.57  & 0.026 \\
    Delaunay triangulation  & 0.017 & 0.015 & 0.017 & 0.015 & 0.019 & 0.017 & 0.019 & 0.018 \\
    Level 1: batch range & 0.006 & 0.001 & 0.008 & 0.001 & 0.009 & 0.002 & 0.009 & 0.002 \\
    Level 2: simplex filter & 0.047 & 0.023 & 0.297 & 0.092 & 0.293 & 0.077 & 0.422 & 0.143 \\
    Level 3: tile filter    & --    & 0.066 & --    & 0.289 & --    & 0.451 & --    & 1.77 \\
    Filtration computation  & 0.674 & 0.012 & 9.22  & 0.086 & 14.90 & 0.298 & 42.15 & 1.20 \\
    Other                   & 0.169 & 0.065 & 0.231 & 0.079 & 0.250 & 0.084 & 0.274 & 0.102 \\ 
    PH computation & 0.028 & 0.028 & 0.017 & 0.017 & 0.018 & 0.017 & 0.017 & 0.016 \\
    \midrule
    Total & 1.12 & 0.222 & 11.31 & 0.600 & 16.62 & 0.969 & 44.46 & 3.27 \\
    Speedup & & \textbf{5.1$\times$} & & \textbf{18.8$\times$} & & \textbf{17.2$\times$} & & \textbf{13.6$\times$} \\
    \bottomrule
    \end{tabular}
    \label{tab:breakdown}
\end{table}
Our implementation substantially reduces landmark selection and filtration evaluation, the dominant costs of the
original pipeline.
The additional tile-filtering work is more than compensated by the savings in the subsequent distance computations, reducing the overall runtime by around one order of magnitude.

\bibliography{references}

\section*{AI Statement}

We used large language models (LLMs) for automated search for sharpness and counterexamples. They were also used to produce initial proofs of the approximation and structural results through iterative discussions, in which we proposed and refined proof strategies. While these initial proofs appeared correct and were obtained much faster than what would have been possible without AI, they were often difficult to parse. Substantial effort was then spent in turning these proofs into simpler and cleaner arguments, sometimes overhauling the proofs entirely, and in presenting them in a clear and understandable form.

The central ideas underlying the reported computational speedups originated with the authors. We used coding agents to profile the implementation, identify bottlenecks, test proposed changes, and implement parts of the optimized pipeline.

\newpage

\section*{Appendix}
\appendix
\section{Deferred proofs} \label{sec:proofs}

\begin{remark}[Alpha retraction for closed balls]
    \label{rem:alpha_retraction}    
    Throughout, we use that for finite $L\subseteq\mathbb R^d$ in general position and every $r\ge0$, $L_r$ deformation retracts onto $A_r=|\alc_r(L)|$.
    For balls in general position, \cite{edelsbrunner1993} constructs a deformation retraction of $\interior L_r$ onto $A_r$. However, on the closed set $L_r$ it may not be continuous if $r$ is a filtration value of some simplex. For example, if $L=\{p,q\}$ and $r$ is half their distance, then the map from \cite{edelsbrunner1993} is the nearest-point projection onto $L$, which is not continuous at the midpoint of $pq$. 

    We may choose a slightly larger radius $s>r$ with balls in general position and no Alpha filtration value in $(r,s]$.
    As $L_r\subseteq\interior L_s$ and $A_s=A_r$, restricting the retraction of $\interior L_s$ onto $A_s$ gives a retraction $f_r\colon L_r\to A_r$, homotopic to $\mathrm{id}_{L_r}$ within $L_s$. By the functorial nerve theorem~\cite{Bauer2023}, $L_r\hookrightarrow L_s$ is a homotopy equivalence, so $f_r$ is homotopic to $\mathrm{id}_{L_r}$ also within $L_r$, though this homotopy may not fix $A_r$.
    Yet, as both sets are compact and semialgebraic, $(L_r,A_r)$ is a CW-pair, so it satisfies the homotopy extension property. Thus, by \cite[Cor.~0.20]{Hatcher02}, $A_r$ is a deformation retract of $L_r$.
\end{remark}
\subsection{Section~\ref{sec:arbitrary_points}}

\LemPrelimFactorization*
\begin{proof}[Proof of \cref{lem:prelim:factorization}]
    The assumed factorization implies that $\image \eta^{\varepsilon}_\bullet \subseteq \image \beta_{\bullet+\varepsilon}$. In particular,  $\image \eta^\varepsilon_\bullet$ vanishes in $\coker \beta_{\bullet+\varepsilon} = V_{\bullet+\varepsilon} / \image \beta_{\bullet+\varepsilon}$, and thus, $\coker \beta_{\bullet}$ is an $\varepsilon$-trivial persistence module.
\end{proof}

\LemInclusions*
\begin{proof}[Proof of \cref{lem:inclusions}] 
    The second inclusion holds by the definition of $\flc_r(X,L) = \{\sigma \in \Del(L)\colon \hull{\sigma} \subseteq X_r\}$.

    For the first inclusion, we observe that a simplex $\sigma \in \Del(L)$ is in $\alc_r(L)$ if and only if $\bigcap_{v\in \sigma} \VC(v,L) \cap B_r(v) \neq \emptyset$, where $\VC(v,L)$ denotes the Voronoi cell of $v$ with respect to $L$.
    Thus, there is some $z$ in this intersection. In particular, $d(z,v) \le r$ for every vertex $v\in \sigma$.
    Now, let $p\in \hull{\sigma}$, \ie, $p = \sum_{v\in \sigma} a_v v$ with each $a_v\ge 0$ and $\sum_{v\in \sigma} a_v = 1$. 
    Averaging the identity $d(z,v)^2 = d(z,p)^2 + d(p,v)^2 + 2\langle z-p,\, p-v\rangle$ with weights $a_v$ gives
    \begin{equation*}
        \sum_{v\in\sigma}a_v\,d(p,v)^2
        = \sum_{v\in\sigma}a_v\,d(z,v)^2-d(z,p)^2 
        \le \sum_{v\in\sigma}a_v\,d(z,v)^2
        \le r^2
        \enspace.
    \end{equation*}
    Thus, $d(p,v)\le r$ for at least one $v\in\sigma$, and as $\sigma \subseteq L \subseteq X$, we conclude $p\in X_r$.
Finally, as $p\in \hull \sigma$ was arbitrary, we have $\hull \sigma \subseteq X_r$, and hence $\sigma \in \flc_r(X,L)$.
\end{proof}

\LemFactorization*
\begin{proof}[Proof of \cref{lem:factorization}]
      The $\delta$-triviality of $\coker \beta_\bullet$ follows directly from \cref{lem:prelim:factorization} once the factorization is established. 
    For the latter, observe that the inclusion $A_{r+\delta}\hookrightarrow X_{r+\delta}$ factors in two different ways, through $L_{r+\delta}$ and through $F_{r+\delta}$ as shown in the following commutative diagram
    \[
    \begin{tikzcd}[column sep=large, row sep=large]
    A_{r+\delta}
        \arrow[r, hook]
        \arrow[d, hook]
    &
   F_{r+\delta}
        \arrow[d, hook]
    \\
    L_{r+\delta}
        \arrow[r, hook]
    &
    X_{r+\delta}
    \end{tikzcd}
    \]
    The inclusion $L_{r+\delta} \subseteq X_{r+\delta}$ is obvious. 
    \Cref{eq:inclusions} provides the inclusions for route through $F_{r+\delta}$, and also the inclusion $A_{r+\delta} \subseteq L_{r+\delta}$ when applied for the pair $(L,L)$. Importantly, the latter induces an isomorphism in homology, as $L_{r+\delta}$ deformation retracts onto $A_{r+\delta}$ \cite{edelsbrunner1993}. 
    Thus, together with the assumed $X_r\subseteq L_{r+\delta}$, we obtain the following induced commutative diagram, which proves that $H_n(X_r) \to H_n(X_{r+\delta})$ factors through $H_n(F_{r+\delta}) \to H_n(X_{r+\delta})$.

    \begin{equation}
    \begin{tikzcd}[
        column sep=large,
        row sep=large
    ]
    &
    H_n\left(A_{r+\delta}\right)
        \arrow[r]
        \arrow[d, leftrightarrow, "\cong"]
    &
    H_n\left(F_{r+\delta}\right)
        \arrow[d]
    \\
    H_n(X_r)
        \arrow[r,]
        \arrow[rr, bend right=15]
    &
    H_n(L_{r+\delta})
        \arrow[r]
    &
    H_n(X_{r+\delta})
    \end{tikzcd}
    \end{equation}
    We note that both factors are compositions of inclusion-induced homomorphisms or inverses of inclusion-induced isomorphisms. Therefore, they commute with the persistence structure maps. 
    With $\delta = d_H(X,L)$ the inclusion $X_r \subseteq L_{r+\delta}$ is valid for all $r\ge 0$.
    Thus, the pointwise factorizations assemble into a factorization by morphisms of persistence modules.
\end{proof}

\LemFloodingHomologyBridge*
\begin{proof}[Proof of \cref{lem:flooding_homology_bridge}]
    We write $\xi = \sum_\sigma a_\sigma \sigma$ where the sum ranges over all $k$-simplices of $K$. 
    We fix a $k$-simplex $\tau \in \supp \xi$, i.e. with $a_\tau \neq 0$, with $\relint \hull \tau$ open in $M$ and show that $\relint \hull \tau \subseteq S$. As $S$ is closed, this then gives $\hull \tau = \operatorname{cl} \relint \hull \tau \subseteq \operatorname{cl} S = S$. 
    
    So let $p \in \relint \hull \tau$. We consider the relative homology group $H_k(M, M\setminus \{p\})$. Since $\relint \hull \tau$ is an open neighborhood of $p$ in $M$, excision and the deformation retraction of $\hull \tau\setminus \{p\}$ onto $\partial \hull \tau$ give the isomorphisms of homology groups 
    \begin{equation}
        H_k(M,M\setminus \{p\}) \cong H_k(\hull \tau, \hull \tau \setminus \{p\}) \cong H_k(\hull \tau, \partial \hull \tau) = \langle [\tau] \rangle
        \enspace.
    \end{equation}

    Since simplices of $K$ meet only in a common face, the assumption $p \in \relint \hull \tau$ ensures that there is no simplex $\sigma\neq \tau$ of dimension at most $k$ such that $p\in \hull \sigma$. In particular, any $(k-1)$-simplex in $\supp \partial \xi$ misses $p$, and thus 
    $[\xi]$ is a well-defined relative homology class in $H_k(M, M\setminus \{p\})$.
    Moreover, any $k$-simplex in $\supp \xi$ other than $\tau$ misses $p$ as well, and thus $[\xi] = a_\tau [\tau] \in H_k(M, M\setminus \{p\})$. 

    We now consider the chain $\eta \in C_k(S)$.    
    By assumption $\xi-\eta \in B_k(M)$ is a boundary, and therefore a cycle. Consequently, $\partial \eta = \partial \xi$, which misses $p$, and thus $[\eta]$ is a well-defined relative homology class in $H_k(M, M\setminus \{p\})$. As $\xi-\eta$ is a boundary, this class is just $[\eta] = [\xi] = a_\tau [\tau]\neq 0$.
    But $[\eta] \neq 0$ can only hold if $p \in S$, as otherwise $S\subseteq M\setminus \{p\}$, which would imply $\eta \in C_k(M\setminus \{p\})$, and therefore $[\eta] = 0$ in $H_k(M, M\setminus \{p\})$.
\end{proof}

\LemLocalization*
\begin{proof}[Proof of \cref{lem:localization}]
\label{proof:factorization}
    For brevity, we use the notation
    $K:=|\Del(L)|$ and
    $P_r:= F_r \cup (X_r \cap |\Del (L)^{(d-1)}|)$ where $\Del (L)^{(d-1)}$ denotes the $(d-1)$-skeleton. 
    As all sets are semialgebraic and compact, 
    we triangulate $K$ such that $X_r\cap K$, $F_r$, $P_r$ and all simplices of $\Del(L)$ are subcomplexes. To lighten notation, we also identify each $d$-simplex $T$ with its realization $\hull T$.

    \vskip1ex
    \emph{Claim: $H_{d-1}(P_r,F_r)=0$.}
    Let $M:=F_r\cup|\Del(L)^{(d-1)}|$. Then $F_r\subseteq P_r \subseteq M$, and 
    by the long exact sequence of this triple,
    $H_d(M,P_r)\to H_{d-1}(P_r,F_r)\to H_{d-1}(M,F_r)$ is exact. 
    Moreover, as all $d$-simplices of $M$ lie in $F_r$, we have $H_d(M,P_r)=0$, so $ H_{d-1}(P_r,F_r)\to H_{d-1}(M,F_r)$ is injective.
    Now, let $[c] \in H_{d-1}(P_r,F_r)$. Its image in $H_{d-1}(M,F_r)$ can be represented by a simplicial chain of $\Del(L)$, say $\xi \in C_{d-1}(M)$, supported on $(d-1)$-simplices $\tau \not\in \flc_r(X,L)$.
    Since $c$ and $\xi$ represent the same relative class of $H_{d-1}(M,F_r)$, $\xi-c=\partial b+f$ for a chain $b$ in $M$ and a chain $f$ in $F_r$. 
    In particular, $\eta:=c+f$ satisfies $\eta \in C_{d-1}(P_r)$ and $\xi-\eta=\partial b$, \ie, the hypothesis of \cref{lem:flooding_homology_bridge}.
    Moreover, the relative interior of each $(d-1)$-simplex $\tau \in \supp \xi$ is open in $M$.
    Indeed, if $\tau$ were a face of a $d$-simplex of $\Del(L)$ contained in $M$, that $d$-simplex would belong to $\flc_r(X,L)$, and hence so would its face $\tau$, contradicting $\tau\notin\flc_r(X,L)$.
    Thus, \cref{lem:flooding_homology_bridge} with $S=P_r$ implies $\hull\tau\subseteq P_r\subseteq X_r$, \ie, $\tau\in\flc_r(X,L)$, for every $\tau\in\supp\xi$.
    As $\xi$ is supported on $(d-1)$-simplices not in $\flc_r(X,L)$, this means $\supp\xi=\emptyset$, \ie, $\xi=0$.
    Hence, the image of $[c]$ vanishes, and injectivity gives $[c]=0$.

\vskip1ex
\emph{Claim: $H_{d-1}(X_r \cap K, F_r)$ injects into $H_{d-1}(X_r\cap K,P_r)$.}
    By the long exact sequence of the triple $F_r\subseteq P_r \subseteq X_r \cap K$, $H_{d-1}(P_r,F_r) \to H_{d-1}(X_r\cap K,F_r) \to H_{d-1}(X_r\cap K,P_r)$ is exact, and, as shown above, $H_{d-1}(P_r,F_r)=0$.
    Hence, $H_{d-1}(X_r\cap K,F_r) \to H_{d-1}(X_r\cap K,P_r)$ is injective.

    \vskip1ex
\emph{Claim: $H_{d-1}(X_r\cap K,P_r) \cong \bigoplus_T \tilde H^{0}(U_r(T))$.}
    As $P_r$ is a subcomplex of $X_r\cap K$, we have $H_{d-1}(X_r\cap K,P_r)\cong\tilde H_{d-1}((X_r\cap K)/P_r)$.
    Two distinct $d$-simplices intersect only in $|\Del(L)^{(d-1)}|$, so the sets $X_r\cap T$ pairwise intersect only in $P_r$, and $(X_r\cap K)/P_r$ is the wedge sum of the spaces $(X_r\cap T)/(P_r\cap T)$.
    As the reduced homology of a wedge is the direct sum of the reduced homologies of its summands, it suffices to show $\tilde H_{d-1}((X_r\cap T)/(P_r\cap T))\cong\tilde H^0(U_r(T))$ for every $d$-simplex $T$.
    If $T\in\flc_r(X,L)$, then $P_r\cap T=T$ and $U_r(T)=\emptyset$, so both sides vanish.
    Otherwise, every face of $T$ in $\flc_r(X,L)$ is a proper face, so $P_r\cap T=X_r\cap\partial T$.
    The inclusion $X_r\cap T\subseteq T$ then induces an embedding of $(X_r\cap T)/(X_r\cap\partial T)$ into $T/\partial T\cong S^d$ with complement $\relint T\setminus X_r=U_r(T)$, and Alexander duality gives the claim.

\vskip1ex
\emph{Claim: Naturality.}
We have shown that for every $r \ge 0$, there is an injection 
\begin{equation}
    H_{d-1}(X_r \cap K, F_r) \hookrightarrow \bigoplus_T \tilde H^{0}(U_r(T))
    \enspace.
\end{equation}
These injections commute with the structure maps of the persistence modules, and therefore glue to an injection between persistence modules.
Indeed, all maps above are either induced by inclusions, or quotient and wedge-sum isomorphisms, or given by Alexander duality. All of these operations are within singular homology and thus do not depend on the specific triangulation at a certain $r$. Moreover, they are natural with respect to the inclusions $X_r\cap K\subseteq X_{r'}\cap K$, $F_r\subseteq F_{r'}$ and $P_r\subseteq P_{r'}$ for $r\le r'$.
\end{proof}

\LemSqrtSix*
\begin{proof}[Proof of \cref{lem:sqrt6}]
    For brevity, we denote $\delta := \diam(\sigma)/\sqrt{6}$. 
    Let $p,q \in U_{r+\delta}$ and let $m \in \hull{\sigma}$.
    Since $d(\cdot, X)$ is $1$-Lipschitz, $m$ satisfies 
    \begin{equation}
        d(m,X) \ge \max\big\{d(p,X) - d(p,m), d(q,X) - d(q,m) \big\}
        > r + \delta - \min\big\{d(p,m), d(q,m) \big\}
        \enspace.
    \end{equation}
    In particular, if $m$ lies on the segment from $p$ to $q$, then $\min\big\{d(p,m), d(q,m) \big\} \le d(p,q)/2$, so it suffices to verify $d(p,q) \le 2 \delta$ to establish $d(m,X)> r$.

    Introducing barycentric coordinates $p = \sum_{v\in \sigma} \lambda_v v$ and $q = \sum_{w\in \sigma} \mu_w w$, we have 
    \begin{equation}
        \|p-q\|^2 = \sum_{v,w\in \sigma} \lambda_v \mu_w \|v-w\|^2
        - \sum_{v\in \sigma} \lambda_v \|v-p\|^2 - \sum_{w\in \sigma} \mu_w \|w-q\|^2
        \enspace.
    \end{equation}
    All three terms on the right are bounded in terms of $\delta$.
    First, $\|v-w\|\le \diam(\sigma) = \sqrt 6 \delta$, second, $p \in U_{r+\delta}$ and $\sigma\subseteq X$ implies $\|p-v\|> r + \delta \ge \delta$ for all vertices $v\in \sigma$, and third, the same argument applies to $q$. Thus, 
    $
        \|p-q\|^2 \le 6 \delta^2 - \delta^2 - \delta^2 = 4 \delta^2 ,
    $
    and thus $d(m,X)> r$. Finally, convexity of $\relint \hull \sigma$ gives $m \in \relint \hull \sigma$, and thus $m\in U_r$.
\end{proof}

\PropKernelBeta*
\begin{proof}[Proof of \cref{prop:kernel_beta}]
    \paragraph*{The general case}
    We show that $\tilde H_n(F_r)$ becomes trivial for $r\ge R_{n+1}$, which implies that $\ker \beta_\bullet$ is $R_{n+1}$-trivial.

    Let $\sigma\in\Del(L)$ be a simplex of dimension at most $n+1$, and thus a face of some $(n+1)$-simplex. Denoting by $z$ and $R(\sigma)$ the center and radius of the smallest enclosing ball of $\sigma$, we have $d(z,v)\le R(\sigma)\le R_{n+1}$ for all $v\in \sigma$, so the averaging argument following \cref{eq:inclusions} gives $\hull\sigma\subseteq X_{R_{n+1}}$, \ie, $\sigma\in\flc_{R_{n+1}}(X,L)$.
    Hence, for $s\ge R_{n+1}$, $\flc_s(X,L)$ and $\Del(L)$ have the same $(n+1)$-skeleton.
    In particular, $F_s$ is connected and $H_n(F_s) \cong H_n(\Del(L)) = 0$ for $n>0$. Consequently, in both cases $\beta_s$ is injective. 
    Naturality of $\beta$ then implies that every $c \in \ker \beta_r$ is mapped to zero in $\ker \beta_{r+R_{n+1}}$.    

    \paragraph*{Case $n=0$}
    Let $r\ge 0$ and $\delta:=d_H(X,L)$. Then $X_r\subseteq L_{r+\delta}$, and the latter  retracts onto $A_{r+\delta}$ \cite{edelsbrunner1993} via a map $g$. In particular, $g$ fixes $L\subseteq A_{r+\delta}$ pointwise.
    As $A_{r+\delta}\subseteq F_{r+\delta}$ (see \cref{eq:inclusions}), we obtain a map
    \begin{equation*}
        a_r\colon X_r\hookrightarrow L_{r+\delta}\xrightarrow{\ g\ }A_{r+\delta}\hookrightarrow F_{r+\delta}\enspace,
    \end{equation*}
    such that $a_r(l) = l$ for all $l \in L$. Hence, $a_r\circ(F_r\hookrightarrow X_r)$ and $F_r\hookrightarrow F_{r+\delta}$ agree on $L$.
    Since every path component of $F_r$ contains a vertex $l\in L$, $H_0(F_r)$ is generated by the classes $[l]$, and so $(a_r)_*\circ\beta_r=(F_r\hookrightarrow F_{r+\delta})_*$ in $H_0$.
    Consequently, if $c\in\ker\beta_r$, its image in $H_0(F_{r+\delta})$ is $(a_r)_*(\beta_r(c))=0$, so $\ker \beta_\bullet$ is $\delta$-trivial.

    \paragraph*{Case $n=d-1$}
    We show that $\beta_\bullet$ is injective, \ie, $\beta_r$ is injective for every $r\ge 0$. 
    So let $r\ge 0$ and let $\zeta \in Z_{d-1}(F_r)$ be a cycle such that $\beta_r([\zeta]) = 0$ in $H_{d-1}(X_r)$. We need to show that already $[\zeta] = 0$ in $H_{d-1}(F_r)$. 
    In other words, assuming that $\zeta = \partial \eta$ with $\eta \in C_d(X_r)$ as a singular chain, we need to show that $\zeta = \partial \alpha$ for some $\alpha \in C_d(F_r)$.

    We first observe that since $|\Del(L)| = \hull{L}$ is contractible, we have $H_{d-1}(\Del(L))= 0$ for $d\ge 2$, so there is $\xi \in C_d(\Del(L))$ with $\partial \xi = \zeta$. 
    This chain $\xi$ is our candidate bounding chain of $\zeta$ in $F_r$.

    We apply \cref{lem:flooding_homology_bridge} with $M = \mathbb R^d$, $K=\Del(L)$, $S=X_r$ and $k=d$. The chain $\xi - \eta \in C_d({\mathbb R^d})$ is a cycle as $\partial \xi = \zeta = \partial \eta$, and as $H_d({\mathbb R^d}) = 0$ is also a boundary, \ie, $\xi - \eta \in B_{d}(\mathbb R^d)$. 
    For each $d$-simplex $\tau$, $\relint \hull \tau = \interior \hull \tau$ is open in $\mathbb R^d$. Hence, by \cref{lem:flooding_homology_bridge}, all simplices $\sigma \in \supp \xi$ satisfy $\hull{\sigma} \subseteq X_r$. We conclude that $\sigma \in F_r$ for any $\sigma \in \supp \xi$, and therefore $\xi \in C_d(F_r)$, which gives $\zeta = \partial \alpha$ with $\alpha:= \xi \in C_d(F_r)$.

    \paragraph*{Reduction to $\varepsilon$-triviality of $H_{n+1}(X_{\bullet}\cap K,F_{\bullet})$}
    
    Let $\varepsilon\ge 0$ and $0\le n\le d-1$. 
    We show that $\ker \beta_\bullet$ is $(h+\varepsilon)$-trivial if $H_{n+1}(X_{\bullet}\cap K,F_{\bullet})$ is $\varepsilon$-trivial. 
    Consider for $r\ge 0$ the following commutative diagram. 

    \[
        \begin{tikzcd}[column sep=small]
        & H_{n+1}(X_{r+h}\cap K,F_{r+h}) \arrow[r] \arrow[d,"\partial_{r+h}"]
        & H_{n+1}(X_{r+h+\varepsilon}\cap K,F_{r+h+\varepsilon}) \arrow[d,"\partial_{r+h+\varepsilon}"] \\
        H_n(F_r) \arrow[r] \arrow[d,"\beta_r"']
        & H_n(F_{r+h}) \arrow[r] \arrow[d,"\beta^K_{r+h}"]
        & H_n(F_{r+h+\varepsilon}) \\
        H_n(X_r) \arrow[r,"\pi_*"']
        & H_n(X_{r+h}\cap K) &
        \end{tikzcd}
    \]
    All non-labeled arrows are structure maps, $\pi$ denotes the nearest-point projection onto $K:=\hull L=|\Del(L)|$ and $\beta^K_\bullet := (F_\bullet \hookrightarrow X_\bullet \cap K)_*$.
    Moreover, $\partial_r$ denotes the connecting homomorphism of the long exact sequence of the pair  $(X_r\cap K,F_r)$, thus the middle vertical sequence is exact. 
    The upper-right square commutes due to the naturality of connecting homomorphisms. The lower-left square commutes as we show below.
    
    Let $y\in X_r$ and choose $x\in X$ with $\|y-x\|\le r$. Since $\pi$ is $1$-Lipschitz and $\|\pi(x)-x\|=d(x,K)\le h$, we get $\|\pi(y)-x\|\le r+h$, so $\pi$ maps $X_r$ into $X_{r+h}\cap K$.
    Moreover, $\pi$ fixes $F_r\subseteq K$ pointwise, so $\pi\circ(F_r\hookrightarrow X_r) = F_r\hookrightarrow X_{r+h}\cap K = (F_{r+h}\hookrightarrow X_{r+h}\cap K)\circ(F_r\hookrightarrow F_{r+h})$.
    Inserting the definitions of $\beta_\bullet$ and $\beta^K_\bullet$ into the induced map in homology then gives $\beta^K_{r+h}\circ(F_r\hookrightarrow F_{r+h})_*=\pi_*\circ\beta_r$.

    We show that every $c\in \ker \beta_r$ maps to zero in $\ker \beta_{r+h+\varepsilon} \subseteq H_n(F_{r+h+\varepsilon})$. 
    First, commutativity of the lower-left square implies that the image $c'\in H_n(F_{r+h})$ of $c$ lies in $\ker \beta^K_{r+h}$. Exactness of the vertical sequence then implies that $c' = \partial_{r+h} a$ for some $a$ in $H_{n+1}(X_{r+h}\cap K,F_{r+h})$.
    Moreover, since $H_{n+1}(X_{\bullet}\cap K,F_{\bullet})$ is $\varepsilon$-trivial, the top map is the zero-morphism, which by commutativity of the upper-right square implies that $c'$ (and thus $c$) is mapped to zero in $H_n(F_{r+h+\varepsilon})$.

    It remains to show that $H_{n+1}(X_\bullet\cap K,F_\bullet)$ is $D/\sqrt6$-trivial for $n=d-2$.
    
    \paragraph*{Case $n=d-2$}
    Let $\kappa:=D/\sqrt6$. We show in two steps that $H_{d-1}(X_\bullet\cap K,F_\bullet)$ is $\kappa$-trivial.
    
    First, we localize to the $d$-simplices $T$ of $\Del(L)$ using \cref{lem:localization}. It provides an injective morphism of persistence modules $\iota_\bullet \colon H_{d-1}(X_\bullet\cap K,F_\bullet) \hookrightarrow \bigoplus_T \tilde H^{0}(U_\bullet(T))$ where the $U_r(T) := \{z \in \relint \hull T\colon d(z,X) > r\}$ is the part of $T$ that is not covered by $X_r$.
    Denoting by $\eta^\kappa_r$ the structure maps, we obtain the commutative diagram
    \[
    \begin{tikzcd}[column sep=large]
        H_{d-1}(X_r\cap K,F_r) \arrow[r, "\eta^\kappa_r"] \arrow[d, "\iota_r"'] &
        H_{d-1}(X_{r+\kappa}\cap K,F_{r+\kappa})  \arrow[d, "\iota_{r+\kappa}"] \\
        \bigoplus_T\tilde H^0(U_r(T)) \arrow[r] & \bigoplus_T\tilde H^0(U_{r+\kappa}(T))
    \end{tikzcd}
    \]
    
    Second, \cref{lem:sqrt6} shows that the uncovered parts of $T$ cannot stay separated for longer than $\diam(T)/\sqrt6\le\kappa$, \ie, that each $U_{r+\kappa}(T)$ lies in a single path component of $U_r(T)$. Hence, the restrictions $\tilde H^0(U_r(T))\to\tilde H^0(U_{r+\kappa}(T))$ vanish, and so does their direct sum. 

    In sum, commutativity implies that $\iota_{r+\kappa} \circ \eta^\kappa_r (a) = 0$ for all $a \in  H_{d-1}(X_r\cap K,F_r)$, and injectivity of $\iota_{r+\kappa}$ that $\eta^\kappa_r (a)= 0$. 
    Consequently, $H_{d-1}(X_\bullet\cap K,F_\bullet)$ is $\kappa$-trivial. 
\end{proof}

\RemSharpnessSqrtSix*
\begin{proof}[Proof of \cref{remark:sharpness_sqrt6}]
    We first show that the constant $\diam(\sigma) / \sqrt 6$ in \cref{lem:sqrt6} is optimal, \ie, that the lemma fails if $1/\sqrt6$ is replaced by any smaller constant.

    Let $\hull{\sigma}$ be an isosceles disphenoid with two opposite edges of length $2$ and four other edges of length $\sqrt 6$, let $\hat p$ and $\hat q$ be the midpoints of the two short opposite edges, and let $X = \sigma \cup \{c\}$ where $c$ denotes the midpoint of the segment $\overline{\hat p \hat q}$. Let then $p = (1-\varepsilon)\hat p + \varepsilon c \in \relint \hull{\sigma}$ and $q = (1-\varepsilon)\hat q + \varepsilon c \in \relint \hull{\sigma}$.
    As $\hat p$ and $\hat q$ are the midpoints of edges of length $2$ with $d(\hat p,\hat q)=2$, the two endpoints of $\hat p$'s edge and $c$ have distance $1$ from $\hat p$, while the two remaining vertices have distance $\sqrt 5$.
    Hence $d(\hat p,X)=d(\hat q,X)=1$ and, by continuity, $d(p,X)$ and $d(q,X)$ tend to $1$ as $\varepsilon\to0$.
    Thus,
    for every $0\le t<1 = \diam(\sigma)/\sqrt{6}$, choosing $\varepsilon$ sufficiently small ensures $p,q\in U_t$.

    Now suppose \cref{lem:sqrt6} held with a constant $C<1/\sqrt6$. 
    As $p,q\in U_t$, its application with $r=0$ and $t=C\diam(\sigma) = C\sqrt{6}<1$ would imply $\overline{pq}\subseteq U_0$.
    However, the segment $\overline{pq}$ contains its midpoint $c$, and since $c\in X$, $c\not \in U_0$; a contradiction.
    Consequently, the segment part of \cref{lem:sqrt6} cannot hold with a constant smaller than $1/\sqrt 6$.
    The example can be extended by replacing the midpoint $c$ with the intersection of $\hull \sigma$ with the hyperplane through $c$ orthogonal to $pq$. This disconnects all paths from $p$ to $q$ in $U_0$ and shows that $1/\sqrt 6$ is also sharp with respect to $p,q \in U_{r+C\diam(\sigma)}$ implying that $p$ and $q$ are in the same path component of $U_r$.
    This is the basis for the construction below that shows sharpness of the bound on $\ker \beta$ in \cref{prop:kernel_beta}.

    \vskip1ex
    We now show that the factor $1/\sqrt 6$ of the degree $d-2$ bound of \cref{prop:kernel_beta} is optimal in $\mathbb R^3$. To this end, we construct a set $L$ of seven landmarks with $D=\max_{\sigma\in\Del(L)}\diam\sigma=\sqrt6$ and, for every $\lambda<D/\sqrt6$, a finite set $X\supseteq L$ with $h=0$ such that $\ker\beta_\bullet\colon H_1(F_\bullet)\to H_1(X_\bullet)$ is not $\lambda$-trivial.
    Specifically, for $\rho<D/\sqrt6-\lambda$ we exhibit a class, born by radius $\rho$, that is nonzero in $H_1(F_r)$ and zero in $H_1(X_r)$ for all $\rho\le r<D/\sqrt6$.

    Let $L = \{v_1,\dots,v_7\}$ with     
    \begin{equation}
        \begin{aligned}
        v_1&=(1,0,1),&
        v_2&=(-1,0,1),&
        v_3&=(0,1,-1),&
        v_4&=(0,-1,-1),\\
        v_5&=\big(\tfrac{11}{9},\tfrac{2}{3},\tfrac{1}{4}\big),&
        v_6&=\big(-\tfrac{11}{9},\tfrac{25}{36},\tfrac{1}{6}\big),&
        v_7&=\big(0,-\tfrac{17}{12},\tfrac{1}{12}\big)\enspace.
        \end{aligned}
    \end{equation}    
    One can check that $L$ is in general position, that $D=\sqrt6$, and that
    the maximal simplices of $\Del(L)$ are $v_1v_2v_3v_4$, $v_1v_2v_3v_5$, $v_1v_2v_4v_7$, $v_1v_3v_4v_5$, $v_1v_4v_5v_7$, $v_2v_3v_4v_6$, $v_2v_3v_5v_6$, $v_2v_4v_6v_7$.

    As in the example above, the central tetrahedron of $\Del(L)$, i.e., $\hull{\sigma}$ with $\sigma = \{v_1,v_2,v_3,v_4\}$ is an isosceles disphenoid centered at $0$ with two short opposite edges $\{v_1,v_2\}$ and $\{v_3,v_4\}$ of length $2$ and four edges of length $\sqrt 6$. The short edges have constant $z$-coordinate and the segment connecting their midpoints $p$ and $q$ is centered at the origin.

    Consider the loop $\gamma$ formed by the edges $\{v_5,v_6\}, \{v_6,v_7\}, \{v_7,v_5\}$. Observe that $\{v_5,v_6,v_7\} \not \in \Del(L)$. Moreover, $\gamma$ divides the surface of $\hull L$ into two parts $V_\downarrow$ and $V_\uparrow$, where we call $V_\downarrow$ the part containing the edge $\{v_3,v_4\}$, and consider the surface $S := (V_\downarrow \cap \{z\ge 0\}) \cup (\hull L \cap \{z =0\})$.
    This polyhedral surface is shaped like a bowl. It is connected and most importantly, $\partial S =\gamma$.
    
    Introducing temporarily the compact set $X = S \cup L$, we have $S \subseteq X_r$ for every $r \ge 0$, so
    $\gamma = \partial S$ is a boundary in $X_r$.
    On the other hand, $\flc_0(X,L)$ consists only of the
    vertices $L$ and the three edges forming $\gamma$. Hence, $[\gamma]$ is a nonzero class in
    $H_1(F_0)$, and it lies in $\ker(H_1(F_0) \to H_1(X_0))$.

    In fact, $[\gamma]$ is a non-zero class of $\ker(H_1(F_r) \to H_1(X_r))$ for any $r<1 = D/\sqrt{6}$.
    Consider the subcomplex $C\subseteq \Del(L)$ consisting of the simplices containing neither edge $\{v_1,v_2\}$ nor $\{v_3,v_4\}$.
    Its maximal simplices are $\{v_1,v_3,v_5\}$, $\{v_1, v_4, v_5, v_7\}$, $\{v_2, v_3, v_5, v_6\}$, and $\{v_2, v_4, v_6, v_7\}$, so the vertex map
    \[
    v_1,v_3,v_5\longmapsto v_5,\qquad
    v_2,v_6\longmapsto v_6,\qquad
    v_4,v_7\longmapsto v_7
    \]
    induces a simplicial retraction $C\to\gamma$. 
    Thus, $\gamma$ cannot be a boundary in $C$.
    Consequently, every $2$-chain of $\Del(L)$ with boundary $\gamma$ needs to contain a triangle that has either $\{v_1,v_2\}$ or $\{v_3,v_4\}$ as an edge. 
    \color{black}
    Let $p =(0,0,1)\in \hull{\{v_1,v_2\}}$ and $q=(0,0,-1) \in \hull{\{v_3,v_4\}}$. Then, such a chain belongs to $\flc_r(X,L)$ only after $r\ge \min\{d(p,X),d(q,X)\}$. We show that $d(p,X) = d(q,X) = 1$.
    Since $S$ lies in $z\ge 0$, every point of $S$ is at distance at least $1$ from $q$. The part of $S$ in the plane $z=0$ is also at distance at least $1$ from $p$. The remaining part lies in the five facets of $V_\downarrow$ listed below, where $ijk$ denotes $\operatorname{conv}\{v_i,v_j,v_k\}$. 
    For each facet $T$, the orthogonal projection of $p$ onto its supporting plane lies across the edge listed below from the third vertex. The projection of $p$ onto the line through that edge lies in the edge itself, so it is the closest point of $T$ to $p$. The resulting squared distances are
    \[
    \begin{array}{c c c}
    \hline
    T & \text{Closest edge} & d(p,T)^2\\ \hline
    \{v_3,v_4,v_5\} & \{v_4,v_5\} & 15305/7561\\
    \{v_3,v_4,v_6\} & \{v_4,v_6\} & 16080/7421\\
    \{v_3,v_5,v_6\} & \{v_5,v_6\} & 10940425/10049184\\
    \{v_4,v_5,v_7\} & \{v_5,v_7\} & 1316489/1093968\\
    \{v_4,v_6,v_7\} & \{v_6,v_7\} & 156665/123536\\
    \hline
    \end{array}
    \]
    Every entry exceeds $1$, so the wall of $S$ stays at distance greater than $1$ from $p$.
    The landmarks $v_5,v_6,v_7$ lie in $S$, and among $v_1,\ldots,v_4$ the nearest landmarks to $p$ are $v_1,v_2$, while the nearest to $q$ are $v_3,v_4$, all at distance $1$ from their respective midpoints. Hence $d(p,X)=d(q,X)=1$.
    \color{black}

    Finally, we replace $X$ by a finite discretization, \ie, by the union of $L$ and a finite $\rho$-net of $S$. 
    Then $X\subseteq S\cup L\subseteq\hull L$, so $h=0$, and $d(p,X)=d(q,X)=1$ still holds since $v_1,\dots,v_4\in X$. Moreover, $S\subseteq X_\rho$, so $[\gamma]$ is born by radius $\rho$, lies in $\ker\beta_r$, and is nonzero in $H_1(F_r)$ for all $\rho\le r<1=D/\sqrt6$.
\end{proof}

\subsection{Section~\ref{sec:manifold}}

\LemReachEstimates*
\begin{proof}[Proof of \cref{lem:reach_estimates}]
    \label{proof:reach_estimates}

    \begin{figure}[t]
    \centering
    \definecolor{cycleorange}{RGB}{220,105,25}
\definecolor{ghostgray}{RGB}{115,121,128}
\definecolor{tileblue}{RGB}{54,118,174}
\tikzset{
  manifold/.style={draw=black, line width=.9pt},
  alpha edge/.style={draw=black!70, line width=.6pt, line cap=round},
  simplex edge/.style={draw=cycleorange!95!black, line width=1.4pt, line cap=round},
  chain/.style={line width=.9pt, line cap=round, line join=round},
  offset line/.style={draw=tileblue, line width=.8pt, line join=round},
  ball line/.style={draw=cycleorange!95!black, line width=.8pt},
  ghost circle/.style={draw=ghostgray!80, dashed, dash pattern=on 2pt off 1.8pt, line width=.55pt},
  landmark/.style={circle, fill=black, inner sep=0pt, minimum size=3.2pt},
  sample/.style={circle, fill=black, inner sep=0pt, minimum size=1.8pt},
  pmark/.style={circle, fill=black, inner sep=0pt, minimum size=2.4pt},
  lbl/.style={font=\footnotesize, inner sep=1.5pt},
  plbl/.style={font=\footnotesize, anchor=north west, inner sep=0pt},
}
\newcommand{\ballUnion}[2]{%
  \foreach \P in {#1} \draw[ghostgray!70, line width=.5pt] \P circle (#2);
  \foreach \P in {#1} \fill[ghostgray!12] \P circle (#2);
}
\begin{tikzpicture}
  \begin{scope}[x=0.2770\linewidth, y=0.2770\linewidth]
    \begin{scope}
    \clip (-0.95,0.25) rectangle (0.95,1.33);
    \ballUnion{(-0.970,0.242),(-0.999,-0.035),(-0.866,0.500),(-0.695,0.719),(-0.469,0.883),(-0.208,0.978),(0.070,0.998),(0.342,0.940),(0.588,0.809),(0.788,0.616),(0.927,0.375),(0.995,0.105)}{0.3049}
    \fill[tileblue, fill opacity=.10, even odd rule] (0,0) circle (1.1654) (0,0) circle (0.8346);
    \draw[tileblue, line width=.6pt] (0,0) circle (1.1654) (0,0) circle (0.8346);
    \draw[manifold] (0,0) ++(184:1) arc[start angle=184, end angle=-4, radius=1];
    \draw[alpha edge] (-0.866,0.500)--(-0.208,0.978)--(0.588,0.809)--(0.995,0.105);
    \draw[ghost circle] (0.190,0.894) circle (0.4067);
    \draw[simplex edge] (-0.208,0.978)--(0.588,0.809);
    \draw[chain, tileblue] (0.110,0.910)--(0.120,0.993);
    \draw[line width=.5pt] (0.120,0.993)--(0.070,0.998);
    \draw[tileblue, line width=.6pt, |-|] (-0.866,0.500)--(-0.723,0.417);
    \foreach \P in {(-0.970,0.242),(-0.999,-0.035),(-0.866,0.500),(-0.695,0.719),(-0.469,0.883),(-0.208,0.978),(0.070,0.998),(0.342,0.940),(0.588,0.809),(0.788,0.616),(0.927,0.375),(0.995,0.105)} \node[sample] at \P {};
    \foreach \P in {(-0.866,0.500),(-0.208,0.978),(0.588,0.809),(0.995,0.105)} \node[landmark] at \P {};
    \node[pmark] at (0.110,0.910) {}; \node[pmark] at (0.120,0.993) {};
    \end{scope}
    \node[lbl, anchor=south east] at (-0.208,0.978) {$u$};
    \node[lbl, anchor=south west] at (0.588,0.809) {$v$};
    \node[lbl, anchor=north] at (0.110,0.910) {$z$};
    \node[lbl, anchor=south west] at (0.120,0.993) {$p$};
    \node[lbl, anchor=south east] at (0.070,0.998) {$x$};
    \node[lbl, anchor=north] at (-0.013,0.916) {$R$};
    \node[lbl, anchor=west] at (0.808,0.616) {$M$};
    \node[lbl, anchor=west, inner sep=1pt] at (-0.795,0.459) {$R^2/\tau$};
    \node[lbl, text=tileblue, anchor=south] at (-0.62,1.02) {$M_{R^2/\tau}$};
  \end{scope}
  \node[plbl] at (-0.2631\linewidth,0.3684\linewidth) {(a)};
  \begin{scope}[xshift=0.4667\linewidth, yshift=0.2188\linewidth, x=0.1335\linewidth, y=0.1335\linewidth]
    \begin{scope}
    \clip (-1.30,-1.12) rectangle (1.65,1.12);
    \ballUnion{(0.613,0.150),(0.511,0.566),(0.259,0.909),(-0.147,0.972),(-0.454,0.682),(-0.596,0.278),(-0.613,-0.150),(-0.511,-0.566),(-0.259,-0.909),(0.147,-0.972),(0.454,-0.682),(0.596,-0.278)}{0.5699}
    \draw[offset line] (0.035,1.449)--(0.140,1.438)--(0.247,1.413)--(0.349,1.375)--(0.446,1.324)--(0.540,1.260)--(0.627,1.186)--(0.707,1.101)--(0.782,1.003)--(0.849,0.897)--(0.908,0.782)--(0.958,0.659)--(1.000,0.527)--(1.032,0.391)--(1.055,0.251)--(1.067,0.111)--(1.070,-0.034)--(1.062,-0.178)--(1.045,-0.319)--(1.017,-0.459)--(0.981,-0.591)--(0.935,-0.718)--(0.881,-0.837)--(0.819,-0.948)--(0.748,-1.050)--(0.672,-1.141)--(0.587,-1.222)--(0.497,-1.291)--(0.404,-1.348)--(0.302,-1.394)--(0.200,-1.426)--(0.094,-1.445)--(-0.013,-1.450)--(-0.119,-1.441)--(-0.225,-1.419)--(-0.327,-1.384)--(-0.429,-1.334)--(-0.523,-1.273)--(-0.613,-1.198)--(-0.697,-1.112)--(-0.773,-1.016)--(-0.842,-0.909)--(-0.904,-0.790)--(-0.955,-0.667)--(-0.998,-0.535)--(-1.030,-0.399)--(-1.054,-0.255)--(-1.067,-0.110)--(-1.070,0.034)--(-1.062,0.179)--(-1.044,0.323)--(-1.016,0.463)--(-0.978,0.599)--(-0.932,0.727)--(-0.876,0.848)--(-0.811,0.961)--(-0.739,1.061)--(-0.661,1.152)--(-0.575,1.233)--(-0.484,1.301)--(-0.387,1.357)--(-0.285,1.400)--(-0.178,1.431)--(-0.072,1.447)--(0.035,1.449)--cycle;
    \draw[offset line] (0.004,0.536)--(0.000,0.540)--(-0.017,0.523)--(-0.060,0.463)--(-0.093,0.400)--(-0.120,0.327)--(-0.142,0.251)--(-0.157,0.170)--(-0.167,0.089)--(-0.170,0.004)--(-0.167,-0.081)--(-0.159,-0.161)--(-0.144,-0.239)--(-0.125,-0.314)--(-0.100,-0.382)--(-0.070,-0.446)--(-0.034,-0.501)--(0.000,-0.540)--(0.034,-0.501)--(0.067,-0.450)--(0.098,-0.388)--(0.123,-0.319)--(0.144,-0.242)--(0.158,-0.166)--(0.167,-0.085)--(0.170,-0.004)--(0.167,0.077)--(0.159,0.157)--(0.146,0.234)--(0.126,0.310)--(0.102,0.378)--(0.072,0.442)--(0.038,0.496)--(0.004,0.536)--cycle;
    \draw[manifold] (0,0) ellipse[x radius=0.620, y radius=1.000];
    \draw[ghost circle] (0.613,0.150) circle (0.4500);
    \draw[ball line] (0.613,0.150) circle (0.5699);
    \draw[chain, tileblue] (0.620,0.000)--(1.070,0.000);
    \draw[chain, cycleorange!95!black] (0.613,0.150)--(1.070,0.000);
    \draw[line width=.5pt] (0.620,0.000)--(0.613,0.150);
    \draw[cycleorange!95!black, line width=.6pt, |-|, >={Bar[width=3pt]}] (1.059,0.213)--(1.177,0.230);
    \foreach \P in {(0.613,0.150),(0.511,0.566),(0.259,0.909),(-0.147,0.972),(-0.454,0.682),(-0.596,0.278),(-0.613,-0.150),(-0.511,-0.566),(-0.259,-0.909),(0.147,-0.972),(0.454,-0.682),(0.596,-0.278)} \node[landmark] at \P {};
    \node[pmark] at (0.620,0.000) {}; \node[pmark] at (1.070,0.000) {};
    \end{scope}
    \node[lbl, anchor=south east] at (0.613,0.150) {$x$};
    \node[lbl, anchor=north east] at (0.620,0.000) {$p$};
    \node[lbl, anchor=west] at (1.070,0.000) {$z$};
    \node[lbl, anchor=north] at (0.845,0.000) {$r$};
    \node[lbl, anchor=west, inner sep=1pt] at (1.177,0.230) {$\varepsilon_L^2/\tau$};
    \node[lbl, text=cycleorange!95!black, anchor=south west] at (1.080,0.477) {$L_{r+\varepsilon_L^2/\tau}$};
    \node[lbl, text=tileblue, anchor=east] at (-1.100,0.550) {$M_r$};
    \node[lbl, anchor=west] at (-0.560,-0.150) {$M$};
  \end{scope}
  \node[plbl] at (0.2932\linewidth,0.3683\linewidth) {(b)};
\end{tikzpicture}
    \caption{Visualization of the proof of \cref{lem:reach_estimates}.
    \textbf{(a)} For a simplex enclosed by a radius-$R$ ball, the reach bound gives $\|z-p\|\le R^2/\tau$ for any $z \in \hull{\sigma}$, while sampling gives $\|p-x\|\le\varepsilon_X$. Hence, $\hull{\sigma}$ lies in $X_{\varepsilon_X+R^2/\tau}$, here shaded gray.
    \textbf{(b)} For $z\in M_r$, let $p$ be its nearest point on $M$ and let $x\in L$ with $\|x-p\|\le \varepsilon_L$. The reach bound yields $\|z-x\|\le r+\varepsilon_L^2/\tau$ when $r\geq \tau$, so $M_r\subseteq L_{r+\varepsilon_L^2/\tau}$.
    }
    \label{fig:reach_estimates}
\end{figure}
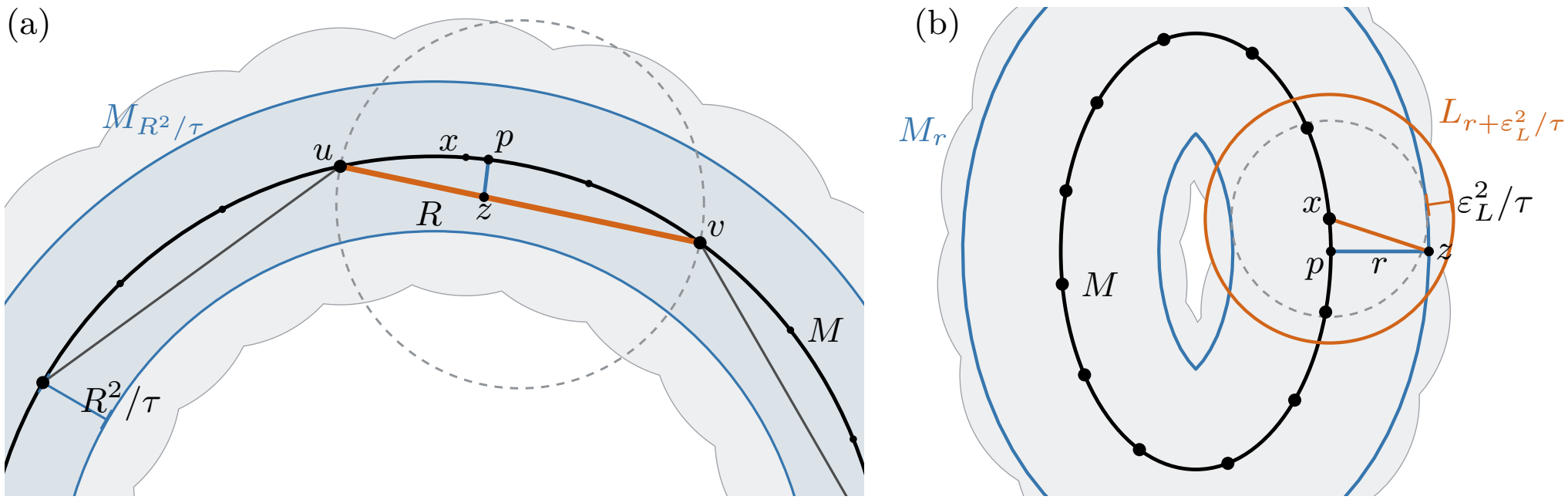

    We first show a geometric fact that is used to prove both claims.
    Let $p, q\in M$ and let $\nu \in N_p M := (T_pM)^\perp$ be a unit vector. 
    Let $0 < |a| < \tau$.
    By Federer's tubular-neighborhood theorem \cite{federer1959curvature} (see also \cite[Theorem 2]{boissonnat2019reach}), $\pi(p-a \nu) = p$, \ie,  $p$ is the closest point on $M$ to $p-a \nu$, and so $d(p-a \nu,M) = d(p-a \nu, p) = |a|$.
    Thus, every $q\in M$ satisfies
    \begin{equation*}
        a^2 \le \|p - a \nu - q\|^2 = a^2 + \|p-q\|^2 - 2 \langle a \nu , p-q\rangle 
        \enspace,
    \end{equation*}
    \ie, $2 a \langle \nu , p-q \rangle \le \|p-q\|^2$. 
    This holds for both $a$ and $-a$, so $2 |a| \,|\langle \nu , p-q \rangle| \le \|p-q\|^2$, and taking the limit $|a|\to \tau$ implies (cf. [Theorem 4.18]\cite{federer1959curvature})
    \begin{equation}
        \label{eq:reach_normal_deviation}
        2 \tau \,|\langle \nu , p-q \rangle |\le \|p-q\|^2\enspace.
    \end{equation}
    We will apply \cref{eq:reach_normal_deviation} as follows.
    For $z\in\mathbb R^d$ let $t:=d(z,M)$, and let $p\in M$ be a nearest point to $z$, which exists since $M$ is compact. As $p$ does not need to be unique, we do not require $t<\tau$.
    If $t>0$, then $z-p$ is normal to $M$ at $p$, so \cref{eq:reach_normal_deviation} with $\nu=(z-p)/t$, multiplied by $t$, gives
    \begin{equation}
        \label{eq:nearest_point_deviation}
        2\tau\,\bigl|\langle z-p,\,y-p\rangle\bigr| \le t\,\|y-p\|^2
        \qquad\text{for all } y\in M\enspace.
    \end{equation}
    If $t=0$, then $z=p$, and \cref{eq:nearest_point_deviation} holds trivially.

    \emph{Proof of (1).}
    Let $\sigma \subseteq M$ be finite and let $z = \sum_{v\in \sigma} \lambda_v v \in \hull{\sigma}$ with barycentric coordinates $\lambda_v\ge 0$, $\sum_{v\in \sigma} \lambda_v=1$; see \cref{fig:reach_estimates}(a).
    Huygens formula~\cite[Prop.~2.1]{le2019combinatorial} gives, for any $x\in \mathbb R^d$, that
    \begin{equation}
    \label{eq:huygens}
    \|z-x\|^2
    = \sum_{v\in\sigma}\lambda_v
      \bigl(\|v-x\|^2-\|v-z\|^2\bigr)\enspace,
    \end{equation}
    so applied with $x=c$ the center of an enclosing ball of $\sigma$ with radius $R<\tau$, it shows that
    \begin{equation}
        \label{eq:huygens-ball}
        \sum_{v\in\sigma} \lambda_v \| v - z \|^2 
        \le   \sum_{v\in\sigma} \lambda_v \| v - c \|^2
        \le R^2
        \enspace,
    \end{equation}
    and therefore, as $\sigma\subseteq M$,
    \begin{equation}
        t^2 
        \le \min_{v\in\sigma}\|z-v\|^2
        \le \sum_{v\in\sigma}\lambda_v\|z-v\|^2
        \le R^2<\tau^2
        \enspace.
    \end{equation}

    Since $\sum_v\lambda_v(v-p)=z-p$, combining \cref{eq:nearest_point_deviation} with $y=v$, \cref{eq:huygens} with $x=p$, and \cref{eq:huygens-ball} shows
    \begin{equation*}
        2\tau t^2
        = \sum_{v\in\sigma}\lambda_v\, 2\tau\langle z-p,\, v-p\rangle
        \le t\sum_{v\in\sigma}\lambda_v\|v-p\|^2
        = t\Bigl(\sum_{v\in\sigma}\lambda_v\|v-z\|^2 + t^2\Bigr)
        \le t\,(R^2+t^2)\enspace.
    \end{equation*}
    Hence, either $t=0$ or $(\tau-t)^2=\tau^2-2\tau t+t^2\ge\tau^2-R^2$. In both cases, $t<\tau$ gives
    \begin{equation*}
        d(z,M)= t\le\tau-\sqrt{\tau^2-R^2}\le R^2/\tau\enspace.
    \end{equation*}
    As $z\in\hull\sigma$ was arbitrary, this proves $\hull\sigma\subseteq M_{R^2/\tau}$.
    Moreover, every $\sigma\in \alc_{\varepsilon_L}(L)$ satisfies $\sigma \subseteq L \subseteq M$ and has an enclosing ball of radius $\varepsilon_L<\tau$. Hence, $\hull\sigma\subseteq M_{\varepsilon_L^2/\tau}$ for every $\sigma\in \alc_{\varepsilon_L}(L)$, so $A_{\varepsilon_L}\subseteq M_{\varepsilon_L^2/\tau}$.  

    \emph{Proof of (2).}
    Let $r\ge \tau$ and $z\in M_r$. Define $t$ and $p$ as above, and choose $x\in L$ with $\|x-p\|\le \varepsilon_L$; see \cref{fig:reach_estimates}(b).
    By \cref{eq:nearest_point_deviation} with $y=x$,
    \begin{equation*}
        d(z,L)^2 \le \|z-x\|^2 = t^2 + \|p-x\|^2 + 2\langle z-p,\, p-x\rangle
        \le t^2 + \Bigl(1+\frac t\tau\Bigr)\varepsilon_L^2\enspace.
    \end{equation*}
    As $t=d(z,M)\le r$ and $r\ge\tau$, this gives
    \begin{align*}
        d(z,L)^2 \leq t^2+\left(1+\frac{t}{\tau}\right)\varepsilon_L^2
        \leq r^2+\left(1+\frac{r}{\tau}\right)\varepsilon_L^2 \leq r^2+\frac{2r\varepsilon_L^2}{\tau} \leq \left(r+\frac{\varepsilon_L^2}{\tau}\right)^2
        \enspace,
    \end{align*}
    \ie, $z\in L_{r+\varepsilon_L^2/\tau}$.
\end{proof}

\LemHomotopyAlphaManifold*
\begin{proof}[Proof of \cref{lem:homotopy_alpha_manifold}]
    Recall from \cref{lem:reach_estimates} that $A_{\varepsilon_L}\subseteq M_{\varepsilon_L^2/\tau}$. 
    We construct a homotopy between $(A_{\varepsilon_L}\hookrightarrow M_{\varepsilon_L^2/\tau}) \circ g|_M$ and $M\hookrightarrow M_{\varepsilon_L^2/\tau}$.
    By the definition of the reach, there is a well-defined continuous nearest-point projection $\pi:\{z\in\mathbb R^d: d(z,M)<\tau\}\to M$. As $\varepsilon_L^2/\tau\le\varepsilon_L<\tau$, $\pi$ is defined on $M_{\varepsilon_L^2/\tau}$.

    \emph{Claim: $\pi \circ g|_M $ and $\operatorname{id}_M$ are homotopic as maps $M \to M$.}
    Denote by $h: L_{\varepsilon_L}\times[0,1]\to L_{\varepsilon_L}$ the deformation retraction from $L_{\varepsilon_L}$ onto $A_{\varepsilon_L}$, \ie, $h$ is a homotopy with $h_0=\operatorname{id}_{L_{\varepsilon_L}}$, and $g=h_1$, which satisfies $g(L_{\varepsilon_L})\subseteq A_{\varepsilon_L}$ and $g|_{A_{\varepsilon_L}}=\operatorname{id}_{A_{\varepsilon_L}}$.
    First, note that $L\subseteq M$ implies that $L_{\varepsilon_L}\subseteq M_{\varepsilon_L}$, and since $\varepsilon_L<\tau$, $\pi \circ h$ is a well-defined homotopy $L_{\varepsilon_L} \times [0,1] \to M$. Second, $\varepsilon_L=d_H(L,M)$ implies that $M\subseteq L_{\varepsilon_L}$, so we can restrict the homotopy to $M \times [0,1]$, to obtain a homotopy between $\pi|_M$ and $\pi \circ g|_M$ in $M$. Finally, $\pi$ fixes $M$, so $\pi|_M = \operatorname{id}_M$.

    \emph{Claim: $g|_M$ and $\pi \circ g|_M$ are homotopic as maps $M\to M_{\varepsilon_L^2/\tau}$.}
    Since $g(M)\subseteq A_{\varepsilon_L}\subseteq M_{\varepsilon_L^2/\tau}$, the map $g|_M$ takes values in $M_{\varepsilon_L^2/\tau}$. Moreover, for each $y\in M_{\varepsilon_L^2/\tau}$ the segment from $y$ to its closest point $\pi(y)$ on $M$ is contained in $B_{\varepsilon_L^2/\tau}(\pi(y)) \subseteq M_{\varepsilon_L^2/\tau}$.
    In particular, the straight-line homotopy between $g|_M$ and $\pi \circ g|_M$, defined by $(1-t)g(x) + t \pi(g(x))$, remains in $M_{\varepsilon_L^2/\tau}$.

    Composing the homotopy from the first claim with $M\hookrightarrow M_{\varepsilon_L^2/\tau}$ from the left, makes it a homotopy between $\pi \circ g|_M$ and $M\hookrightarrow M_{\varepsilon_L^2/\tau}$ as maps $M\to M_{\varepsilon_L^2/\tau}$. 
    The combination with the second claim then gives $g|_M \simeq \pi \circ g|_M \simeq (M\hookrightarrow M_{\varepsilon_L^2/\tau})$ as maps $M\to M_{\varepsilon_L^2/\tau}$.
\end{proof}

\LemQuadraticFactorization*
\begin{proof}[Proof of \cref{lem:quadratic_factorization}]
    We will first show that for any $r\ge 0$ and homology degree $n\ge 0$, the map $(X_r \hookrightarrow X_{r+\delta_M})_*$ factorizes as  
    $H_n(X_r) \xrightarrow{\gamma_r} H_n(F_{r+\delta_M}) \xrightarrow{} H_n(X_{r+\delta_M})$, where the second map is induced by the inclusion $F_{r+\delta_M} \hookrightarrow X_{r+\delta_M}$.
    Then, in the second part, we will show the factorization extends to a factorization by morphisms of persistence modules. The latter immediately implies that $\coker \beta_\bullet$ is $\delta_M$-trivial (see \cref{lem:prelim:factorization}).
    
    Let $\pi$ be the nearest-point projection onto $M$, and for each $u\ge 0$, let $g_u: L_u\to A_u$ be the retraction of a deformation retraction of $L_u$ onto $A_u$, which exists by \cite{edelsbrunner1993}.
    
    \emph{Case $r\ge \tau$}. Since $X\subseteq M$, we have $X_r\subseteq M_r$, and 
    by item 2 of \cref{lem:reach_estimates}, we have $M_r\subseteq L_{r+\varepsilon_L^2/\tau} \subseteq L_{r+\delta_M}$. Thus, $X_r \subseteq L_{r+\delta_M}$, and \cref{lem:factorization} gives the factorization 
    $H_n(X_r) \xrightarrow{\gamma_r} H_n(F_{r+\delta_M}) \to H_n(X_{r+\delta_M})$ of the inclusion-induced map
    $H_n(X_r) \to H_n(X_{r+\delta_M})$, where $\gamma_r$ is induced by $X_r \hookrightarrow L_{r+\delta_M} \xrightarrow{g_{r+\delta_M}} A_{r+\delta_M} \hookrightarrow F_{r+\delta_M}$.
    
    \emph{Case $r< \tau$}. 
    The first item of \cref{lem:reach_estimates} implies that
    every simplex of $\alc_{\varepsilon_L}(L)\subseteq\Del(L)$ has its hull in $M_{\varepsilon_L^2/\tau}\subseteq X_{\varepsilon_X+\varepsilon_L^2/\tau}=X_{\delta_M}$, so $A_{\varepsilon_L}\subseteq F_{\delta_M}\subseteq F_{r+\delta_M}$.
    Moreover, $X_r\subseteq M_r$ and $r<\tau$, so $\pi$ is defined on $X_r$.
    Hence, the composition $\phi_r := X_r \xrightarrow{\pi|_{X_r}} M \xrightarrow{g_{\varepsilon_L}|_M} A_{\varepsilon_L} \hookrightarrow F_{r+\delta_M}$ is well-defined. 
    We will show that $X_r\xrightarrow{\phi_r}F_{r+\delta_M}\hookrightarrow X_{r+\delta_M}$ is homotopic to the inclusion $X_r\hookrightarrow X_{r+\delta_M}$, and therefore that $H_n(X_r) \to H_n(X_{r+\delta_M})$ factors through $H_n(F_{r+\delta_M}) \to H_n(X_{r+\delta_M})$.
    As $d_H(X,M) = \varepsilon_X$, we have $M_r\subseteq X_{r+\varepsilon_X} \subseteq X_{r+\delta_M}$ and $M_{\varepsilon_L^2/\tau} \subseteq X_{\varepsilon_X+\varepsilon_L^2/\tau} = X_{\delta_M} \subseteq X_{r+\delta_M}$.
    
    First, for any $p\in X_r$ the segment from $p$ to $\pi(p)\in M$ lies in $B_r(\pi(p)) \subseteq M_r\subseteq X_{r+\delta_M}$, so the straight line homotopy between $\operatorname{id}_{X_r}$ and $\pi|_{X_r}$ remains in $M_r\subseteq X_{r+\delta_M}$, which gives $(X_r \hookrightarrow X_{r+\delta_M}) \simeq (X_r \xrightarrow{\pi|_{X_r}} M \hookrightarrow X_{r+\delta_M})$ as maps $X_r \to X_{r+\delta_M}$.
    
    Second, by \cref{lem:homotopy_alpha_manifold}, $M\hookrightarrow M_{\varepsilon_L^2/\tau}$ and $M \xrightarrow{g_{\varepsilon_L}|_M} A_{\varepsilon_L} \hookrightarrow M_{\varepsilon_L^2/\tau}$ are homotopic as maps $M\to M_{\varepsilon_L^2/\tau}$. We compose both maps with $M_{\varepsilon_L^2/\tau}\hookrightarrow X_{r+\delta_M}$ and precompose them with $\pi|_{X_r}$.
    This gives $(X_r \xrightarrow{\pi|_{X_r}} M \hookrightarrow M_{\varepsilon_L^2/\tau} \hookrightarrow X_{r+\delta_M}) \simeq (X_r \xrightarrow{\pi|_{X_r}} M \xrightarrow{g_{\varepsilon_L}|_M} A_{\varepsilon_L} \hookrightarrow M_{\varepsilon_L^2/\tau} \hookrightarrow X_{r+\delta_M})$ as maps $X_r \to X_{r+\delta_M}$.
    
    Finally, $(A_{\varepsilon_L} \hookrightarrow M_{\varepsilon_L^2/\tau} \hookrightarrow X_{r+\delta_M}) = (A_{\varepsilon_L} \hookrightarrow F_{r+\delta_M} \hookrightarrow X_{r+\delta_M})$, and combining all steps gives $(X_r \hookrightarrow X_{r+\delta_M}) \simeq (X_r \xrightarrow{\pi|_{X_r}} M \xrightarrow{g_{\varepsilon_L}|_M} A_{\varepsilon_L} \hookrightarrow F_{r+\delta_M} \hookrightarrow X_{r+\delta_M})$.
    
    \emph{Naturality.} It remains to show that the maps $\gamma_r$ induce a morphism $\gamma_\bullet$ of persistence modules, and therefore a factorization of $H_n(X_\bullet) \to H_n(X_{\bullet + \delta_M})$. We thus need to show that for any $r,t\ge 0$ with $r<t$ the following diagram commutes.
    \begin{equation}
        \label{cd:naturality_manifold}
        \begin{tikzcd}
            H_n(X_r) \arrow[d, "\gamma_r"] \arrow[r] & H_n(X_{t}) \arrow[d, "\gamma_t"] \\
            H_n(F_{r+\delta_M}) \arrow[r] & H_n(F_{t+\delta_M})
        \end{tikzcd}
        \qquad
        \gamma_r = \begin{cases}
            (X_{r} \xrightarrow{\pi|_{X_r}} M \xrightarrow{g_{\varepsilon_L}|_M} A_{\varepsilon_L} \hookrightarrow F_{r+\delta_M})_* & r<\tau \\
            (X_r \hookrightarrow L_{r+\delta_M} \xrightarrow{g_{r+\delta_M}} A_{r+\delta_M} \hookrightarrow F_{r+\delta_M})_*  &r\ge\tau        
        \end{cases} 
    \end{equation}    
    
    For $r<t <\tau$, it commutes because the maps $\phi_u$ that induce $\gamma_u$ satisfy $\phi_t|_{X_r} = (F_{r+\delta_M}\hookrightarrow F_{t+\delta_M}) \circ \phi_r$, so both paths in the diagram are induced by the same map.
    For $r,t\ge\tau$, the diagram commutes because $\gamma_r$ and $\gamma_t $ are both induced by compositions of inclusions and the maps $g_{r+\delta_M}$ and $g_{t+\delta_M}$, which are homotopy inverses of inclusions.
    
    For the mixed case $r<\tau \le t$, it remains to show that the following diagram commutes up to homotopy, where the upper and lower route induce the down-right and right-down route in \cref{cd:naturality_manifold}, respectively.
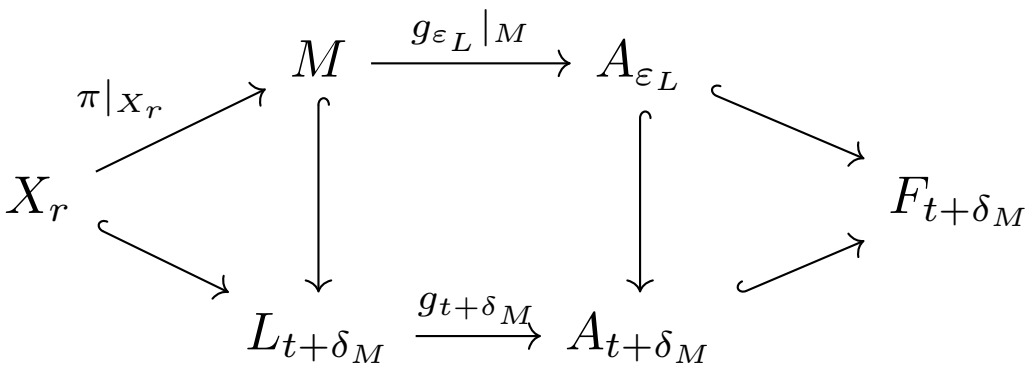
    \[
        \begin{tikzcd}[row sep = small]
              & M \arrow[r, "g_{\varepsilon_L}|_M"] \arrow[dd, hook]& A_{\varepsilon_L} \arrow[dd, hook] \arrow[rd,hook] \\
            X_r \arrow[ru,"\pi|_{X_r}"] \arrow[rd,hook] & & &F_{t+\delta_M}\\
            & L_{t+\delta_M} \arrow[r,"g_{t+\delta_M}"]  & A_{t+\delta_M} \arrow[ru,hook] 
        \end{tikzcd}
    \]
    The first triangle commutes up to homotopy. Indeed, 
    the segment from any $p\in X_r$ to $\pi(p) \in M$ stays in $B_r(\pi(p))\subseteq M_r$ and $M_r \subseteq M_t \subseteq L_{t+\varepsilon_L^2/\tau} \subseteq L_{t+\delta_M}$ by item 2 of \cref{lem:reach_estimates}, and thus $(X_r \xrightarrow{\pi|_{X_r}} M \hookrightarrow L_{t+\delta_M}) \simeq (X_r\hookrightarrow L_{t+\delta_M})$.
    
    The middle square also commutes up to homotopy. 
    First, $g_{\varepsilon_L}: L_{\varepsilon_L} \to A_{\varepsilon_L}$ is the retraction of a deformation retraction, so 
    $(M \xrightarrow{g_{\varepsilon_L}|_M} A_{\varepsilon_L} \hookrightarrow L_{t+\delta_M}) 
    = (M\hookrightarrow L_{\varepsilon_L} \xrightarrow{g_{\varepsilon_L}} A_{\varepsilon_L} \hookrightarrow L_{t+\delta_M}) \simeq (M\hookrightarrow L_{\varepsilon_L} \hookrightarrow L_{t+\delta_M}) = (M \hookrightarrow L_{t+\delta_M})$.
    Second, as $g_{t+\delta_M}$ is a retraction onto $A_{t+\delta_M} \supset A_{\varepsilon_L}$, it fixes $g_{\varepsilon_L}(x)\in A_{\varepsilon_L}$, so $g_{\varepsilon_L}(x) = g_{t+\delta_M}(g_{\varepsilon_L}(x))$ for any $x\in L_{\varepsilon_L}$, and in particular for $x \in M$. 
    Hence, $(M\xrightarrow{g_{\varepsilon_L}|_M} A_{\varepsilon_L} \hookrightarrow A_{t+\delta_M}) = (M \xrightarrow{g_{\varepsilon_L}|_M} A_{\varepsilon_L} \hookrightarrow L_{t+\delta_M} \xrightarrow{g_{t+\delta_M}} A_{t+\delta_M})$.
    Combining both steps shows that the middle square indeed commutes up to homotopy.
    
    The right triangle commutes as all maps are inclusions.
    In conclusion, the entire diagram commutes up to homotopy, so \cref{cd:naturality_manifold} commutes in homology. Since $\beta_\bullet$ is induced by inclusions, it commutes with the structure maps as well, which proves the claim.

    Finally, let $\delta = d_H(X,L)$. Then, recalling that $\delta \leq \varepsilon_L \leq \delta + \varepsilon_X$ and $\varepsilon_L \leq \tau$, we have that $\varepsilon_L^2 - \delta^2 = (\varepsilon_L - \delta)(\varepsilon_L+\delta ) \leq \varepsilon_X \cdot 2\varepsilon_L \leq 2 \varepsilon_X \,  \tau$.
    Dividing by $\tau$, we therefore obtain that $\frac{\varepsilon_L^2}{\tau} \leq \frac{\delta^2}{\tau} + 2\varepsilon_X$.
\end{proof}

\subsection{Section~\ref{sec:all_point}}

\begin{table}
    \centering
    \caption{Filtration values of all simplices of $\Del(X)$ in \cref{example:4points} for the Čech complex ($f$) and the Flood complex ($g$), where $\kappa_\varepsilon := \tfrac 1 8 \sqrt{1 + 3\cos^2(\tfrac\varepsilon 2)}$ and $\rho_\varepsilon := \frac{\sqrt 7 (5 + 3 \cos(\varepsilon))}{4(13+3\cos(\varepsilon))}$. 
    }
    \label{table:example-fourpoints}
    \begin{small}
    \renewcommand{\arraystretch}{1.3}
    \begin{tabular}{@{}llcc@{}}
        \toprule
        & simplices & Čech $f$ & Flood $g$ \\
        \midrule
        vertices  & $A$, $B$, $C$, $D$ & $0$ & $0$ \\
        \midrule
        edges     & $AC$, $BD$ & $\tfrac{\sqrt 3}{8}$ & $\tfrac{\sqrt 3}{8}$ \\
                  & $CD$       & $\kappa_\varepsilon$ & $\kappa_\varepsilon$ \\
                  & $AB$                   & $\tfrac 1 2$         & $\mathbf{\tfrac 1 4}$ \\
                  & $BC$, $AD$ & $\tfrac{\sqrt 7}{8}$ & $\rho_\varepsilon$ \\
        \midrule
        triangles & $ACD$, $BCD$ & $\tfrac{\sqrt 7}{8}$ & $\rho_\varepsilon$ \\
                  & $ABC$, $ABD$             & $\tfrac 1 2$         & $\rho_\varepsilon$ \\
        \midrule
        tetrahedron & $ABCD$ & $\tfrac 1 2$ & $\rho_\varepsilon$ \\
        \bottomrule
    \end{tabular}
    \end{small}
\end{table}

\ExFourPoints*
\begin{proof}[Proof of \cref{example:4points}]
    The example consists of the obtuse triangle $ABC$ and the point $D$, which is just $-C$ slightly rotated around the first coordinate axis to ensure a genuine 3D example in general position. 
    Since $X$ consists only of $4$ points, which form a tetrahedron, all subsets of $X$ are Delaunay, \ie, $\Del(X) = \{\sigma \subseteq X \}$.

    We first show that $\dgm_1(X_\bullet) = \emptyset$.
    By the nerve theorem, we can compute $\dgm_1(X_\bullet) = \dgm_1(\clc_\bullet(X))$ from the Čech complexes $\clc_r(X)$. 
    The filtration value of a simplex in the Čech complex is exactly the radius of its minimal enclosing ball. We list the filtration values of all simplices in \cref{table:example-fourpoints}.
    All four vertices $A,B,C,D \in X$ have filtration value $0$, and the edges have filtration values of half their length.
    Moreover, from the edge lengths we can conclude that all four triangles are obtuse. Hence, the center of the minimal enclosing ball of each triangle is at the center of its longest edge, and thus each triangle has the filtration value of its longest edge. 
    Finally, the smallest enclosing ball of the edge $AB$ is centered at the origin with radius $\tfrac 1 2$, and it also contains $C$ and $D$ as $\|C\| = \|D\| = \tfrac 1 4$. Hence, it is also the smallest enclosing ball of the tetrahedron $ABCD$, which therefore has filtration value $\tfrac 1 2$.

    As shown in \cref{table:example-fourpoints}, the filtration consists of five different regimes.
    \begin{enumerate}
        \item For $r\in [0,\tfrac{\sqrt 3} 8)$, the geometric realization of $\clc_r(X)$ consists of four isolated vertices, 
        \item for $r\in [\tfrac{\sqrt 3} 8,\kappa_\varepsilon)$, it consists of the two disjoint edges $AC$ and $BD$, 
        \item for $r\in [\kappa_\varepsilon,\tfrac{\sqrt 7} 8)$, those edges are joined by $CD$,
        \item for $r\in [\tfrac{\sqrt 7} 8, \tfrac 1 2)$, $\clc_r(X)$ consists of the two triangles $ACD$ and $BCD$ joined along their common edge $CD$, 
        \item and finally, for $r \ge \tfrac 1 2$, it consists of the entire Delaunay complex.
    \end{enumerate}
    During all five regimes, $H_1(\clc_r(X))= 0$, and so, $\dgm_1(\clc_\bullet(X))= \emptyset$. 
    
    In contrast, $\dgm_1(\flc(X,X)) = \{(\tfrac 1 4, \rho_\varepsilon)\}$, as we show below.
    The simplices $\sigma$ have the following filtration values $g(\sigma)$ with respect to the Flood complex, again summarized in \cref{table:example-fourpoints}.
    The diametral balls of the three shortest edges contain no other point of $X$, \ie, the edges are Gabriel, so only their vertices contribute to the flooding, and they have the same filtration value as in the Čech complex.
    In contrast, under the assumption $\varepsilon<\arccos(\tfrac 1 3)$, the filtration value of $BC$ is realized by the point on $BC$ that is equidistant from $C$ and $D$. This results in a filtration value $g(BC) = \frac{\sqrt 7 (5 + 3 \cos(\varepsilon))}{4(13+3\cos(\varepsilon))}= \rho_\varepsilon> \tfrac 1 4$. 
    The rotation by $\pi$ about the axis through $0$ in direction $C+D$ exchanges $A\leftrightarrow B$ and $C\leftrightarrow D$, so by this symmetry, $g(AD) = \rho_\varepsilon$ as well. 
    Similarly, the filtration value of $AB$ is realized at the points $(t,0,0)$ with $t\in \{-\tfrac{1}{4}, 0, \tfrac{1}{4}\}$ where each value of $t$ corresponds to a point that is equidistant from two of the four vertices, each leading to $g(AB) = \tfrac 1 4$.
    
    For the higher order simplices, we note that every triangle of $\Del(X)$ contains either $BC$ or $AD$. As filtration values are increasing on cofaces, this implies that all triangles and the tetrahedron have filtration value at least $g(BC)=g(AD)=\rho_\varepsilon$. 

    We show that the maximum of $d(\cdot,X)$ on $\hull{ABCD}$ is attained on the edges $BC$ and $AD$, and thus that the tetrahedron $ABCD$ and all triangles also have filtration values $\rho_\varepsilon$.
    Indeed, write $\rho=\rho_\varepsilon$ and let $K$ be the part of $\hull{ABCD}$ at least as close to $C$ as to $D$. 
    Its vertices are $A$, $C$, the midpoints of $AB$ and $CD$, and the points $Q_{AD}$ and $Q_{BC}$ where the bisector meets $AD$ and $BC$. All except $A$ lie in $B_\rho(C)$ by the preceding distance calculations. The three edges of $K$ incident to $A$ lie in $x_1\le 0$: the only endpoint for which this needs checking is $Q_{AD}=A+\frac{8}{13+3\cos\varepsilon}(D-A)$, which occurs before $AD$ crosses $x_1=0$. Along these edges, $A$ is at least as close as $B$, and $C$ is at least as close as $D$. Since the edges are portions of $AC$, $AB$, and $AD$, their Flood values are at most $\rho$, so they are covered by $B_\rho(A)\cup B_\rho(C)$. Each edge therefore contains a point in the intersection of the two balls. The plane through three such points cuts off a tetrahedral corner at $A$ contained in $B_\rho(A)$ by convexity. The remaining piece of $K$ has the five other original vertices and the three cut points as vertices, so it lies in $B_\rho(C)$. By symmetry, the other half is covered by $B_\rho(B)\cup B_\rho(D)$.
    Hence, $\hull{ABCD}\subseteq X_\rho$, so $g(ABCD)\le\rho$. Together with the lower bound above, the tetrahedron and all triangles have filtration value exactly $\rho$.

    \vskip1ex
    \noindent The resulting filtration is quite simple. 
    \begin{enumerate}
        \item On $[0,  \tfrac{\sqrt 3}{8})$, there are four isolated vertices.
        \item On $[\tfrac{\sqrt 3}{8}, \kappa_\varepsilon)$, there are the two disjoint edges $AC$ and $BD$.
        \item On $[\kappa_\varepsilon, \tfrac 1 4)$, the two edges are joined by $CD$.
        \item Critically, at $r=\tfrac 1 4$ the edge $AB$ is added, so that on $[\tfrac 1 4, \rho_\varepsilon)$ $\flc_r(X,X)$ consists only of the cycle $A \to B \to D\to C \to A$. 
        \item Finally, for $r\ge\rho_\varepsilon$, $\flc_r(X,X)$ is the entire Delaunay complex.
    \end{enumerate}
    Thus, $\dgm_1(\flc_\bullet(X,X)) = \{(\tfrac 1 4, \rho_\varepsilon)\}$. 
\end{proof}

\ThmHomotopy*
\begin{proof}[Proof of \cref{thm:homotopy}]
    Let $d=3$, $X$ as in \cref{example:4points} and $r\in[\tfrac14,\rho_\varepsilon)$. Then, we have that $H_1(\flc_r(X,X))\not \cong H_1(X_r)=0$.
    For $d>3$, we embed $X$ into $\mathbb R^3\times\{0\}$ and consider $X':=X\cup Y$, where $Y$ consists of $d-3$ points such that $X'$ is in general position so $\Del(X')$ consists of all subsets of $X'$.
    Moreover, we choose the points of $Y$ far enough from each other and from $\hull X$ (e.g., $Y=\{Re_4,\dots,Re_d\}$ for large $R$) such that, for $r<\rho_\varepsilon$, $\flc_r(X',X')$ is $\flc_r(X,X)$ together with $d-3$ isolated vertices.
    Then $H_1(\flc_r(X',X'))\cong H_1(\flc_r(X,X))\neq0$, while $H_1(X'_r)\cong H_1(X_r)=0$, because the balls of radius $r$ around the points of $Y$ are pairwise disjoint and disjoint from $X_r$.
\end{proof}

\PropSplitting*
\begin{proof}[Proof of \cref{lem:splitting}]
    For each $r \ge 0$, \cref{eq:inclusions} gives a sequence of inclusions (of geometric realizations) $A_r \subseteq F_r\subseteq X_r$. 
    By \cite{edelsbrunner1993} the inclusion $A_r\hookrightarrow X_r$ is a homotopy equivalence, so
    $(A_r\hookrightarrow F_r\hookrightarrow X_r)_* = (A_r\hookrightarrow X_r)_*$ is an isomorphism. Hence, we have a direct sum
    \begin{equation}
        \label{eq:splitting}
        H_n(F_r)
        = \image\,(A_r\hookrightarrow F_r)_* \oplus \ker\,(F_r\hookrightarrow X_r)_*
        \cong H_n(X_r) \oplus \ker\,(F_r\hookrightarrow X_r)_*
        \enspace.
    \end{equation}
    As all maps are induced by inclusions (which commute with the structure maps of $F_\bullet$, $A_\bullet$ and $X_\bullet$) the splitting extends to persistence modules, \ie, 
    $H_n(F_\bullet) \cong H_n(X_\bullet) \oplus \ker\, (F_\bullet \hookrightarrow X_\bullet)_*$, and their persistence diagrams satisfy
    $\dgm_n(F_\bullet) = \dgm_n(X_\bullet) \sqcup \dgm_n\big( \ker\, (F_\bullet \hookrightarrow X_\bullet)_*\big)$.
\end{proof}

\ThmExact*
\begin{proof}[Proof of \cref{thm:exact}]
    By \cref{lem:splitting}, $\dgm_n(F_\bullet)=\dgm_n(X_\bullet)\sqcup\dgm_n(\ker\beta_\bullet)$.
    Moreover, \cref{prop:kernel_beta} characterizes $\ker\beta_\bullet$. 
    Specifically for $L=X$, $\ker\beta_\bullet$ is (i) $0$-trivial, and thus zero, in degree $n=0$, (ii) also vanishes in degree $n=d-1$, and (iii) is $D/\sqrt6$-trivial in degree $n=d-2$. 
    In particular, for $n=d-2$, all bars of $\dgm_{d-2}(\ker\beta_\bullet)$ have persistence at most $D/\sqrt 6$, and matching them to the diagonal gives the bottleneck bound.
\end{proof}

\subsection{Section~\ref{sec:implementation}}

\LemCertifiedPointMasking*
\begin{proof}[Proof of \cref{lem:certified-point-masking}]
Fix $p\in P$ and any nearest point $x^\star\in X$.
By the triangle inequality,
\[
    \|x^\star-c\|
    \le \|x^\star-p\|+\|p-c\|
    = d(p,X)+\|p-c\|
    \le u(p)+\|p-c\|
    \le \rho_u(c),
\]
so the admitted set contains $x^\star$.
Since it is a subset of $X$, nearest-point distances
agree.
\end{proof}

\begin{restatable}{lemma}{LemCoarsePassBound}
\label{lem:coarse-pass-bound}
For every $p\in P_\sigma$, we have
$d(p,X)\le u_Q(p)\le u_V(p)$.
\end{restatable}
\begin{proof}
Since $d(\cdot,X)$ is $1$-Lipschitz,
$d(p,X)\le d(q,X)+\|p-q\|$ for every $q\in Q_\sigma$.
Taking the minimum over $q$ proves the first inequality.
For the second, recall that $V_\sigma\subseteq Q_\sigma$
and $d(v,X)=0$ for every $v\in V_\sigma$.
Consequently,
$u_Q(p)\le\min_{v\in V_\sigma}(d(v,X)+\|p-v\|)=u_V(p)$.
\end{proof}

\section{Details of the implementation} \label{sec:app_impl}

\subsection{Landmark selection}

In this section, we provide additional details on the GPU implementation of the landmark selection procedure.

The approximation guarantees of the flood complex depend on the Hausdorff distance $d_H(X,L)$, which, since $L \subset X$, is equal to the covering radius $\max_{x\in X}d(x,L)$. For a given number $k$ of landmarks, the task of finding a subset $L\subseteq X$ with $|L|=k$ and smallest covering radius is known as the $k$-center problem. Since it is NP-hard, approximations are usually sought. The original Flood algorithm uses Gonzalez's
farthest-point sampling \cite{gonzalez1985clustering} (FPS), a $2$-approximation for
the metric $k$-center problem. The algorithm first selects one point $\ell_1\in X$ arbitrarily, and iteratively selects $\ell_{i+1} = \arg\max_{x\in X}d(x, \{ \ell_1, \dots, \ell_i \})$. 
This can be implemented in $O(k|X|)$ time by maintaining at each iteration $\delta_i(x)=d(x,L_i)^2$ for every $x\in X$, and by selecting the maximum from it. In particular, after inserting a new landmark $\ell_{i+1}$, the update is
$\delta_{i+1}(x) =\min\{\delta_i(x),\|x-\ell_{i+1}\|^2\}$. These updates are independent across points and can therefore be evaluated in parallel.

Crucially, many of these updates can be safely skipped, as a new landmark can only lower the distance of points close to it. 
QuickFPS~\cite{han2023quickfps}, which is used also in the original Flood implementation, exploits this by organizing the points into the buckets of a kd-tree and skipping every bucket whose bounding box lies too far from the new landmark. 
However, building the tree parallelizes poorly on GPU and adds significant overhead. 
To avoid updating every point at every insertion, in our novel GPU implementation we instead sort the cloud in Morton order, and partition it into
blocks $\mathcal{B} = B_1, \dots, B_{|\mathcal{B}|}$ of bounded size. For each block $B$, we store
its axis-aligned bounding box $\operatorname{box}(B)$, its maximum squared distance $D_B^{(i)}:=\max_{x\in B}\delta_i(x)$, and a point $q_B$ attaining this maximum.
Spatially nearby points tend to occupy the same block, allowing a single geometric test to exclude many unnecessary updates.

\begin{restatable}{lemma}{LemFpsBlockExclusion}
\label{lem:fps-block-exclusion}
Let $\ell$ be a newly inserted landmark.
If
$\operatorname{dist}(\ell,\operatorname{box}(B))^2
\geq D_B^{(i)}$,
then inserting $\ell$ leaves every stored distance
$\delta_i(x)$, $x\in B$, unchanged.
\end{restatable}
\begin{proof}
For every $x\in B$, we have
$\|x-\ell\|^2
\geq \operatorname{dist}(\ell,\operatorname{box}(B))^2
\geq D_B^{(i)} \geq \delta_i(x)$.
Thus taking the minimum with $\|x-\ell\|^2$ does not
change $\delta_i(x)$.
\end{proof}

After the selection of a landmark $\ell$, we test with $O(|\mathcal{B}|)$ parallel operations the distances from $\ell$ to the bounding boxes. As shown in Lemma~\ref{lem:fps-block-exclusion}, the distance $\delta_i(x)$ for any point $x$ in a block $B$ for which $\operatorname{dist}(\ell,\operatorname{box}(B))^2 \geq D_B^{(i)}$ cannot change, so the entire block is skipped.
For every remaining block, we update its point distances in parallel and recompute its maximum. 
The next landmark is obtained by reducing the block maxima, since
$\max_B D_B^{(i)}=\max_{x\in X}\delta_i(x)$.
The pseudocode for the procedure is reported in \cref{alg:gpu-fps}.

The block tests preserve every nearest-landmark distance.
Therefore, for the same starting point and tie-breaking rule, the algorithm selects the same landmark sequence as the sequential Gonzalez algorithm, and inherits its
$2$-approximation guarantee, while being orders of magnitude faster than a sequential implementation or QuickFPS.

\begin{algorithm}[t]
\caption{Spatially pruned GPU farthest-point sampling}
\label{alg:gpu-fps}
\begin{algorithmic}[1]
\Require Points $X$ partitioned into spatial blocks,
         landmark count $k$, initial point $\ell\in X$
\State $L\gets\emptyset$;
       $\Delta_x\gets\infty$ for all $x\in X$;
       $m_B\gets\infty$ for all blocks $B$
\For{$i=1,\dots,k$}
    \State Append $\ell$ to $L$
    \ForAll{blocks $B$ in parallel}
        \If{$d(\ell,\operatorname{box}(B))^2<m_B$}
            \State $\Delta_x\gets
              \min\{\Delta_x,\|x-\ell\|^2\}$
              for all $x\in B$ in parallel
            \State $p_B\gets\arg\max_{x\in B}\Delta_x$;
                   $m_B\gets\Delta_{p_B}$
        \EndIf
    \EndFor
    \If{$i<k$}
        \State $B^\star\gets\arg\max_B m_B$;
               $\ell\gets p_{B^\star}$
    \EndIf
\EndFor
\State \Return $L$
\end{algorithmic}
\end{algorithm}

\subsection{Point filtering}

In this section, we provide additional details on the point masking procedures for the filtration computation that were omitted from the main text.

\textbf{Original point filtering.}
The admission balls of a batch $\mathcal{B}$ determine
an interval containing all their projections onto the
sorting axis.
At Level 1, two binary searches locate the corresponding
contiguous range of point indices, inducing the set
$X_{\mathcal{B}}^{\mathrm{orig}}$.
At Level 2, testing these points against each simplex's
admission ball produces $X_\sigma^{\mathrm{orig}}$.
For a given batch, constructing the masks and directly
evaluating the probe distances thus takes
$O\!\left(
    \log |X|
    +|\mathcal{B}|\,|X_{\mathcal{B}}^{\mathrm{orig}}|
    +\sum_{\sigma\in\mathcal{B}}
      |P_\sigma|\,|X_\sigma^{\mathrm{orig}}|
\right)$ time, after the initial sorting.

The GPU kernel evaluates the remaining
$|P_\sigma|\,|X_\sigma^{\mathrm{orig}}|$ point-probe
distances by partitioning $P_\sigma$ into small tiles
$\mathcal{T}_\sigma=\{T_1,\ldots,T_t\}$.
Each tile is processed using the same simplex-level
candidate set $X_\sigma^{\mathrm{orig}}$.

\textbf{Simplex-level masking}
Let $V_\sigma$ denote the vertices of $\sigma$.
Since $V_\sigma\subseteq X$, the vertex bound
$u_V(p):=\min_{v\in V_\sigma}\|p-v\|$ satisfies
$u_V(p)\ge d(p,X)$ and requires only distances to the
simplex vertices.

Then, consider an enclosing ball $B(c_\sigma, r_\sigma)$ of $\sigma$, for example the easy-to-compute 
Ritter-style enclosing ball used by the original algorithm. 
Using the center $c_\sigma$, we construct the
shared admission ball $A_\sigma:=B(c_\sigma,\rho_\sigma)$,
where $\rho_\sigma :=\max_{p\in P_\sigma\cup Q_\sigma}  \bigl(u_V(p)+\|p-c_\sigma\|\bigr)$.
We then set $X_\sigma:=X\cap A_\sigma$. 
Lemma~\ref{lem:certified-point-masking}, applied with
$P=P_\sigma\cup Q_\sigma$ and $u=u_V$, shows that this
ball preserves nearest points for both probe sets, i.e, 
$d(p,X_\sigma)=d(p,X)$ for every $p\in P_\sigma\cup Q_\sigma$.
Using their union avoids requiring the coarse and fine
grids to be nested.

For the same enclosing ball $B(c_\sigma, r_\sigma)$ as in the original
method, the shared admission radius is no larger than
$\sqrt{2}r_\sigma$.
Indeed, writing $p=\sum_i\lambda_i v_i$ in barycentric
coordinates gives
$u_V(p)^2+\|p-c_\sigma\|^2
    \le \sum_i\lambda_i\|v_i-c_\sigma\|^2
    \le r_\sigma^2$.
Hence $u_V(p)+\|p-c_\sigma\|\le\sqrt{2}r_\sigma$
throughout $\operatorname{conv}(\sigma)$, and therefore
$\rho_\sigma\le\sqrt{2}r_\sigma$.

As in the original method, $X_\sigma$ is built in a two-stage procedure, to avoid scanning $X$ linearly. 
First, for a batch $\mathcal{B}$,  we apply a batch-level
filter by projecting its admission balls onto the sorting
axis $a$. Let
$\ell_{\mathcal{B}}
:=\min_{\sigma\in\mathcal{B}}(c_{\sigma,a}-\rho_\sigma)$
and
$u_{\mathcal{B}}
:=\max_{\sigma\in\mathcal{B}}(c_{\sigma,a}+\rho_\sigma)$.
Two binary searches in the sorted point array identify
the contiguous range
$X_{\mathcal{B}}
:=\{x\in X:\ell_{\mathcal{B}}\le x_a\le u_{\mathcal{B}}\}$.
Second, for each $\sigma\in\mathcal{B}$, we test the points
of $X_{\mathcal{B}}$ against $A_\sigma$ to obtain
$X_\sigma=X_{\mathcal{B}}\cap A_\sigma$.
Since the batch interval contains the projection of
$A_\sigma$, this equals $X\cap A_\sigma$.
Consequently, $d(p,X_\sigma)=d(p,X)$ for every
$p\in P_\sigma\cup Q_\sigma$.
Therefore, the total cost is 
$O\!\left(
        \sum_{\sigma\in\mathcal{B}}
        |P_\sigma|\,|V_\sigma|
        +\log|X|
        +|\mathcal{B}|\,|X_{\mathcal{B}}|
    \right)$

For the same batch, sorting axis, and enclosing balls
as in the original method,
$\rho_\sigma\le\sqrt{2}r_\sigma$ implies that every
projected interval is contained in its original counterpart.
The enclosing batch interval therefore also shrinks, so
$X_{\mathcal{B}}\subseteq X_{\mathcal{B}}^{\mathrm{orig}}$.
Likewise,
$X_\sigma\subseteq X_\sigma^{\mathrm{orig}}$
for every $\sigma\in\mathcal{B}$.

\textbf{Tile-level masking}
Direct evaluation of the coarse distances and the subsequent computation of $u_Q(p)$ at all fine probes then costs
a total of $O\big( |Q_\sigma|\,|X_\sigma| + |P_\sigma|\,|Q_\sigma| \big)$ operations.

Crucially, for every $p\in T$, each nearest point belongs both to
$A_\sigma$ and to $A_T$, so it belongs to $X_T = X \cap A_\sigma \cap A_T$ and $d(p,X_T)=d(p,X)$. 
Therefore, one GPU program only has to load $X_T$ and compute $O(|T| \, |X_T|)$ distances to obtain the value of $\max_{p \in T} d(p,X)$.  

Finally, we select a center $c_T$ that approximately minimizes $\rho_T(c)$ using four iterations of a Bădoiu-Clarkson-type algorithm \cite{badoiu2003smaller} initialized at the tile centroid. We then obtain the tile admission ball $A_T:=B(c_T,\rho_T(c_T))$ and the resulting candidate set $X_T = X_\sigma\cap A_T$. 

\section{Additional experimental results} \label{sec:app_exp}

In this section, we report additional details on the experimental setup and additional experimental results. 
Our code is based on the original \texttt{flooder} implementation, and we use the default setting of 30 probes per edge for the filtration computation. PH computations and the Alpha complex baseline are obtained via \texttt{gudhi}. We assess that the filtration values between the reference implementation and ours agree up to a $10^{-7}$ relative error, the float32 machine epsilon. 
All results are obtained with a NVIDIA H200 GPU. We report medians over five repeats, and the spread of timings is typically under 1\% of the median.

We give more details on the point clouds we used. 
For the Swisscheese point clouds, 
we generate synthetic point clouds by sampling uniformly from $[0,5]^3$ with $10$ disjoint balls removed. The balls have random centers and radii drawn uniformly
from $[0.1,0.5]$. 
For the Coral point cloud,
we use the mesh vertices of \emph{Leptoseris paschalensis}
(USNM 53156), a coral specimen from the Smithsonian 3D Digitization initiative. It contains approximately 10 million points. 
The RV-A89 point cloud is obtained from a cryo-electron microscopy reconstruction of human rhinovirus A89 (EMDB entry EMD-50844), by converting the voxelized density data into points. It contains approximately 12 million points. 
Swisscheese, Coral and RV-A89 are taken from the original Flood complex paper \cite{Graf2025a}.
For the Lucy point cloud, we use the vertices of the reconstructed Lucy mesh from the Stanford 3D Scanning Repository.\footnote{https://graphics.stanford.edu/data/3Dscanrep/}
The model depicts a statue and contains approximately 14 million points.

We now report additional results that were omitted from the main text for space constraints. In particular, we provide a runtime breakdown at $10000$ landmarks, and compare GPU memory usage before and after our optimizations.

As shown in \cref{tab:breakdown2}, our optimizations remain effective
across all four datasets even at 10k landmarks. 
The gains are smaller than at $2000$ landmarks, but remain above one order of magnitude on the three largest point clouds.
\Cref{tab:breakdown3090} provides a runtime breakdown for 2k landmarks when filtrations are computed on a system with an RTX3090 Ti. While absolute runtimes are increased due to the weaker GPU, relative speedups are similar that on the H200 reported in \cref{tab:breakdown} on Coral and Lucy, and larger on RV-A89, where the original filtration computation slows down disproportionately on the weaker GPU.

Our optimizations also substantially reduce GPU memory usage, as shown in \cref{tab:memory}. 
The original implementation constructs all simplex probes simultaneously, so memory usage grows with the landmark count.
Instead, our implementation keeps memory usage largely determined by the input cloud by generating probes in fixed-size chunks, allowing more landmarks with little additional memory.

\begin{table}[t]
    \centering
    \caption{Runtime breakdown of the Flood pipeline ($|L|=10$k) before and after our optimizations.}
    \small\setlength{\tabcolsep}{4pt}
\begin{tabular}{lrrrrrrrr}
\toprule
 & \multicolumn{2}{c}{Swiss cheese (1M)} & \multicolumn{2}{c}{RV-A89 (12M)} & \multicolumn{2}{c}{Coral (10M)} & \multicolumn{2}{c}{Lucy (14M)} \\
\cmidrule(lr){2-3}\cmidrule(lr){4-5}\cmidrule(lr){6-7}\cmidrule(lr){8-9}
Step (s) & before & after & before & after & before & after & before & after \\
\midrule
Landmark selection & 0.340 & 0.041 & 2.87 & 0.088 & 2.04 & 0.080 & 2.74 & 0.092 \\
Delaunay triangulation & 0.090 & 0.080 & 0.093 & 0.077 & 0.100 & 0.085 & 0.105 & 0.098 \\
Level 1: batch range & 0.030 & 0.006 & 0.037 & 0.006 & 0.039 & 0.007 & 0.045 & 0.008 \\
Level 2: simplex filter & 0.186 & 0.102 & 0.960 & 0.272 & 0.930 & 0.212 & 1.58 & 0.409 \\
Level 3: tile filter & -- & 0.256 & -- & 0.522 & -- & 0.821 & -- & 4.77 \\
Filtration computation & 0.840 & 0.055 & 11.43 & 0.134 & 24.17 & 0.483 & 105.25 & 3.43 \\
Other & 0.850 & 0.345 & 1.05 & 0.355 & 1.14 & 0.387 & 1.39 & 0.481 \\
PH computation & 0.187 & 0.194 & 0.125 & 0.129 & 0.114 & 0.116 & 0.106 & 0.111 \\
\midrule
Total & 2.53 & 1.08 & 16.57 & 1.58 & 28.53 & 2.19 & 111.22 & 9.40 \\
Speedup & & \textbf{2.3$\times$} & & \textbf{10.5$\times$} & & \textbf{13.0$\times$} & & \textbf{11.8$\times$} \\
\bottomrule
\end{tabular}
    \label{tab:breakdown2}
\end{table}

\begin{table}[t]
    \centering
    \caption{Runtime breakdown of the Flood pipeline ($|L|=2$k) before and after our optimizations, on an NVIDIA RTX 3090 Ti.}
    \small\setlength{\tabcolsep}{4pt}
    \begin{tabular}{lrrrrrrrr}
    \toprule
    & \multicolumn{2}{c}{Swiss cheese (1M)} & \multicolumn{2}{c}{RV-A89 (12M)} & \multicolumn{2}{c}{Coral (10M)} & \multicolumn{2}{c}{Lucy (14M)} \\
    \cmidrule(lr){2-3}\cmidrule(lr){4-5}\cmidrule(lr){6-7}\cmidrule(lr){8-9}
    Step (s) & before & after & before & after & before & after & before & after \\
    \midrule
    Landmark selection      & 0.260 & 0.022 & 2.73 & 0.049 & 2.55 & 0.042 & 3.56 & 0.053 \\
    Delaunay triangulation  & 0.032 & 0.042 & 0.043 & 0.040 & 0.047 & 0.043 & 0.032 & 0.047 \\
    Level 1: batch range    & 0.008 & 0.002 & 0.010 & 0.003 & 0.011 & 0.003 & 0.010 & 0.003 \\
    Level 2: simplex filter & 0.102 & 0.059 & 0.801 & 0.149 & 0.824 & 0.133 & 1.21 & 0.241 \\
    Level 3: tile filter    & -- & 0.146 & -- & 0.575 & -- & 0.914 & -- & 4.23 \\
    Filtration computation  & 1.31 & 0.028 & 35.68 & 0.146 & 24.83 & 0.455 & 76.36 & 1.77 \\
    Other                   & 0.287 & 0.183 & 0.441 & 0.187 & 0.469 & 0.216 & 0.389 & 0.261 \\
    PH computation          & 0.050 & 0.071 & 0.040 & 0.041 & 0.041 & 0.040 & 0.039 & 0.040 \\
    \midrule
    Total                   & 2.05 & 0.555 & 39.66 & 1.19 & 28.77 & 1.85 & 81.59 & 6.64 \\
    Speedup & & \textbf{3.7$\times$} & & \textbf{33.3$\times$} & & \textbf{15.6$\times$} & & \textbf{12.3$\times$} \\
    \bottomrule
    \end{tabular}
    \label{tab:breakdown3090}
\end{table}

\begin{table}[t]
    \centering
    \caption{VRAM usage of the Flood pipeline before and after our optimizations.}
    \small\setlength{\tabcolsep}{4pt}
\begin{tabular}{lrrrrrrrr}
\toprule
 & \multicolumn{2}{c}{Swiss cheese (1M)} & \multicolumn{2}{c}{RV-A89 (12M)} & \multicolumn{2}{c}{Coral (10M)} & \multicolumn{2}{c}{Lucy (14M)} \\
\cmidrule(lr){2-3}\cmidrule(lr){4-5}\cmidrule(lr){6-7}\cmidrule(lr){8-9}
Memory (GiB) & before & after & before & after & before & after & before & after \\
\midrule
2k landmarks & 0.90 & 0.24 & 2.98 & 1.46 & 3.25 & 1.72 & 8.20 & 3.86 \\
10k landmarks & 3.75 & 0.25 & 5.46 & 1.29 & 5.57 & 1.75 & 11.01 & 3.98 \\
\bottomrule
\end{tabular}
    \label{tab:memory}
\end{table}

\end{document}